\documentclass[a4paper,11pt]{article}
\usepackage{jcappub}
\pdfoutput=1 
\usepackage[T1]{fontenc}
\usepackage{amsmath,amssymb,bm,mathrsfs,braket}
\usepackage{amsthm}
\usepackage{graphicx}
\graphicspath{{../Desktop/thermal-EFT/plots/}{../plots/}{./}}
\usepackage{tikz}
\usetikzlibrary{decorations.markings,arrows.meta}
\usepackage{placeins}
\usepackage{hyperref}
\usepackage[capitalize]{cleveref}
\usepackage{comment}
\usepackage[normalem]{ulem}
\usepackage[most]{tcolorbox}

\newcommand{\revmark}[1]{{\color{blue}#1}}

\crefname{result}{Result}{Results}
\Crefname{result}{Result}{Results}
\newcommand{\dd}{\mathrm d}

\newcommand{\IF}{\mathrm{IF}}

\makeatletter
\AddToHook{cmd/appendix/before}{\def\cref@section@alias{appendix}\def\cref@subsection@alias{appendix}}
\makeatother

\usepackage{titlesec}

\title{\fontsize{22}{29}\selectfont
The Warm Cosmological Collider: \\ An Open Effective Field Theory Approach
}

\author[a,b]{Wenqi Yu,}
\affiliation[a]{Department of Physics, The Hong Kong University of Science and Technology,
Clear Water Bay, Kowloon, Hong Kong, P.R. China}
\emailAdd{wyuaz@connect.ust.hk}

\author[a]{Ching Fong,}
\emailAdd{cfong@connect.ust.hk}

\author[b]{Bowei Zhang,}
\affiliation[b]{Department of Applied Mathematics and Theoretical Physics, University of Cambridge, Wilberforce Road, Cambridge, CB3 0WA, UK}
\emailAdd{bz287@cam.ac.uk}

\author[b,c]{and Thomas Colas}
\affiliation[c]{AstroParticule et Cosmologie, Université Paris Diderot, 10 rue Alice Domon et Léonie Duquet, 75205 Paris Cedex 13, France}
\emailAdd{tcolas@apc.in2p3.fr}

\begin{document}

\sloppy

\abstract{
Primordial non-Gaussianities can reveal how fluctuations were generated during inflation and which particles participated in their evolution. A thermal bath, as in warm inflation, supplies additional fluctuations and can enhance massive-particle signals suppressed in the vacuum. Imposing local thermal equilibrium on the environment, we derive fluctuation–dissipation relations beyond Gaussian order in the Open Effective Field Theory of Inflation and compute the scalar power spectrum and bispectra. 
Our main phenomenological result is the cosmological collider signal of a massive particle interacting continuously with the bath. Thermal fluctuations can substantially enhance the signal relative to vacuum predictions, while dissipation changes its oscillation frequency and suppresses correlations between widely separated scales. The signal thus carries information about both the massive particle and the properties of its environment. These results provide new targets for Cosmic Microwave Background searches for dissipative non-Gaussianities and tests of thermal environments during inflation.

} 

\maketitle

\section{Introduction}
\label{sec:introduction}

Primordial non-Gaussianities offer a window onto the interactions and
particle content of the inflationary universe beyond the information
contained in the power spectrum. The study of cosmological correlators
has developed into a systematic programme for extracting this information
from their momentum dependence, symmetries and analytic
structure~\cite{Maldacena:2002vr,Cheung:2007st,Weinberg:2008hq,Arkani-Hamed:2018kmz}.
A particularly distinctive example is the cosmological collider signal:
massive particles exchanged during inflation leave non-analytic scaling
and oscillations in primordial correlators, carrying information about
their masses, spins and
interactions~\cite{Chen:2009zp,Baumann:2011nk,Noumi:2012vr,Arkani-Hamed:2015bza,Lee:2016vti}.
Developments in the computation and interpretation of these signals have
clarified their phases, factorization properties and relation to particle
propagation~\cite{Tong:2021wai,Qin:2022lva,Qin:2023ejc,Qin:2023bjk,QinXianyu:2023Factorization,Colas:2025ind}.
These advances connect directly to searches for primordial non-Gaussianities
in the Cosmic Microwave Background (CMB) and Large-Scale Structure
(LSS)~\cite{Planck:2019kim,Sohn:2024Collider,Cabass:2024wob,Suman:2025vuf,Philcox:2025bbo},
including recent CMB analyses of dissipative
inflation~\cite{Salcedo:2026sdn,Salcedo:2026xxx}.

Many familiar predictions describe fluctuations evolving from a vacuum
state. Interactions with populated environmental degrees of freedom can
instead generate dissipation and additional fluctuations, changing both
the production and subsequent evolution of primordial perturbations \cite{Salcedo:2024smn}.
Warm inflation provides an established realization: the rolling inflaton
continuously transfers energy to other fields, sustaining a radiation
bath during accelerated
expansion~\cite{Berera:1995wh,Berera:1995ie,Berera:1996nv,Berera:2008ar}.
Its microscopic foundations and perturbations have been studied
extensively~\cite{Berera:1998px,Berera:1999ws,Hall:2003zp,Graham:2009bf,Bartrum:2013fia}.
Realizations include direct couplings to light fields, two-stage
interactions through intermediate particles, and axion couplings to gauge
plasmas~\cite{Bastero-Gil:2009sdq,Moss:2006gt,BasteroGil:2010pb,BasteroGil:2012cm,BasteroGil:2016qru,Berghaus:2019whh}.
Despite their different microscopic origins, these mechanisms raise a
common question: which features of their primordial correlations follow
from the thermal nature of the environment?

Non-Gaussianities have long been recognized as a promising way to distinguish
warm inflation from its cold counterparts. Previous calculations have
established the role of radiation fluctuations and nonlinear stochastic
dynamics in generating characteristic bispectrum shapes across weak and
strong dissipation~\cite{Moss:2007cv,Moss:2007qd,Moss:2011qc,Bastero-Gil:2014raa}.
More recently, Mirbabayi and Gruzinov~\cite{Mirbabayi:2022cbt} studied the
bispectrum generated by sphaleron heating and developed templates for its
distinctive momentum dependence. Thermal effects also open possibilities
for massive-particle searches: Tong, Wang and Zhou~\cite{Tong:2018tqf}
showed that a warm background can substantially enhance primordial clock
signals. Together with other mechanisms enhancing collider
signals~\cite{Wang:2019LargeSignals,Bodas:2021ScalarChemicalPotential, Sou:2021juh, Tong:2022cdz},
this motivates understanding how the environment affects both the
sourcing and propagation of the exchanged particles.

An effective field theory (EFT) treatment can organize this phenomenology systematically,
identify common predictions among microscopic models, and isolate the
parameters that distinguish them. The EFT of Inflation implements this
strategy through the symmetries of the inflationary
background~\cite{Cheung:2007st,Weinberg:2008hq,Senatore:2010wk}.
Including dissipation extends it to systems exchanging energy and
information with an environment~\cite{LopezNacir:2011kk,Turiaci:2013dka, Hongo:2018open,Salcedo:2024smn}.
Tracing out environmental fields produces an influence functional encoding
their response and fluctuations. The Schwinger--Keldysh formalism treats
these effects within a common real-time
framework~\cite{Schwinger:1960qe,Keldysh:1964ud,Calzetta:2008iqa,kamenev_2011}.
Under suitable locality assumptions, the Open EFT of Inflation organizes
dissipation, noise and their nonlinear extensions into a finite set of
effective interactions at a given order in the expansion~\cite{Salcedo:2024smn}.
For introductions, see Refs.~\cite{Colas:2025lectures,Pajer:2026fuo, Fumagalli:2026ebh}.

Thermal equilibrium supplies additional predictive information. Dissipation
and noise are linked by the fluctuation--dissipation relation: the
environmental response and its spontaneous fluctuations cannot be chosen
independently~\cite{Kubo:1957mj,Martin:1959jp}.
Beyond the Gaussian approximation, equilibrium also relates nonlinear
response to non-Gaussian fluctuations. These relations can be organized
as a symmetry of the Schwinger--Keldysh action, known as dynamical
Kubo--Martin--Schwinger (KMS)
symmetry~\cite{Sieberer:2015hba,Crossley:2015evo,Glorioso:2017dissipativeII,Glorioso:2016gsa}.
Rather than specifying each dissipative and stochastic interaction
separately, this symmetry constrains them together. Applied to inflation,
it therefore raises a concrete question: \textit{what additional predictions for
primordial non-Gaussianities and massive-particle signals follow when the
environment is locally thermal?}

The answer is nontrivial because inflation continuously drives the
fluctuations away from stationary evolution~\cite{Colas:2022kfu,Colas:2024xjy,Burgess:2024eng}. A bath can equilibrate on
microscopic timescales while cosmological modes redshift and eventually
freeze out. Local thermal equilibrium of the bath therefore does not
imply stationary thermal equilibrium of the inflaton fluctuations, nor
does it justify importing flat-space thermal correlators unchanged.
The challenge is to determine how thermal relations constrain the
interactions of these evolving modes and what signatures they leave
in primordial non-Gaussianities.

In this work, we derive thermal constraints on the Open EFT of Inflation
and its extension with a propagating massive mediator. We first compute
the power spectrum and determine when frequency-independent (white)
noise provides an accurate approximation, depending on temperature and
dissipation. We then compute the bispectra of the thermally related cubic
interactions, showing how cancellations present in flat-space stationary
equilibrium become incomplete near freeze-out. Our main phenomenological
result is the cosmological collider signal of a mediator undergoing
continuous dissipation and noise. Its leading nonanalytic contribution
in the squeezed limit $r\equiv k_L/k_S\ll1$ takes the form
\begin{equation}
\begin{aligned}
\frac{B_{\pi,\mathrm{signal}}'(k_S,k_S,k_L)}
     {P_\pi(k_S)P_\pi(k_L)}
&\propto
r^{\frac32+\frac{\gamma_\sigma}{2H}}
\cos\!\left(\mu\log r+\varphi\right),
\qquad
\mu^2
=\frac{m_\sigma^2}{H^2}
-\left(\frac32+\frac{\gamma_\sigma}{2H}\right)^2.
\end{aligned}
\label{eq:intro-warm-collider}
\end{equation}
Here $m_\sigma$ and $\gamma_\sigma$ denote the mediator mass and friction
coefficient, $\varphi$ is a phase, and oscillations require $\mu^2>0$.
Thermal noise can enhance the signal coefficient relative to the
cold-vacuum benchmark, while dissipation suppresses mediator memory,
modifying the squeezed envelope and oscillation frequency.
These predictions provide targets for extending CMB searches for
dissipative primordial
non-Gaussianities~\cite{Salcedo:2026sdn,Salcedo:2026xxx}.

\paragraph{Outline.}
\Cref{sec:thermal-open-eft} develops thermal relations in open EFTs and
their consequences for real-time correlators.
\Cref{sec:warm-inflation-eft} identifies the regime in which
these relations apply during inflation and constructs the single-field
and massive-mediator EFTs.
\Cref{sec:warm-inflation-correlators} computes their power spectra and bispectra,
including the cosmological collider signal.
\Cref{sec:conclusion} discusses the results and future directions.
Microscopic matching, kernel constructions, flat-space calculations and
technical details of the collider integrals are collected in
\cref{app:top-down-warm-inflation,app:dkms-kernel-construction,app:flat-space-correlators,app:noise-channel-mellin-barnes}.

\paragraph{Notation and conventions.}
We work on a quasi-de Sitter background with signature $(-,+,+,+)$,
scale factor $a(t)$, Hubble rate $H=\dot a/a$, and slow-roll parameter
$\epsilon_H=-\dot H/H^2$. The bath temperature $T=1/\beta$ is taken to
be spatially homogeneous and approximately constant over the timescales
considered. We set $\hbar=c=k_{\rm B}=1$ from
\cref{sec:warm-inflation-eft} onward.
Schwinger--Keldysh branch fields are $O_\pm$, with
$O_r=\frac12(O_++O_-)$ and $O_a=O_+-O_-$.
A prime on a correlator denotes that its momentum-conserving delta
function has been removed.

\section{Thermal equilibrium in open effective field theories}
\label{sec:thermal-open-eft}

This section first reviews the general framework of open EFT and the non-equilibrium constraints on the influence functional that follow from unitarity, reality and positivity. We then focus on a system coupled to a thermal environment, and assume the classical background is stationary. Given an appropriate hierarchy of relaxation timescales, the non-equilibrium constraints are supplemented by the dynamical KMS (DKMS) condition for thermal equilibrium. We subsequently construct the influence functional satisfying all these constraints and establish a tree-level cancellation theorem for equal-time correlators. 

\subsection{Schwinger--Keldysh EFTs}\label{subsec:schwinger-keldysh-eft}

An EFT efficiently describes a system within a specified regime of validity, with the effects of degrees of freedom and scales outside that regime encoded in the allowed operators and their Wilson coefficients. A well-defined EFT preserves unitarity of the microscopic theory at the level of the effective action. However, this does not preclude the reduced dynamics to become dissipative once the unobserved environment whose degrees of freedom are omitted from the effective description has been integrated out.\footnote{A simple example is a light scalar field $\phi$ coupled to a massive scalar field $\sigma$ of mass $M$ through a $\phi^2\sigma$-type interaction. After integrating out $\sigma$, the EFT for $\phi$ contains $\phi^4$-type interactions. In the large-$M$ expansion of the four-point correlator of $\phi$, odd-order terms such as $1/M^5$ and $1/M^7$ appear in the two-field UV theory but are absent from the single-field EFT. These terms can nevertheless be recovered once suitable non-unitary interactions are included~\cite{Green:2024cmx,Colas:2025ind, Sun:2026iqd}.} The complete theory including environment always remains unitary, but tracing out the environment produces a non-unitary effective action for the system~\cite{Colas:2021llj}. 

The Schwinger--Keldysh path integral \cite{Schwinger:1960qe, Keldysh:1964ud} provides a natural framework for this reduced dynamics by doubling both the time contour and the field variables. Integrating out the environment then generates interactions between the two branches, collectively described by the influence functional (see \cite{Colas:2025ind, Cespedes:2026fdp, Burgess:2024heo} for examples in cosmology). 

From a bottom-up perspective, the effective action contains all operators compatible with the symmetries and the general consistency constraints:
\begin{equation}\label{eq:sk-branch-action}
    S=\int d^4x \left[\mathcal L(\{O_{+}\})-\mathcal L(\{O_{-}\})\right]+ S_{\rm IF}(\{ O_+,  O_-\}),
\end{equation}
where $\{O\}$ denotes the set of fields in the system, and $+$ and $-$ label the two branches. It is often convenient to use the $r,a$ basis,
\begin{equation}\label{eq:sk-ra-fields}
    O_{r}=\frac{O_{+}+O_-}{2}, \quad O_a=O_+-O_-.
\end{equation}
The effective action then takes the form
\begin{equation}\label{eq:sk-ra-action}
    S=\int d^4x  \left[\mathcal L\left(\left\{O_{r}+\frac{1}{2}O_{a}\right\}\right)-\mathcal L\left(\left\{O_{r}-\frac{1}{2}O_{a}\right\}\right)\right]+ S_{\rm IF}(\{ O_r,  O_a\}).
\end{equation}
Its origin from integrating out the environment imposes the following non-equilibrium constraints \cite{Calzetta:2008iqa, Glorioso:2016gsa, Salcedo:2024nex} on the influence functional:
\begin{equation}\label{eq:influence-action-constraints}
    \begin{split}
        \text{Unitarity}: \quad & S_{\rm IF}(\{ O_r,  0\})=0,\\
        \text{Reality}: \quad & S_{\rm IF}(\{ O_r,  -O_a\})=-S_{\rm IF}^{\ast}(\{ O_r, O_a\}),\\
        \text{Positivity}: \quad &\text{Im} S_{\rm IF}(\{ O_r, O_a\})\geq 0.
    \end{split}
\end{equation}
In a local perturbative expansion, unitarity requires every term to contain at least one factor of advanced field. Reality requires the coefficient of a term with an odd number of advanced fields to be real and that of a term with an even number to be imaginary. Positivity further constrains the leading quadratic term $\hat M^{\alpha\beta}_{0}O_{\alpha,a}O_{\beta,a}$.

Within the influence functional, terms containing an odd number of advanced fields describe deterministic environment-induced responses, including dispersive renormalization and dissipation, while terms containing an even number encode noise from environmental fluctuations. At quadratic order, this interpretation follows directly from the classical equation of motion for $O_r$. Introducing auxiliary noise fields $\{\xi\}$ through path integral,
\begin{align}\label{eq:sk-hubbard-stratonovich}
    \exp\left(- \int d^4x \hat M^{\alpha\beta} O_{\alpha,a}O_{\beta,a}\right)&= \int \prod_{\alpha} D \xi^\alpha \exp \left( -\int d^4x   \left[iO_{\alpha,a} \xi^\alpha + \frac{1}{4} \hat M^{-1}_{\alpha\beta} \xi^{\alpha}\xi^{\beta}\right]\right)\,,
\end{align}
such that 
\begin{align}\label{eq:sk-stochastic-action}
    S_2&= \int d^4x \, O_{\alpha,a}\left(\hat E O^{\alpha}_{r}+ \hat \gamma^{\alpha \beta}O_{\beta,r}-\xi^\alpha\right)\,,
\end{align}
from which we deduce the form of the Langevin equation 
\begin{align}\label{eq:sk-langevin-equation}
    \hat E O^{\alpha}_{r}+ \hat \gamma^{\alpha \beta}O_{\beta,r}&=\xi^\alpha
\end{align}
with noise
\begin{align}\label{eq:sk-noise-covariance}
    \braket{\xi^{\alpha}(x)\xi^{\beta}(y)}\propto \hat M^{\alpha\beta} \delta^4(x-y)\,.
\end{align}
The open-EFT framework nevertheless contains more information than the Langevin equations alone, particularly in its nonlinear interactions and intrinsically quantum structure \cite{Colas:2024ysu}.\footnote{Another framework for the quantum evolution of open systems is provided by the Lindblad equation \cite{Colas:2022hlq, Colas:2022kfu, Colas:2023wxa}. In simple models, it can be shown to be equivalent to the Schwinger--Keldysh formalism, although a general map between the two descriptions is difficult to establish in more complicated theories \cite{Breuer:2002uyd, Colas:2025lectures, Pajer:2026fuo}. For open evolution during inflation, the Schwinger--Keldysh open-EFT formulation is more closely aligned with the familiar EFT description of inflation and permits a more direct computation of correlators.}

\subsection{Dynamical KMS symmetry}\label{subsec:dynamical-kms}
We now consider a system coupled to a thermal environment. Thermal equilibrium of the environment is not automatic because the system may continuously exchange energy, charge, and information with it. We assume that the bath relaxation time $\tau_{\rm th}$ and thermal correlation time $\beta=1/T$ are both much shorter than the characteristic timescale of the system evolution $\tau_{sys}$ \cite{breuerTheoryOpenQuantum2002}. The former determines how rapidly the bath returns to equilibrium after being perturbed, whereas the latter characterizes how long it retains memory of a disturbance. When both scales are short, the bath is locally equilibrated and the influence functional is effectively local on the system timescale. 

A common extension consists in considering a fully local-equilibrium description \cite{Crossley:2015evo}, which would allow a thermal vector \(\beta^\mu(x)=u^\mu(x)/T(x)\) in which the comoving frame of the homogeneous bath sector is fixed and the temperature $T(x)$ varies only over the long system timescale. It may therefore be treated as constant within each microscopic time window of size \(\mathcal{O}(\tau_{\rm th},\beta)\).

Thermal equilibrium imposes stronger constraints on the EFT coefficients than generic non-equilibrium evolution. In thermal field theory, evolution from a thermal density matrix implies the Kubo--Martin--Schwinger (KMS) relations among Green functions. After the thermal environment is integrated out, these relations impose an additional constraint on the influence functional. Assuming time-translation invariance of the effective action, this constraint takes the form of the dynamical KMS relation \cite{Sieberer:2015hba, Crossley:2015evo}
\begin{equation}\label{eq:influence-dkms-invariance}
S_{\rm IF}\left(\left\{O_+\left(-t+\frac{i\beta \hbar}{2},\vec x\right),O_-\left(-t-\frac{i\beta \hbar}{2}, \vec x\right)\right\}\right)=S_{\rm IF}\left(\left\{O_+\left(t, \vec x\right),O_-\left(t, \vec x\right)\right\}\right).
\end{equation}
The DKMS transformation can be written in matrix form as
\begin{equation} \label{eq:dkms-branch-transformation}
    \mathcal K\left(\begin{matrix}
        O_+(t) \\ O_-(t)
    \end{matrix}\right) = \Theta \mathcal T_{\beta}\left(\begin{matrix}
        O_+(t) \\ O_-(t)
    \end{matrix}\right), \quad \mathcal T_{\beta}=\left(\begin{matrix}
        \exp(\frac{i\beta\hbar \partial_t }{2}) &0 \\ 0 &\exp(-\frac{i\beta\hbar \partial_t }{2})
    \end{matrix}\right).
\end{equation}
Here $\mathcal K$ denotes the DKMS transformation, while $\Theta$ and $\mathcal T_\beta$ denote, respectively, a $CPT$ transformation containing the time reflection $t\rightarrow -t$ and an imaginary-time translation.\footnote{Because the ordering of $\Theta$ and $\mathcal T_{\beta}$ matters, we adopt the convention that they act on all operators and functions to their right unless brackets are inserted explicitly. For example, $(\Theta F[O])$ means that $\Theta$ acts only on $F[O]$.} The thermal translation forms a one-parameter group, with inverse $\mathcal T_\beta^{-1}=\mathcal T_{-\beta}$. In the $r,a$ basis, its matrix representation is off-diagonal:
\begin{equation}\label{eq:thermal-translation-ra}
    \mathcal T_{\beta}\left(\begin{matrix}
        O_r(t) \\ O_a(t)
    \end{matrix}\right) = \left(\begin{matrix}
        \cos(\frac{\beta\hbar \partial_t }{2}) &\frac i2 \sin(\frac{\beta\hbar \partial_t }{2})  \\ 2i \sin(\frac{\beta\hbar \partial_t }{2}) &\cos(\frac{\beta\hbar \partial_t }{2})
    \end{matrix}\right)\left(\begin{matrix}
        O_r(t) \\ O_a(t)
    \end{matrix}\right).
\end{equation}
The exact DKMS transformation contains a finite imaginary-time translation and is therefore nonlocal in time. In full generality, it captures non-Markovian thermal structure retained by the exact influence functional, whose memory is controlled by microscopic thermal and relaxation scales. When these scales are short relative to the system-evolution timescale (typically when $\hbar \omega \ll T$ \cite{Firat:2025upx}), both the translation operator and the influence kernels admit a time-derivative expansion:
\begin{equation}\label{eq:dkms-derivative-expansion}
\begin{split}
       \mathcal KO_r(t)=O_r(-t)-\frac{i \beta\hbar}{4}\partial_t O_a(-t) -\frac{(\beta\hbar)^2}{8}\partial_t^2O_r(-t)+\ldots,\\
    \mathcal KO_a(t)=O_a(-t)-i \beta\hbar\partial_t O_r(-t) -\frac{(\beta\hbar)^2}{8}\partial_t^2O_a(-t)+\ldots.\\
\end{split}
\end{equation}
The resulting local action is the Markovian approximation to the exact nonlocal description. Since $O_r$ represents the mean field and $O_a$ its quantum fluctuation, the semiclassical expansion assigns each factor of $O_a$ one additional power of $\hbar$ relative to $O_r$. The leading-order transformation is therefore
\begin{equation}\label{eq:classical-dkms-map}
    \mathcal KO_r(t)=O_r(-t), \quad \mathcal KO_a(t)=O_a(-t)-i \beta \hbar \partial_t O_r(-t).
\end{equation}
An important property of $\mathcal K$ is that it defines a $\mathbb{Z}_2$ reflection:
\begin{equation}\label{eq:dkms-involution}
    \mathcal K^2 O(t)=O(t), \quad \text{for arbitrary operator $O$}.
\end{equation}
This follows directly from the identity
\begin{equation}\label{eq:time-reflection-derivatives}
    \Theta f (\partial_t) \Theta= f(-\partial_t).
\end{equation}
This property underlies the construction of kernel functions compatible with DKMS. 

\subsection{Construction of the influence functional}\label{subsec:influence-functional-construction}

We now use DKMS together with the non-equilibrium constraints to construct allowed influence interactions. Our aim is to organize the relation between response and noise terms, and to display the resulting quadratic and cubic actions. For clarity, we consider one real scalar field, even under the reflection used in the DKMS transformation, in a stationary and spatially homogeneous thermal environment.\footnote{These assumptions specialize the discussion to constant temperature and translation-invariant kernels; they are not requirements of dynamical KMS symmetry in general. Translation invariance makes the exact kernels depend on relative coordinates, whereas the local derivative expansion additionally requires short environmental correlation scales relative to the temporal and spatial variation scales of the retained fields.} Spatial derivatives can be included with the appropriate symmetry contractions, and multiple fields introduce additional species indices.

Within the local derivative expansion, write
\begin{align}
S_{\rm IF}&=\sum_{n\geq1}S_{\rm IF}^{(n)},\qquad
S_{\rm IF}^{(n)}=\int d^4x\,
\left[
K^{A_1\ldots A_n}(\partial_1,\ldots,\partial_n)
\prod_{i=1}^n O_{A_i}(x_i)
\right]_{x_1=\cdots=x_n=x}.
\label{eq:influence-local-action}
\end{align}
Here $A_i\in\{r,a\}$ are summed, $\partial_i$ acts on the field at $x_i$ before the arguments are identified due to locality of the effective action, and numerical symmetry factors are absorbed into $K$. At a fixed derivative order, $K$ is a polynomial in these derivatives with constant coefficients. 
The unitarity and reality conditions become
\begin{equation}\label{eq:influence-sk-kernels}
    \begin{split}
        \text{Unitarity}: \quad & K^{r\ldots r}=0,\\
        \text{Reality}: \quad & \bigl(K^{A_1\ldots A_n}\bigr)^* =(-1)^{N_a+1}K^{A_1\ldots A_n}.\\
    \end{split}
\end{equation}
where $N_a$ counts the advanced fields. DKMS additionally requires $S_{\rm IF}[\mathcal K O]=S_{\rm IF}[O]$.

We now look for a useful way to enforce this last condition.
Define $O_{i,A}\equiv O_A(x_i)$ and its thermal partner $\widetilde O_{i,A}\equiv(\mathcal T_\beta O_i)_A$ such that, following Eq.~\eqref{eq:thermal-translation-ra} 
\begin{equation}
\begin{aligned}
\widetilde O_{i,r}&= \cos\!\left(\tfrac{\beta\hbar}{2}\partial_{t_i}\right) O_{i,r}+\tfrac{i}{2} \sin\!\left(\tfrac{\beta\hbar}{2}\partial_{t_i}\right) O_{i,a},\\
\widetilde O_{i,a}&= 2 i\sin\!\left(\tfrac{\beta\hbar}{2}\partial_{t_i}\right)  O_{i,r} + \cos\!\left(\tfrac{\beta\hbar}{2}\partial_{t_i}\right) O_{i,a}.
\end{aligned}
\label{eq:influence-thermal-partners}
\end{equation}
The tilde includes the thermal translation but not the reflection $\Theta$; thus $\mathcal K O_i=\Theta\widetilde O_i$. Here $\Theta$ acts complex-linearly on Schwinger-Keldysh field configurations, rather than as an antiunitary operator on Hilbert-space states. 
%
Let $F$ and $G$ be products of fields $O_{i,r}$ and $O_{i,a}$, and let $\widetilde F$ and $\widetilde G$ be obtained by replacing every field in those products by its thermal partner $\widetilde O_{i,r}$ and $\widetilde O_{i,a}$. For $\epsilon=\pm1$, the paired combination
\begin{equation}
\mathcal B_\epsilon\equiv F\widetilde G+\epsilon\widetilde F G
\label{eq:thermal-pairing}
\end{equation}
satisfies $\mathcal B_\epsilon[\mathcal K O]=\epsilon\Theta\mathcal B_\epsilon[O]$, using $\mathcal T_\beta\Theta\mathcal T_\beta=\Theta$. It therefore gives an invariant action when multiplied by a derivative kernel that we denote $\widetilde K^\epsilon$, upon matching reflection parity, $\Theta\widetilde K^\epsilon\Theta=\epsilon\widetilde K^\epsilon$. Hence, we obtain the invariant functional\footnote{One can easily check that unitarity and reality are preserved. If both $F$ and $G$ contain an advanced field, each term in \eqref{eq:thermal-pairing} retains at least one untransformed advanced field and therefore satisfies unitarity. For reality, each conversion $r\leftrightarrow a$ introduces a factor of $i$ and changes $N_a$ by one. The required grading is consequently preserved if the coefficient of the seed product $FG$ is real for odd $N_a$ and imaginary for even $N_a$.} 
\begin{equation}\label{eq:influence-kernel-parity}
S_{\rm IF}= \sum_{\epsilon = \pm 1} S_\epsilon[O], \qquad S_\epsilon[O]
=\int dt\,
\left[
\widetilde K^\epsilon(\partial_{t_1},\ldots,\partial_{t_n})
\mathcal B_\epsilon[O]
\right]_{t_1=\cdots=t_n=t}\,.
\end{equation}
In the temporal sector this means
$\widetilde K^\epsilon(-\partial_{t_1},\ldots,-\partial_{t_n})=\epsilon\widetilde K^\epsilon(\partial_{t_1},\ldots,\partial_{t_n})$; spatial contractions must also have the stated reflection parity. 
The kernels $\widetilde K^\pm$ are freely adjustable coefficient functions for these paired combinations.
%

At quadratic order, choose $F=O_{1,a}$ and $G=O_{2,a}$. The two reflection sectors give the paired action
\begin{equation}
S_{\rm pair}^{(2)}
=i\sum_{\epsilon=\pm1}\int d^4x\,
\left[
\widetilde K^\epsilon
\left(O_{1,a}\widetilde O_{2,a}
+\epsilon\widetilde O_{1,a}O_{2,a}\right)
\right]_{x_1 = x_2 =x},
\label{eq:influence-quadratic-action}
\end{equation}
where the coefficients of $\widetilde K^\epsilon$ are real and its parity is given after \eqref{eq:influence-kernel-parity}. The derivatives in $\widetilde K^\epsilon$ act before the fields are evaluated at the same point. The minus sector need not vanish, although its quadratic noise terms cancel modulo integration by parts, leaving a conservative response. For example, $\widetilde K^+=c/2$ gives, to first order in the thermal derivative expansion,
\begin{equation}
S_{{\rm pair},+}^{(2)}
=\int d^4x\left[-\beta\hbar c\,O_a\partial_tO_r+i c\,O_a^2\right]
+\text{higher-derivative terms}.
\label{eq:influence-leading-fdt}
\end{equation}
This displays explicitly how one coefficient fixes both the dissipative response and its noise partner.

At cubic order, the choices $(F,G)=(O_{1,a}O_{2,a},O_{3,a})$ and $(O_{1,r}O_{2,a},O_{3,a})$ give
\begin{align}
S_{\rm pair}^{(3)}
=\sum_{\epsilon=\pm1}\int d^4x\,\Bigl[&
\widetilde K_1^\epsilon
\left(O_{1,a}O_{2,a}\widetilde O_{3,a}
+\epsilon\widetilde O_{1,a}\widetilde O_{2,a}O_{3,a}\right)
\nonumber\\
&+i\widetilde K_2^\epsilon
\left(O_{1,r}O_{2,a}\widetilde O_{3,a}
+\epsilon\widetilde O_{1,r}\widetilde O_{2,a}O_{3,a}\right)
\Bigr]_{x_i=x}.
\label{eq:influence-cubic-action}
\end{align}
The coefficients of $\widetilde K_{1,2}^\epsilon$ are again real, with the same reflection parity. The two ``seed products'' (first and second line of \eqref{eq:influence-cubic-action}) contain three and two advanced fields, respectively, explaining the different factors of $i$. This construction organizes thermal response and noise into DKMS-invariant combinations; we now turn to the implications of this symmetry for equilibrium correlation functions.

\subsection{Thermal constraints on real-time correlators}
\label{subsec:thermal-correlator-constraints}

DKMS constrains system correlators in the stationary thermal regime, after initial transient have decayed. The two-point fluctuation--dissipation theorem (FDT) is the simplest example.
For the quadratic action
\begin{equation}
S^{(2)}
=-\frac12\int d^4x\,
\begin{pmatrix} O_r & O_a \end{pmatrix}
\begin{pmatrix}
0 & \widehat D_A \\
\widehat D_R & -2i\widehat D_K
\end{pmatrix}
\begin{pmatrix} O_r \\ O_a \end{pmatrix},
\label{eq:quadratic-inverse-propagator}
\end{equation}
DKMS fixes the noise operator in terms of the response operators:
\begin{equation}
\widehat D_K
=\frac{1}{4i}
\coth\!\left(\frac{i\beta\hbar\partial_t}{2}\right)
(\widehat D_A-\widehat D_R).
\label{eq:kernel-fdt}
\end{equation}
Inverting the quadratic kernel gives
\begin{equation}
\begin{aligned}
G^K(x,y)-G^K_{\rm initial}(x,y)
&=2i\int d^4z\,
G^R(x,z)\widehat D_K(z)G^A(z,y)\\
&=\frac12\coth\!\left(\frac{i\beta\hbar\partial_{t_x}}{2}\right)
\bigl[G^R(x,y)-G^A(x,y)\bigr].
\end{aligned}
\label{eq:propagator-fdt}
\end{equation}
The initial state fixes the homogeneous term \(G^K_{\rm initial}\). In a stationary thermal environment this term decays if the relevant
modes are damped, leaving the familiar FDT without requiring that the system be prepared in equilibrium.

A stronger consequence follows from the \textit{earliest}- and \textit{latest-time identities}. After the initial-state transients have decayed, the generating functional becomes stationary and invariant under DKMS. The thermal earliest-time identity states that a Schwinger Keldysh correlator vanishes when its earliest insertion is the thermal partner of an
advanced field~\cite{KobesSemenoff1985,Weldon2005,Haehl:2016pec,Crossley:2015evo}. Its DKMS partner, the latest-time identity, follows directly from SK unitarity. In the local derivative expansion the two identities read
\begin{equation}
\begin{aligned}
\left\langle\widetilde O_a(x_e)\prod_j O_{A_j}(x_j)\right\rangle
&=0,\qquad t_e<\min_j t_j,\\
\left\langle O_a(x_l)\prod_j O_{A_j}(x_j)\right\rangle
&=0,\qquad t_l>\max_j t_j ,
\end{aligned}
\label{eq:earliest-latest-time-identities}
\end{equation}
where \(A_j\in\{r,a\}\) and \(\widetilde O_a=(\mathcal T_\beta O)_a\) is expanded to the same order as the action.

The two identities give a criterion for the cancellation of equal time tree diagrams in the stationary thermal regime.

\paragraph{Tree-level cancellation theorem.}
Suppose the Green functions obey the stationary FDT.
At leading thermal derivative order, consider vertices of the form 
\begin{equation}
\mathcal V_{\rm IF}(x)
=\sum_\lambda\mathcal F_\lambda[O_r,O_a](x)\,
O_a(x)\,\widetilde O_a(x),
\qquad
\widetilde O_a=O_a+i\beta\hbar\,\partial_t O_r .
\label{eq:tree-cancellation-vertices}
\end{equation}
The coefficient \(\mathcal F_\lambda\) is a local polynomial. Time derivatives may act on the \(O_r\) fields in \(\mathcal F_\lambda\);
the factors \(O_a\) and \(\widetilde O_a\) outside \(\mathcal F_\lambda\) are taken as written. If the net contribution from the boundary terms vanishes, tree diagrams from these vertices give zero contribution to equal-time \(r\)-type correlators. See \cref{subsec:flat-tree-cancellation} for the proof and examples.

In de Sitter, local equilibrium of the bath fixes the leading relations between vertices, but doesn't establish the stationary FDT for the Green functions. When the relaxation rate \(\Gamma_{\rm sys}(p)\) is much larger than \(H\), the mode can approximately track equilibrium. However, for modes near freeze-out, \(\Gamma_{\rm sys}(p)\sim H\), and the earliest-time
contraction need not vanish. The terms in a DKMS combination can therefore cancel only partially; the smallness of \(\beta H\) alone does not bound the remainder. We quantify this effect in
\cref{subsec:single-field-goldstone-eft,subsec:primordial-non-gaussianity}.

\section{The open EFT of warm inflation}
\label{sec:warm-inflation-eft}

In this Section, we extend the thermal-equilibrium condition imposed on a
stationary open EFT to an expanding de Sitter background. In the flat FLRW
slicing, the metric depends explicitly on cosmic time, and cosmic-time
translations are not isometries. The usual equilibrium description in terms
of a time-independent Gibbs state and a frequency-space KMS relation
therefore does not apply directly to this evolution.\footnote{This does
not preclude de Sitter thermality: the Bunch--Davies state restricted to a
static patch is a KMS state at $\beta_{\rm dS}=2\pi/H$ with respect to
static-patch time translations. This thermality arises from restricting
the state to the observable patch, rather than from integrating out a
separate thermal bath.}
Nevertheless, a bath whose correlation and equilibration times are short
compared with the Hubble time $H^{-1}$ can remain in approximate local
thermal equilibrium.

To formulate the corresponding DKMS condition, we must account for the
action of thermal translations on the time-dependent geometry.
We therefore extend the construction to an enlarged field space in which
the metric transforms together with the matter fields. Projecting onto
a fixed de Sitter background then yields approximate constraints on the
reduced matter theory. We explain this projection in
\cref{subsec:de-sitter-thermal-equilibrium} before applying it to warm inflation.
\Cref{subsec:warm-inflation-regimes} specifies the hierarchy of
scales required for the construction and identifies the warm-inflation
models and regimes that satisfy it. In
\cref{subsec:single-field-goldstone-eft}, we impose the resulting
constraints within the EFT of Inflation to construct a bottom-up
single-field Goldstone EFT. Finally, \cref{subsec:quasi-single-field-eft} develops the
quasi-single-field extension, retaining a dynamical massive mediator
between the inflaton and the bath. We compute the correlators of these
EFTs in \cref{sec:warm-inflation-correlators}.

\subsection{Thermal equilibrium in de Sitter spacetime}
\label{subsec:de-sitter-thermal-equilibrium}


A covariant description of local thermal equilibrium can be formulated on an
auxiliary fluid spacetime with coordinates \(\sigma^A\) following the construction of
\cite{Crossley:2015evo,Glorioso:2017dissipativeII}. It contains two maps
\(X_\pm^\mu(\sigma)\) to the Schwinger--Keldysh branches of physical spacetime
and a local temperature \(T(\sigma)\). The doubled metrics
\(g_{\pm\mu\nu}\) and matter fields \(\phi_\pm\) pull back as
\begin{equation}
\begin{aligned}
h_{\pm AB}(\sigma)
&=
\partial_A X_\pm^\mu \, 
\partial_B X_\pm^\nu \,
g_{\pm\mu\nu}(X_\pm), \qquad \mathrm{and} \qquad  \varphi_\pm(\sigma)
=
\phi_\pm(X_\pm)\,,
\end{aligned}
\label{eq:fluid-pullbacks}
\end{equation}
with 
\begin{align}\label{eq:bath-velocity-thermal-vector}
u_\pm^\mu
=
\frac{\partial_0X_\pm^\mu}{\sqrt{-h_{\pm00}}},
\qquad \mathrm{and} \qquad
\beta_\pm^\mu
=
\frac{u_\pm^\mu}{T}.
\end{align}
Physical-spacetime diffeomorphisms and fluid-spacetime reparametrizations are
coordinate redundancies, whereas \(T\) and \(u^\mu\), including their
fluctuations, describe physical bath degrees of freedom, while a hydrodynamic-frame
choice fixes how these variables are organized in the derivative
expansion \cite{Crossley:2015evo}.

DKMS is imposed on this complete doubled description before any gauge choice
or truncation of the bath sector. 
For the reduced EFT considered below, we first truncate the physical bath
fluctuations by setting
\(\delta T=\delta u^\mu=0\). We further take the remaining background temperature to
be spatially homogeneous and slowly varying,
\begin{equation}\label{eq:homogeneous-temperature-hierarchy}
\partial_i\bar T=0,
\qquad
\frac{\dot{\bar T}}{H\bar T}\ll1,
\end{equation}
so that \(\bar T(t)\simeq T\) within each microscopic time window. This is a
physical restriction on the bath sector, rather than a coordinate or frame
choice.
We then choose the same bath-comoving gauge on the two branches,
\begin{equation}
X_\pm^\mu(\sigma)
=
\sigma^A\delta_A{}^\mu
\equiv x^\mu,
\qquad
u_\pm^\mu
=
\left(
\frac{1}{\sqrt{-g_{\pm00}}},
\boldsymbol 0
\right).
\label{eq:coincident-comoving-coordinates}
\end{equation}
The auxiliary fluid coordinates and pullback maps are then no longer needed
as independent variables, and the theory can be written locally in the
single physical coordinate \(x^\mu\).

DKMS shifts the two Schwinger--Keldysh branches in opposite directions
along the thermal flow, taking them out of the common reference gauge.
Restoring this gauge requires a separate compensating diffeomorphism
on each branch. It is therefore most transparent to impose DKMS before
projecting onto a fixed background. In the bath-comoving gauge and the
local-temperature approximation,
\(\beta^\mu_{\pm}=(\beta/\sqrt{-g_{\pm00}},\mathbf0)\), and the DKMS symmetry acts on operators through
\begin{equation}
\mathcal K O_\pm(t,\mathbf x_\pm)
=
\Theta\,
O_\pm
\left(t \pm\frac{i\beta}{2\sqrt{-g_{\pm00}}},\mathbf x_\pm\right).
\label{eq:comoving-thermal-shift}
\end{equation}
Here \(O_\pm\in\{\phi_\pm; \, g_{\pm\mu\nu}\}\) with $\phi$ denoting the matter fields. For de Sitter spacetime, we may then first adopt the minisuperspace truncation
\(g_{\pm\mu\nu}=\operatorname{diag}(-1,a_\pm^2,a_\pm^2,a_\pm^2)\).
Then \(O_\pm\in\{\phi_\pm,a_\pm\}\) and \(\sqrt{-g_{\pm00}}=1\), so we arrive at a
two-scalar model which is closed under the simple form DKMS given in \cref{eq:dkms-branch-transformation}.

Finally, we take the decoupling limit by neglecting metric
fluctuations while retaining the clock fluctuations,
\begin{equation}\label{eq:flrw-branch-metrics}
g_{\pm\mu\nu}
=
g_{r\mu\nu}\pm\frac12g_{a\mu\nu}
\ \xrightarrow{\ \mathrm{decoupling}\ }\
g_{r\mu\nu},
\qquad
g_{r\mu\nu}=\operatorname{diag}(-1,a^2(t),a^2(t),a^2(t)).
\end{equation}
On this background, $a_+=a_-=a=e^{Ht}$. The opposite thermal
shifts in \cref{eq:comoving-thermal-shift} give
\begin{equation}
\left.(\mathcal T_\beta \, a)\right|_{a_+=a_-=a}
=
\frac{a(t+i\beta/2)+a(t-i\beta/2)}{2}
=
a(t)\cos\!\left(\frac{\beta H}{2}\right).
\label{eq:quadratic-decoupling-map}
\end{equation}
The difference of the shifted scale factors $a_+$ and $a_-$ is
$2ia(t)\sin(\beta H/2)$, so the transformation generates an
advanced scale factor even when $a_a=0$ initially. Exact DKMS invariance, when present, holds in the complete dynamical-gravity theory. The fixed-background matter-only EFT inherits only the projected constraint described below.

\paragraph{Projected local DKMS}

We distinguish the idealized exact-equilibrium construction from the physical
regime studied in the remainder of this paper. In the former, DKMS is imposed on
the complete gravity--matter--bath system before the decoupling limit is taken.
In the latter, DKMS is used as an approximate constraint on a bath in local
thermal equilibrium on a fixed de Sitter background. 
In their common adiabatic regime, the two descriptions give the same leading
constraints on the response and noise kernels. Over the bath correlation time,
which is of order \(\beta\), and its equilibration time \(\tau_{\rm th}\), the
background changes by relative amounts \(\mathcal{O}(\beta H,H\tau_{\rm th})\). For
horizon-scale processes,
\begin{equation}
\beta H\ll1,
\qquad
H\tau_{\rm th}\ll1,
\label{eq:projected-local-dkms-hierarchy}
\end{equation}
which is the de Sitter specialization of the local-equilibrium hierarchy
\(\beta,\tau_{\rm th}\ll\tau_{\rm sys}\), with
\(\tau_{\rm sys}\sim H^{-1}\).

We therefore impose DKMS perturbatively on the fixed-background EFT. At the
leading order in the joint derivative and semiclassical expansion, the
transformation in \cref{eq:dkms-branch-transformation} reduces to
\begin{equation}
\begin{aligned}
\mathcal K\phi_r(t,\mathbf x)
&=\phi_r(-t,\mathbf x),\qquad
\mathcal K\phi_a(t,\mathbf x)
=\phi_a(-t,\mathbf x)
-i\beta\partial_t\phi_r(-t,\mathbf x),
\end{aligned}
\label{eq:projected-local-dkms-map}
\end{equation}
together with 
\begin{align}
\mathcal K a(t)
&=a(-t),
\qquad\text{equivalently}\qquad H\longrightarrow-H .
\label{eq:projected-local-dkms-scale-factor}
\end{align}
%
Although the scale factor is a prescribed background rather than a
dynamical field, we formally transform it as $a(t)\to a(-t)$ when imposing
the constraint. This transformation is inherited from the metric
transformation in the full theory; it does not restore the metric
fluctuations needed for exact DKMS invariance.
We define the \textbf{projected local DKMS constraint} by requiring the leading fixed-background influence functional to be invariant under Eqs. \eqref{eq:projected-local-dkms-map} and \eqref{eq:projected-local-dkms-scale-factor}. Departures from equilibrium within each microscopic time window are then suppressed by \(\mathcal{O}(\beta H,H\tau_{\rm th})\), while the derivative expansion of the thermal translation is organized by \(\beta\partial_t\). 
Consequently, the exact DKMS construction
and the projected local DKMS description have the same leading limit. Their pairwise differences begin at \(\mathcal{O}(\beta H,\beta\partial_t)\), together with the finite-equilibration correction \(\mathcal{O}(H\tau_{\rm th})\). 
The construction below reproduces the same leading local constraint.
Its agreement with the full DKMS theory beyond this order would require
a separate comparison of the subleading terms.


\subsection{Warm inflation and the regime of thermal equilibrium}
\label{subsec:warm-inflation-regimes}


Warm inflation describes an inflationary phase in which the rolling
inflaton continuously transfers energy to radiation. At the homogeneous
level, its background evolution is governed by
\cite{Berera:1995ie,Berera:2008ar}
\begin{equation}
\ddot\phi_0+(3H+\Upsilon)\dot\phi_0+V'(\phi_0)=0,
\qquad
\dot\rho_R+4H\rho_R=\Upsilon\dot\phi_0^2,
\qquad
\rho_R=\frac{\pi^2}{30}g_*T^4,
\label{eq:warm-background}
\end{equation}
where \(\Upsilon\) is the low-frequency dissipation coefficient for the
homogeneous inflaton and \(g_*\) is the effective number of relativistic
degrees of freedom.\footnote{In the minimal Markovian model with a
canonically normalized scalar perturbation, the 
EFT
coefficient \(\gamma\) may be identified with \(\Upsilon\). More
generally, the two need not coincide: a kinetic coefficient \(Z\) gives the
physical damping rate \(\gamma/Z\), while temperature-dependent dissipation
and radiation perturbations introduce additional terms.}
Defining \(Q\equiv\Upsilon/(3H)\), the quasi-steady warm attractor satisfies
\begin{equation}
3H(1+Q)\dot\phi_0\simeq-V'(\phi_0),
\qquad
4H\rho_R\simeq\Upsilon\dot\phi_0^2,
\qquad
\rho_R\simeq\frac{3Q}{4}\dot\phi_0^2.
\label{eq:warm-attractor}
\end{equation}
Thus \(T\gg H\) is compatible with a subdominant radiation component. The
condition \(\rho_R\ll3M_{\rm Pl}^2H^2\) gives the window \footnote{This bound does not impose a universal maximum on \(T/H\). At fixed slow-roll parameters, thermal enhancement of the scalar
spectrum can lower the Hubble scale required to reproduce the observed scalar amplitude, allowing a larger \(T/H\) while radiation remains subdominant. The normalization inferred from vacuum fluctuations
therefore cannot be applied unchanged to warm inflation. For example, the model of Ref.~\cite{Berghaus:2019whh} can realize
\(T/H\sim10^7\).}
\begin{equation}
H\ll T\ll
\left(\frac{90}{\pi^2g_*}\right)^{1/4}(M_{\rm Pl}H)^{1/2},
\label{eq:temperature-window}
\end{equation}
On the attractor,
\(\rho_R/\rho_\phi=\mathcal{O}[\epsilon_H Q/(1+Q)]\). For simplicity, we take all
microscopic masses and couplings to be constant. The only time-dependent
environmental parameter is \(T\), which changes negligibly within a Hubble
time, \(|\dot T|/T\ll H\).

\paragraph{Direct coupling.} Microscopic realizations fall into two broad classes. In the first class,
the inflaton couples directly to light radiation fields. This economical
setup can generate efficient dissipation, but the same interactions
generally induce radiative and thermal corrections to the inflaton
potential. The central model-building challenge is therefore to sustain the
radiation  without spoiling slow roll. The Warm Little Inflaton
construction provides one solution: collective symmetry breaking protects
the potential while allowing direct couplings to light fields
\cite{BasteroGil:2016qru}. These light fields may be treated as part of the
environment and integrated out, yielding a generally nonlocal
Schwinger--Keldysh influence functional for the inflaton perturbation.
We assume that this influence functional admits a local expansion on Hubble
scales. When the eliminated radiation sector remains close to local
equilibrium, the projected local DKMS constraint can be imposed to the inflaton field. We denote by
\(\Gamma_{\rm th}\equiv\tau_{\rm th}^{-1}\) the slowest relaxation rate
in the sector eliminated in a single-field description, with
\(\tau_{\rm th}\) the corresponding relaxation time. Under the assumptions
above, this requires \(\Gamma_{\rm th}\gg H\) and
\(\beta H\ll1\). The first condition allows the environment to relax within
a Hubble time, while the second makes the inverse temperature short compared
with the same macroscopic time scale.

\paragraph{Two stage models.} The second class employs a two-stage interaction. The inflaton couples to an
intermediate field \(X\), which in turn couples to or decays into light 
fields \(Y\), schematically
\begin{equation}
\phi\longrightarrow X\longrightarrow Y.
\label{eq:two-stage}
\end{equation}
This separation can suppress dangerous thermal corrections to the inflaton
potential while retaining dissipation
\cite{Moss:2006gt,BasteroGil:2010pb,BasteroGil:2012cm}. 
Two independent questions determine the appropriate EFT: whether
interactions maintain the $X$ sector in local thermal equilibrium with
the $Y$ bath, and whether the propagation of $X$ must be retained
explicitly at the frequencies described by the EFT. For $m_X\lesssim T$,
the equilibrium abundance of on-shell $X$ particles is not Boltzmann
suppressed. However, this mass hierarchy does not establish that $X$
actually reaches local thermal equilibrium with the bath: its relaxation
must also be sufficiently rapid compared with the evolution of the
background. The condition $m_X\lesssim T$ is therefore insufficient
on its own to justify imposing the projected local DKMS constraint
on the $X$ sector.
We further define the slowest relaxation rate of the light \(Y\) bath as \(\Gamma_Y\equiv\tau_Y^{-1}\), with \(\tau_Y\) the corresponding relaxation time, and require \(\Gamma_Y\gg H\) for \(Y\) to remain close to local equilibrium.

These relaxation conditions do not determine the field content of the EFT.
If \(m_X\gg H\), the mediator pole lies outside the horizon-scale dynamics and
\(X\) may be integrated out together with \(Y\). In this single-field
description, \(\Gamma_{\rm th}\) denotes the slowest relaxation rate in the
complete eliminated \(X+Y\) sector; the projected local DKMS constraint then
requires \(\Gamma_{\rm th}\gg H\) and \(\beta H\ll1\). If instead
\(m_X/H=\mathcal{O}(1)\), we retain \(X\) and integrate out only \(Y\). Because \(Y\)
couples directly to \(X\), its elimination generates bath-induced terms for
\(X\), while the inflaton--\(X\) interaction remains explicit. Accordingly, when \(\Gamma_Y\gg H\) and \(\beta H\ll1\), the projected local DKMS constraint is imposed only on the \(X\) sector and not directly on the inflaton sector.

The situation is different in the commonly studied low-temperature regime
\(m_X\gg T\). The equilibrium thermal population of \(X\) is then
Boltzmann suppressed, and dissipation is transmitted mainly by virtual
mediator modes, with a possible narrow on-shell contribution in part of
parameter space. Rapid relaxation of the light \(Y\) bath alone does not
guarantee that the inflaton kernels obtained after eliminating the virtual
mediator obey a local DKMS relation: those kernels also contain the response
of \(X\), so equilibrium of \(Y\) does not establish detailed balance for the
complete eliminated \(X+Y\) sector. Without the additional UV assumption
that the \(X\)-dependent kernels obey local detailed balance, there is no
basis for imposing the projected local DKMS constraint either on the
single-field EFT obtained by eliminating \(X\) or on the \(X\) sector when it
is retained.\\

The resulting classification is summarized in
\cref{tab:warm-regimes}.
\begin{table}[h!]
\centering
\scriptsize
\sloppy
\setlength{\tabcolsep}{2pt}
\renewcommand{\arraystretch}{1.25}
\begin{tabular}{
p{0.15\linewidth}
p{0.195\linewidth}
p{0.195\linewidth}
p{0.195\linewidth}
p{0.195\linewidth}
}
\hline
{\centering Model and regime\par}
& {\centering Single-field:\\with DKMS\par}
& {\centering Single-field:\\without DKMS\par}
& {\centering Quasi-single-field:\\DKMS on \(X\)\par}
& {\centering Quasi-single-field:\\without DKMS\par} \\
\hline

{\centering Direct coupling\par}
& {\centering
  \(H/\Gamma_{\rm th}\ll1\),\\
  \(\beta H\ll1\)
  \par}
& {\centering
  \(H/\Gamma_{\rm th}\not\ll1\)\\
  or \(\beta H\not\ll1\)
  \par}
& {\centering \(\times\)\par}
& {\centering \(\times\)\par} \\
\hline

{\centering
  Two stage:\\
  thermal mediator\\
  \(m_X\lesssim T\)
  \par}
& {\centering
  \(H/m_X\ll1\),\\
  \(H/\Gamma_{\rm th}\ll1\),\\
  \(\beta H\ll1\)
  \par}
& {\centering
  \(H/m_X\ll1\),\\
  \(H/\Gamma_{\rm th}\not\ll1\)\\
  or \(\beta H\not\ll1\)
  \par}
& {\centering
  \(m_X/H=\mathcal{O}(1)\),\\
  \(H/\Gamma_Y\ll1\),\\
  \(\beta H\ll1\)
  \par}
& {\centering
  \(m_X/H=\mathcal{O}(1)\),\\
  \(H/\Gamma_Y\not\ll1\)\\
  or \(\beta H\not\ll1\)
  \par} \\
\hline

{\centering
  Two stage:\\
  virtual mediator\\
  \(m_X\gg T\)
  \par}
& {\centering \(\times\)\par}
& {\centering \(H/m_X\ll1\)\par}
& {\centering \(\times\)\par}
& {\centering \(m_X/H=\mathcal{O}(1)\)\par} \\
\hline
\end{tabular}
\caption{Single- and quasi-single- field EFT regimes for the warm-inflation models
considered here, under the assumptions stated in the text. In the quasi-single-field
columns, the projected local DKMS constraint refers only to the \(X\) sector
induced by the eliminated \(Y\) bath. A cross denotes a description not used
in the corresponding regime.}
\label{tab:warm-regimes}
\end{table}
More generally, the projected local DKMS constraint applies when the relevant
environmental sector is locally equilibrated and relaxes rapidly.
Direct-coupling and thermally populated two-stage models provide natural
realizations when the relaxation hierarchies above hold, but neither class
satisfies the constraint automatically. Conversely, a virtual-mediator model
could satisfy it if the complete eliminated \(X+Y\) sector obeyed local
detailed balance; this is an additional UV assumption beyond the scope
considered here. The projected local DKMS constraint should therefore be
viewed as a general consistency condition for the broad subclass of
warm-inflation models with a locally equilibrated environment, rather than
as a universal constraint on warm inflation. In particular, the quasi-single-field
calculation considered in \cref{subsec:quasi-single-field-eft} does not require this constraint.
The dissipative and noise coefficients may be treated as independent EFT
data; DKMS only relates them, allowing their ratio to be interpreted as the temperature \(T=\beta^{-1}\). 


\subsection{Single-field Goldstone EFT}
\label{subsec:single-field-goldstone-eft}

We now construct the single-field open EFT appropriate to the locally
equilibrated regimes identified in
\cref{subsec:warm-inflation-regimes}. The closed, unitary sector is
described by the standard EFT of inflation (EFToI)
\cite{Cheung:2007st}, while integrating out the thermal environment generates
an influence functional constrained by projected local DKMS.

In single-field inflation, unitary gauge removes the explicit inflaton
fluctuation by choosing constant-inflaton hypersurfaces as the time slicing;
the scalar degree of freedom is then encoded in the metric. Restricting for
simplicity to operators constructed from \(\delta g^{00}\), the gravitational
effective action is
\begin{equation}
\begin{aligned}
S
=\int d^4x\sqrt{-g}\bigg[&
\frac{M_{\rm Pl}^2}{2}R[g]
-M_{\rm Pl}^2\bigl(3H^2(t)+\dot H(t)\bigr)
+M_{\rm Pl}^2\dot H(t)\,g^{00}
\\
&+\frac{M_2^4(t)}{2!}(\delta g^{00})^2
+\frac{M_3^4(t)}{3!}(\delta g^{00})^3+\cdots\bigg],
\qquad
\delta g^{00}=g^{00}+1 .
\end{aligned}
\label{eq:unitary-gauge-inflation-action}
\end{equation}
Here we have omitted higher-derivative operators involving the extrinsic curvature. The
inflationary background selects a preferred time slicing and therefore
spontaneously breaks time diffeomorphisms. The St\"uckelberg trick restores
them explicitly by introducing the Goldstone mode through
\(t\rightarrow t+\pi\). In the decoupling limit,
\begin{equation}
\delta g^{00}\longrightarrow
g^{\mu\nu}\partial_\mu(t+\pi)\partial_\nu(t+\pi)+1
=
-2\dot\pi-\dot\pi^{2}
+\frac{(\partial_i\pi)^2}{a^2}.
\label{eq:goldstone-stueckelberg-replacement}
\end{equation}
This is the basic building block of the Goldstone EFT. Neglecting the
slow-roll variation of the Wilson coefficients at the order of interest,
the action depends on \(\pi\) only through derivatives and therefore has an
approximate shift symmetry, \(\pi\rightarrow\pi+\epsilon\).

For the open-system formulation, we double the Goldstone field and work in
the Schwinger--Keldysh \(r/a\) basis. The quadratic unitary action is
\begin{equation}
\begin{aligned}\label{eq:unitary-goldstone-quadratic-action}
S^{(2)}_{\mathrm U}
&=
\int d^4x\,a^3 f_\pi^4
\left[
\dot\pi_a\dot\pi_r
-\frac{c_s^2}{a^2}
\partial_i\pi_a\partial_i\pi_r
\right],
\end{aligned}
\end{equation}
with 
\begin{align}\label{eq:goldstone-normalization-and-sound-speed}
f_\pi^4
&=
-2M_{\rm Pl}^2\dot H+4M_2^4,
\qquad\mathrm{and}\qquad 
c_s^2
=
\frac{-2M_{\rm Pl}^2\dot H}{f_\pi^4}.
\end{align}
The corresponding cubic unitary vertices are
\begin{equation}
\begin{aligned}
S^{(3)}_{\mathrm U}
=
\int d^4x\,a^3\bigg\{&
c_1\left(
3\dot\pi_r^{2}\dot\pi_a
+\frac14\dot\pi_a^{3}
\right)
+
\frac{c_2}{a^2}
\left[
\dot\pi_a(\partial_i\pi_r)^2
+2\dot\pi_r\partial_i\pi_r\partial_i\pi_a
+\frac14\dot\pi_a(\partial_i\pi_a)^2
\right]
\bigg\},
\end{aligned}
\label{eq:unitary-goldstone-cubic-action}
\end{equation}
with
\begin{align}\label{eq:unitary-cubic-clock-coefficients}
    c_1&=2M_2^4-\frac43M_3^4,
\qquad \mathrm{and}\qquad
c_2=-2M_2^4 .
\end{align}
The canonically normalized field is \(\pi^c=f_\pi^2\pi\), and its cubic
couplings are
\begin{equation}
g_1\equiv\frac{c_1}{f_\pi^6},
\qquad \mathrm{and} \qquad
g_2\equiv\frac{c_2}{f_\pi^6}
=
\frac{c_s^2-1}{2f_\pi^2}.
\label{eq:canonical-goldstone-cubic-couplings}
\end{equation}

We now turn to the influence functional generated by integrating out the
thermal environment and impose DKMS in the bath comoving frame.
In the reduced description, the influence functional preserves the diagonal shift symmetry \cite{Hongo:2018open, Salcedo:2024smn}. An undifferentiated \(\pi_r\) is therefore excluded at the
order considered here, whereas
\(\pi_a\), \(\dot\pi_a\), \(\partial_i\pi_a\),
\(\dot\pi_r\), and \(\partial_i\pi_r\) are allowed building blocks.\footnote{Unlike Ref.~\cite{Salcedo:2024smn}, we do not restrict the
interactions to Lorentz-invariant contractions of the clock
fields alone, since the thermal environment provides an
independent timelike vector \(u_B^\mu\).}
Under diagonal time translations and time reversal, the Goldstone transforms
nonlinearly, respectively
\begin{equation}
\begin{aligned}
\pi(t,\mathbf x)
&\longrightarrow
\pi(t+\epsilon,\mathbf x)+\epsilon, \qquad \text{(diagonal time translation)}
\\
\pi(t,\mathbf x)
&\longrightarrow
\pi(-t,\mathbf x)-2t . \qquad \,\,\, \,\text{(time reversal)}
\end{aligned}
\label{eq:goldstone-transformations}
\end{equation}
Combining time reversal with opposite imaginary-time translations on the
two branches gives
\begin{equation}
\pi_\pm(t,\mathbf x)
\longrightarrow
\pi_\pm\!\left(
-t\pm\frac{i\beta}{2},\mathbf x
\right) -2t\pm\frac{i\beta}{2}
.
\label{eq:goldstone-dkms}
\end{equation}
It is more transparent to impose the DKMS constraint on the clock fields
\(\phi_r=t+\pi_r\) and \(\phi_a=\pi_a\), which transform linearly as ordinary
scalars. We may therefore use the kernel construction of
\cref{subsec:influence-functional-construction} and substitute the Goldstone decomposition
afterwards:
\begin{equation}
\phi_a=\pi_a,
\qquad
\dot\phi_r=1+\dot\pi_r,
\qquad
\partial_i\phi_r=\partial_i\pi_r .
\label{eq:goldstone-clock-decomposition}
\end{equation}
The diagonal shift symmetry excludes an undifferentiated \(\phi_r\) from the kernels. The constant term in \(\dot\phi_r\), however, generates lower-order
Goldstone terms, including the dissipative tadpole. Their treatment is specified below. The full derivative expansion is given in \cref{app:dkms-kernel-construction}.

\begin{tcolorbox}[title=\textbf{Power counting.},colback=black!4,
colframe=black!55,
colbacktitle=black!12,
coltitle=black, breakable]
After performing the clock decomposition, we use
\(\pi^c=f_\pi^2\pi\) and rename the canonical fluctuation \(\pi^c\) as
\(\pi\). From this point onward, \(\pi\) denotes the canonical field, and
constant normalization factors are absorbed into the influence coefficients.
Before displaying the influence functional, we specify the assumptions used for power counting.
\begin{itemize}
\item
Let \(\Lambda_{\rm UV}\) be the lowest microscopic scale limiting the
analyticity of the local kernels, and let \(\tilde K_n\) denote a coefficient
multiplying \(n\) time derivatives. During inflation, the characteristic evolution rate is of order \(H\). Assuming the Wilson coefficients obey the natural derivative hierarchy gives
\begin{equation}
\frac{\tilde K_{n+1}H^{n+1}}
     {\tilde K_nH^n}
=
\mathcal{O}\!\left(\frac{H}{\Lambda_{\rm UV}}\right)\ll1.
\label{eq:derivative-hierarchy}
\end{equation}
Operators with additional derivatives are more irrelevant in the Wilsonian expansion, and their effects are suppressed by the microscopic cutoff.\footnote{At any field order, the derivative coefficients of a localized influence kernel are moments of the corresponding connected bath correlators \cite{LopezNacir:2011kk}. If these correlators are short-lived and their moments have natural sizes, additional derivatives are suppressed by the microscopic
memory scale. The identification \(\Lambda_{\rm UV}\sim\Gamma_{\rm th}\) applies when bath relaxation controls
this scale. At quadratic order, a familiar example is the causal retarded response, whose reactive and dissipative parts are related by the Kramers--Kronig relation \cite{Toll:1956causality}.}

\item
A separate statistical hierarchy governs the two Schwinger--Keldysh fields \cite{Firat:2025upx}:
\begin{equation}
\frac{\pi_a}{\pi_r}=\mathcal{O}(\beta H).
\label{eq:sk-field-hierarchy}
\end{equation}
The imaginary quadratic action weights response-field fluctuations, while
the real action determines which average-field configurations contribute
coherently. Requiring both contributions to be of order unity gives
\(\pi_a/\pi_r\sim\Gamma_{\rm sys}/T\). For the freeze-out modes considered here,
\(\Gamma_{\rm sys}\sim H\), yielding
\eqref{eq:sk-field-hierarchy}. 

\item
Spatial derivatives must be counted independently. Denoting the
characteristic physical momentum by \(p_c\), with \(p=c_sk/a\), spatial
locality requires
\begin{equation}
\frac{p_c}{\Lambda_{\rm UV}}\ll1.
\label{eq:spatial-derivative-hierarchy}
\end{equation}
Dissipation modifies the dispersion relation, so the characteristic
momentum and frequency need not scale in the same way.

\item
We also assume that the cubic environmental response is small enough that
its lower-order Goldstone descendants do not significantly shift the
leading quadratic action, and that its cubic interactions remain
perturbative. This is an additional assumption about the field expansion.
It can arise in weakly coupled UV realizations in which higher-order bath
responses carry additional powers of the system--environment coupling.
\end{itemize}
\end{tcolorbox}

\paragraph{Quadratic action}
\label{par:goldstone-quadratic-action}

For the quadratic clock terms without spatial derivatives, we use
the DKMS pairing of \cref{subsec:influence-functional-construction}, with the FLRW
volume factor included in the first entry:\footnote{When the bath
is integrated out on a common curved background with metric \(h\), the
bilocal influence functional has one covariant volume element at each
insertion. In the contact expansion,
\(\delta_h^{(4)}(x,x')=\delta^{(4)}(x-x')/\sqrt{-h(x')}\) removes the
second integration and its measure. The local term therefore carries a
single factor \(\sqrt{-h}=a^3\) in FLRW; contracting one pair of spatial
derivatives adds \(a^{-2}\) and leaves \(a\).}
\begin{align}\label{eq:quadratic-clock-seeds}
    F=a^3(t_1)\phi_{a}(t_1)\,,\qquad\qquad G=\phi_{a}(t_2)\,,
\end{align}
such that the paired integrand is 
\begin{equation}
i\left(
\tilde K^\pm
\left\{
a^3(t_1)\phi_a(t_1)\widetilde\phi_a(t_2)
\pm
[\widetilde a(t_1)]^3\widetilde\phi_a(t_1)\phi_a(t_2)
\right\}
\right)_{t_1=t_2=t}.
\label{eq:quadratic-clock-kernel-pairing}
\end{equation}
As in \cref{eq:thermal-pairing}, the tilde replaces each factor by its
thermal partner. The derivative kernel acts before the times are
identified. The plus and minus combinations require even and odd
kernels, respectively.

We now project onto the fixed background as in
\cref{subsec:de-sitter-thermal-equilibrium}. At leading order in $\beta H$,
the volume factor and its thermal partner both reduce to $a^3$ by
\cref{eq:quadratic-decoupling-map}. Using
$\widetilde\phi_a=\phi_a+i\beta\dot\phi_r+\cdots$, we can therefore
read off the leading local terms directly from the same pairing as
in \cref{eq:influence-leading-fdt}. In a basis with the
leading odd derivative acting on the second entry,
\begin{equation}
\tilde K^+(\partial_{t_2})=\frac12\tilde K_0+\cdots,
\qquad
\tilde K^-(\partial_{t_2})=\frac12\tilde K_1\partial_{t_2}+\cdots.
\label{eq:clock-kernel-leading-coefficients}
\end{equation}
The even kernel gives
\begin{equation}\label{eq:clock-even-kernel-action}
S_{\rm IF,+}^{(2)}
=
\int d^4x\,a^3\tilde K_0
\left[-\beta\phi_a\dot\phi_r+i\phi_a^2\right]+\cdots.
\end{equation}
Thus a single coefficient fixes the friction and white noise, with
$\gamma\equiv\beta\tilde K_0$ after absorbing the clock normalization
into the coefficients.

At the same order in the thermal expansion, the two noise terms
in the minus combination cancel. The remaining terms have one
$a$-field and one $r$-field. With the derivative in $\tilde K^-$
acting on the second insertion, they give
\begin{equation}\label{eq:clock-odd-kernel-action}
\begin{aligned}
S_{\rm IF,-}^{(2)}
&=
\frac{\beta\tilde K_1}{2}\int d^4x\,a^3
\left(
\dot\phi_a\dot\phi_r-\phi_a\ddot\phi_r
\right)
\\
&=
\beta\tilde K_1\int d^4x\,a^3
\left(
\dot\phi_a\dot\phi_r+\frac{3H}{2}\phi_a\dot\phi_r
\right),
\end{aligned}
\end{equation}
where the second line follows by integration by parts. In the
stationary limit $H=0$, this is a purely kinetic correction.
On FLRW, differentiating the volume factor also produces a term
with the same field structure as the friction term. Its coefficient
is fixed by the kinetic correction and carries no independent noise
coefficient at this order. We absorb the kinetic correction into
the matched normalization and sound speed, working in the
perturbative regime $\beta|\tilde K_1|\ll1$. We neglect the
expansion-dependent correction to the friction coefficient when
$H|\tilde K_1/\tilde K_0|\ll1$.

We now expand about the rolling solution, using
$\phi_a=\pi_a$ and $\dot\phi_r=1+\dot\pi_r$ before canonical
normalization. The constant part of $\dot\phi_r$ in the friction
term gives a contribution linear in $\pi_a$. It is part of the
dissipative force in the background equation. The sum of all terms
linear in $\pi_a$ vanishes when the background solves the full
open-system equation of motion, as discussed in
\cref{subsec:direct-bath-coupling}. Combining the remaining terms with
the canonically normalized unitary action gives
\begin{equation}
S^{(2)}
=
\int d^4x\,a^3
\left[
\dot\pi_a\dot\pi_r
-\frac{c_s^2}{a^2}\partial_i\pi_a\partial_i\pi_r
-\gamma\pi_a\dot\pi_r
\right]
+S_{aa},
\label{eq:goldstone-quadratic-action}
\end{equation}
where $\gamma$ and $c_s$ are the matched coefficients and $S_{aa}$
is the quadratic noise term.

For the power-spectrum calculation, we keep the friction term in
\cref{eq:goldstone-quadratic-action} local in time, with a constant coefficient $\gamma$,
while retaining the frequency dependence of the thermal noise.
In the stationary construction, this is the Ohmic choice: the
dissipative response is proportional to frequency. To see how this
choice fixes the noise, recall that the even kernel enters the
response multiplied by $\sin(\beta\partial_t/2)$ and the noise
multiplied by $\cos(\beta\partial_t/2)$. Choosing
\begin{equation}
\tilde K^+(\partial_t)
=
\frac{\gamma}{4}
\frac{\partial_t}{\sin\!\left(\frac{\beta\partial_t}{2}\right)}
=
\frac{\gamma}{2\beta}+\cdots
\label{eq:ohmic-even-kernel}
\end{equation}
cancels the sine in the response and leaves the friction term
$-\gamma\pi_a\dot\pi_r$. In the noise, the cosine combines with
the inverse sine to give a cotangent. Using this stationary
noise operator with the leading FLRW volume factor gives
\begin{equation}
S_{aa}
=
\frac{i}{2}\int d^4x\,a^3\,
\pi_a
\frac{\gamma\partial_t}
{\tan\!\left(\frac{\beta\partial_t}{2}\right)}
\pi_a .
\label{eq:goldstone-thermal-noise-action}
\end{equation}
In frequency space, the operator between the two $\pi_a$ fields
is $\gamma\omega\coth(\beta\omega/2)$, which tends to
$2\gamma/\beta$ at low frequency. Equivalently, its
time-derivative expansion gives
\begin{equation}
S_{aa}
=
\frac{i}{2}\int d^4x\,a^3
\left[
\frac{2\gamma}{\beta}\pi_a^2
-\frac{\beta\gamma}{6}\pi_a\partial_t^2\pi_a
+\cdots
\right].
\label{eq:goldstone-noise-derivative-expansion}
\end{equation}
Keeping only the first term gives white noise and recovers the
leading local influence action
\begin{equation}
S_{\mathrm{IF}}^{(2),\mathrm{LO}}
=
\int d^4x\,a^3
\left[
-\gamma\pi_a\dot\pi_r
+\frac{i\gamma}{\beta}\pi_a^2
\right].
\label{eq:goldstone-leading-fdt}
\end{equation}
Projected local DKMS fixes the relation between friction and
white noise in this last expression. Positivity of the leading
noise term requires $\gamma\geq0$ for $\beta>0$. The
power-spectrum calculation compares this white-noise limit with
\cref{eq:goldstone-thermal-noise-action} at fixed friction, isolating the effect of the
frequency dependence of the noise within the chosen model.

\paragraph{Cubic interactions.}

We retain two cubic DKMS combinations. The first generates
$\pi_a^3$ and its partners with time derivatives. The second
generates the interactions with one contracted pair of spatial
derivatives. In the original clock normalization, these
combinations are
\begin{equation}
\begin{aligned}
&
\int d^4x\,a^3\tilde K_{\mathrm T}^+
\Big[
\phi_a(t_1)\phi_a(t_2)\widetilde\phi_a(t_3)
+
\widetilde\phi_a(t_1)\widetilde\phi_a(t_2)\phi_a(t_3)
\Big]_{t_1=t_2=t_3=t}\, ,
\\
&
\int d^4x\,ia\tilde K_\nabla^+
\Big[
\partial_i\phi_r(t_1)\,\partial_i\phi_a(t_2)\,
\widetilde\phi_a(t_3)
+
\partial_i\widetilde\phi_r(t_1)\,
\partial_i\widetilde\phi_a(t_2)\,\phi_a(t_3)
\Big]_{t_1=t_2=t_3=t}
+\text{permutations} \, .
\end{aligned}
\label{eq:two-cubic-dkms-combinations}
\end{equation}
As in the quadratic action, the tilde denotes the thermal partner
of a field, and the times are set equal after the derivative
operators have acted. The spatial combination carries a factor
of $a$ because contracting the two gradients supplies $a^{-2}$
relative to the volume factor $a^3$.

After substituting the clock decomposition and canonically
normalizing the Goldstone, the terms cubic in the fluctuations are
\begin{equation}
\begin{aligned}
S_{\mathrm T}^{(3)}
={}&
g_{\mathrm T}\int d^4x\,a^3
\left[
\pi_a^3
+\frac{3i\beta}{2}\pi_a^2\dot\pi_r
-\frac{\beta^2}{2}\pi_a\dot\pi_r^2
\right],
\\
S_\nabla^{(3)}
={}&
g_\nabla\int d^4x\,a
\left[
2i\pi_a\partial_i\pi_a\partial_i\pi_r
-\beta\dot\pi_r\partial_i\pi_a\partial_i\pi_r
+\frac{\beta}{2}\dot\pi_a(\partial_i\pi_r)^2
+\frac{\beta H}{2}\pi_a(\partial_i\pi_r)^2
\right].
\end{aligned}
\label{eq:goldstone-bath-cubic-actions}
\end{equation}
The clock decomposition also produces terms with fewer than three
fluctuations because $\dot\phi_r=1+\dot\pi_r$ before canonical
normalization. For example, the term proportional to
$\phi_a\dot\phi_r^2$ contributes at linear and quadratic order
as well as at cubic order. Under the field-expansion assumption
stated above, we neglect the resulting corrections to the
background equation and the quadratic coefficients. The background
equation at the retained order already includes the dissipative
force from the quadratic clock kernel.

In the spatial action, the last two terms in \cref{eq:goldstone-bath-cubic-actions}
come from a single term before integration by parts:
\begin{align}\label{eq:goldstone-spatial-integration-by-parts}
-\beta\int d^4x\,a\,\pi_a\,
\partial_i\pi_r\,\partial_i\dot\pi_r
&=
-\frac{\beta}{2}\int d^4x\,a\,\pi_a\,
\partial_t\big[(\partial_i\pi_r)^2\big] =
\frac{\beta}{2}\int d^4x\,a\,
(\dot\pi_a+H\pi_a)(\partial_i\pi_r)^2 .
\end{align}
The term proportional to $H$ thus comes from differentiating the
factor of $a$ in the spatial action. In the basis of
\cref{eq:goldstone-bath-cubic-actions}, the coefficients of
$\dot\pi_r\partial_i\pi_a\partial_i\pi_r$ and
$\dot\pi_a(\partial_i\pi_r)^2$ are in a ratio $-2$.
The thermal bath selects a preferred rest frame, so temporal
and spatial derivatives can enter in separate contractions.
The DKMS combination used here therefore gives a different
coefficient relation from the Lorentz-covariant one adopted in
\cite{Salcedo:2024smn}.

\paragraph{Heuristic estimate.}

The homogeneous equation following from the quadratic action is
\begin{equation}
\ddot\pi_r+(3H+\gamma)\dot\pi_r
+\frac{c_s^2k^2}{a^2}\pi_r=0.
\label{eq:goldstone-dispersion}
\end{equation}
Holding the coefficients fixed over a short time interval gives
the local frequency estimate
\begin{equation}\label{eq:goldstone-local-dispersion}
-\omega^2-i(3H+\gamma)\omega+p^2=0,
\qquad
p\equiv\frac{c_sk}{a}.
\end{equation}
For the overdamped slow mode, the relaxation rate is
\begin{equation}
\Gamma_{\rm sys}(p)
\equiv-{\rm Im}\,\omega_{\rm slow}(p)
\simeq\frac{p^2}{3H+\gamma}.
\label{eq:slow-mode-relaxation}
\end{equation}
A mode freezes out when its relaxation becomes too slow to follow
the expansion, $\Gamma_{\rm sys}(p_c)\sim H$. This gives the
parametric estimate
\begin{equation}\label{eq:goldstone-freeze-out-scale}
p_c^2\sim H(3H+\gamma).
\end{equation}
For weak dissipation, this recovers $p_c\sim H$ up to factors of
order unity. For strong dissipation, the overdamped approximation
is controlled near freeze-out and gives
$p_c\sim\sqrt{\gamma H}$. These scalings agree with the
power-spectrum matching in
\cite{Salcedo:2024smn,Colas:2025lectures}.

At freeze-out, time derivatives are of order $H$, whereas spatial derivatives are of order $k/a=p_c/c_s$. Comparing terms in \cref{eq:goldstone-bath-cubic-actions} with the same number of $a$-type fields gives
\begin{equation}
\frac{|\mathcal L_\nabla^{(3)}|}
     {|\mathcal L_{\mathrm T}^{(3)}|}
\sim
\frac{|g_\nabla|}{\beta|g_{\mathrm T}|}
\frac{p_c^2}{c_s^2H}.
\label{eq:cubic-general-ratio}
\end{equation}
To express this comparison in dimensionless form and include the unitary interactions, we define
\begin{equation}
\begin{aligned}\label{eq:dimensionless-cubic-couplings}
\widehat g_{\mathrm T}
&\equiv\frac{\beta^2f_\pi^2g_{\mathrm T}}{H},
\qquad
\widehat g_\nabla
\equiv\beta f_\pi^2g_\nabla,\qquad
\widehat g_{\mathrm U}
\equiv f_\pi^2\max\left(
|g_1|,
|g_2|\frac{p_c^2}{c_s^2H^2}
\right).
\end{aligned}
\end{equation}
These definitions account for the derivative scales and the field hierarchy $\pi_a/\pi_r\sim\beta H$. The temporal and spatial bath interactions then satisfy
\begin{equation}\label{eq:dimensionless-cubic-ratio}
\frac{|\mathcal L_\nabla^{(3)}|}
     {|\mathcal L_{\mathrm T}^{(3)}|}
\sim
\frac{|\widehat g_\nabla|}{|\widehat g_{\mathrm T}|}
\frac{p_c^2}{c_s^2H^2}.
\end{equation}
For comparable dimensionless couplings, strong dissipation enhances the spatial interactions $\mathcal L_\nabla^{(3)}$ relative to the temporal interactions of $\mathcal L_{\mathrm T}^{(3)}$ by $p_c^2/(c_s^2H^2)\sim\gamma/(c_s^2H)$. The factor $p_c^2/(c_s^2H^2)$ also enhances the unitary spatial vertex proportional to $g_2$ relative to the temporal vertex proportional to $g_1$. We include this factor in $\widehat g_{\mathrm U}$ when estimating the largest unitary contribution, as seen in the last expression of Eq.~\eqref{eq:dimensionless-cubic-couplings}.

The power-counting estimate above compares individual interaction terms. To obtain the bispectrum, we must add the contributions of all terms within each DKMS combination. 
For example, the three terms in $S_{\mathrm T}^{(3)}$ generate three sets of diagrams whose relative coefficients are fixed by DKMS. Their sum can be substantially smaller than the individual contributions.
The exact cancellation established in \cref{subsec:thermal-correlator-constraints} uses both the relations between the vertices and a thermal equilibrium relation between the Goldstone response and statistical propagators. The latter requires the Goldstone fluctuations themselves to have equilibrated. Local thermal equilibrium of the bath supplies the relations between the interaction coefficients, but does not ensure that an evolving Goldstone mode maintains its equilibrium fluctuations.
During inflation, the physical momentum of each mode decreases with expansion. While the mode relaxes much faster than the expansion rate, its fluctuations can approximately follow equilibrium. Near freeze-out, its relaxation rate becomes comparable to $H$, and this approximation fails. The propagator relation responsible for the exact cancellation can then be violated, leaving a nonzero bispectrum even though the interaction coefficients still obey the leading local DKMS relations. We now estimate the size of this violation.

The contraction responsible for the stationary cancellation is
\begin{equation}\label{eq:thermal-partner-contraction}
\left\langle
\pi_r(t_*)\bigl[\pi_a(t)+i\beta\dot\pi_r(t)\bigr]
\right\rangle
=-i\Delta(t_*,t),
\qquad t<t_*.
\end{equation}
In a stationary thermal system, $\Delta=0$. During inflation,
its departure from zero measures the failure of the cancellation.
Using the propagator conventions of \cref{eq:keldysh-convention}, we write
\begin{equation}\label{eq:de-sitter-fdt-defect}
\Delta(t_*,t)
=
G^R(t_*,t)+i\beta\partial_tG^K(t_*,t),
\qquad
\delta(t)\equiv
\frac{\Delta(t_*,t)}{G^R(t_*,t)}.
\end{equation}
For $\gamma\gg H$, the leading overdamped white-noise
propagators give
\begin{equation}
\delta(t)
\simeq
\frac{\sqrt\pi}{2u}\,
e^{u^2}\operatorname{erfc}(u),
\qquad
u\equiv
\sqrt{\frac{\Gamma_{\rm sys}[p(t)]}{H}}.
\label{eq:fdt-defect-estimate}
\end{equation}
While the relaxation is fast compared with expansion,
$\Gamma_{\rm sys}\gg H$, this becomes
$\delta\simeq H/(2\Gamma_{\rm sys})\ll1$ and the stationary
identity is approximately recovered. Near freeze-out,
$\Gamma_{\rm sys}\sim H$, it instead gives
$\delta\simeq0.38$. The contraction responsible for the
cancellation is therefore appreciable in the region relevant
to the bispectrum. This estimate explains why a residual
contribution survives, although the final cancellation fraction
requires the complete vertex integral and depends on the
momentum configuration.

The incomplete cancellation persists in the high-temperature limit of the leading local theory. Although the vertices in \cref{eq:goldstone-bath-cubic-actions} contain different powers of $\beta$, each $r$-type field contracts with a statistical propagator proportional to $\beta^{-1}$ at fixed quadratic parameters. These factors compensate the explicit powers of $\beta$, so all contributions within a given DKMS combination have the same temperature scaling. Their relative cancellation, like the estimate of $\delta$ above, is therefore independent of temperature at this order.
The numerical calculation in \cref{subsec:primordial-non-gaussianity} determines the complete bispectra, including these cancellations. At fixed dimensionless couplings and quadratic parameters, the two bath-induced amplitudes are temperature independent in the leading local theory. Their magnitudes relative to the unitary contribution require the complete time integrals.


\subsection{Quasi-single-field EFT with a heavy mediator}
\label{subsec:quasi-single-field-eft}
 
We now turn to the regime in which the mediator between the inflaton and
the thermal bath remains a propagating degree of freedom of the EFT, and
denote its canonically normalized fluctuation by \(\sigma\). This is the
quasi-single-field regime identified in \cref{subsec:warm-inflation-regimes}:
the light bath fields are integrated out, while \(\sigma\) is kept because
its pole lies within the frequency range resolved by the EFT. Since the
inflaton couples to the bath only through the mediator, the resulting
influence functional accounting for dissipation and noise depends on \(\sigma\) but not directly on the
Goldstone \(\pi\). If the eliminated bath is in local thermal equilibrium,
projected local DKMS can be imposed on the bath-induced \(\sigma\) kernels.
Otherwise the dissipation and noise coefficients are independent EFT data,
and their ratio cannot be interpreted as a temperature.

\begin{figure}[h]
\centering
\includegraphics[width=\linewidth]{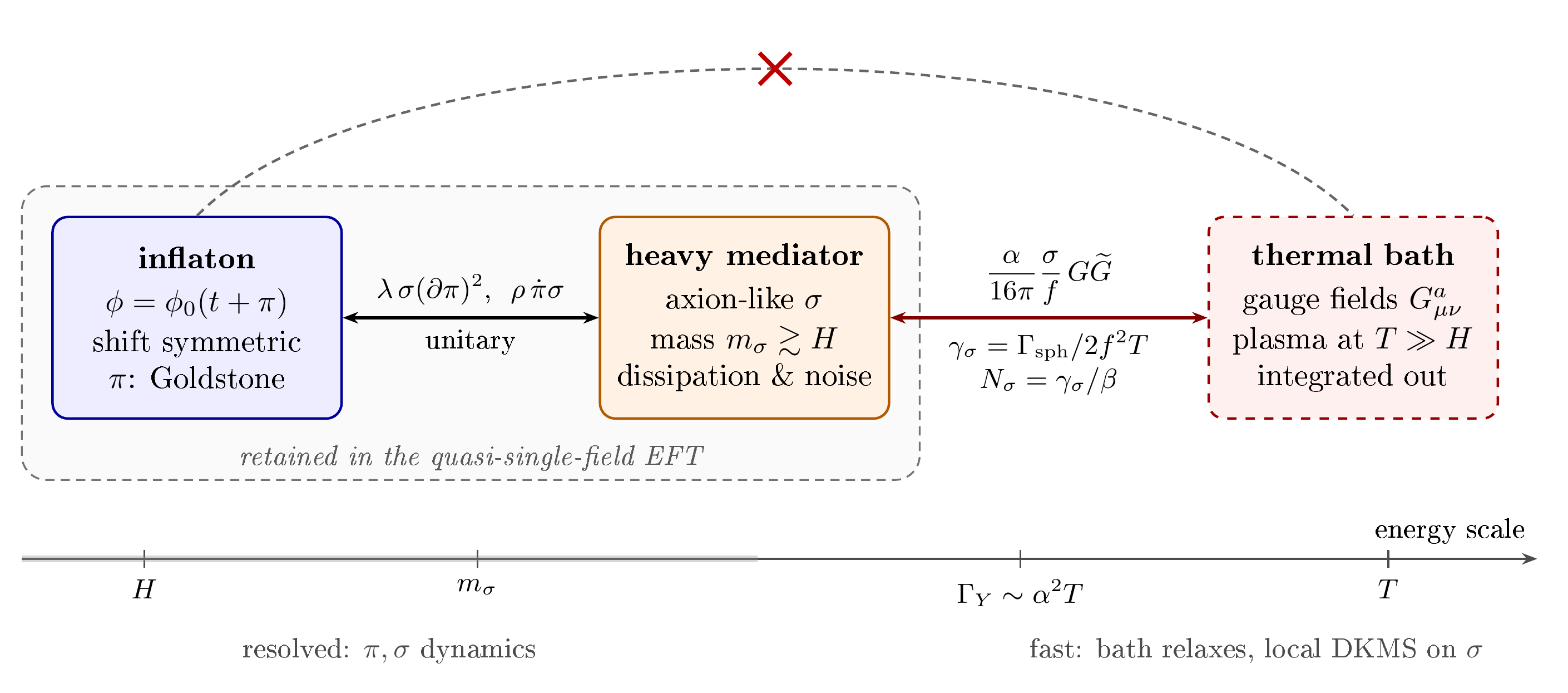}
\caption{Quasi-single-field setup with a heavy dissipative mediator. The
inflaton fluctuation \(\pi\) couples to the axion-like mediator \(\sigma\) through
the unitary interactions \cref{eq:two-field-interactions}. The mediator couples
to a hidden non-Abelian gauge plasma at temperature \(T\) through the
Chern--Simons term \cref{eq:axion-gauge}, with gauge coupling
\(\alpha=g^2/4\pi\) and decay constant \(f\). Once the plasma is integrated out,
sphaleron transitions, at rate \(\Gamma_{\rm sph}\sim\alpha^5T^4\) per unit
volume~\cite{Moore:2010jd}, give \(\sigma\) the friction
\(\gamma_\sigma=\Gamma_{\rm sph}/2f^2T\)~\cite{McLerran:1990de,Berghaus:2019whh} and,
by DKMS, the noise \(N_\sigma=\gamma_\sigma/\beta\). This local description requires
\(m_\sigma\ll\Gamma_Y\), where \(\Gamma_Y\sim\alpha^2T\) (up to logarithms) is the
relaxation rate of the soft gauge modes. Since the Chern--Simons coupling respects
the shift symmetry of \(\sigma\) up to a total derivative, the plasma generates no
perturbative thermal mass~\cite{Berghaus:2019whh}, and \(m_\sigma\) can remain of
order \(H\). The inflaton has no coupling of its own to the plasma and couples to \(\sigma\) only
through derivatives, so its shift symmetry acts on neither \(\sigma\) nor the plasma.
The bath therefore reaches \(\pi\) only through \(\sigma\), and the influence
functional depends on \(\sigma\) but not directly on \(\pi\)
(\cref{subsec:mediator-induced-kernels}). 
}
\label{fig:qsf-setup}
\end{figure}

\Cref{fig:qsf-setup} shows a possible realization of the two-stage chain
\cref{eq:two-stage}: the mediator is an axion-like spectator \(\sigma\), and
the bath is a hidden non-Abelian gauge plasma, to which \(\sigma\) couples through
the Chern--Simons term
\begin{equation}
\mathcal L_{\sigma G}=\frac{\alpha}{16\pi}\,\frac{\sigma}{f}\,
G^a_{\mu\nu}\widetilde G^{a\,\mu\nu}.
\label{eq:axion-gauge}
\end{equation}
Sphaleron transitions in the plasma damp \(\sigma\)~\cite{McLerran:1990de,Berghaus:2019whh},
and for \(H\lesssim m_\sigma\ll\Gamma_Y\) and \(\beta H\ll1\) this setup realizes the
column ``Quasi-single-field: DKMS on \(X\)'' of \cref{tab:warm-regimes}.

\paragraph{Effective action}
We work in exact de Sitter space, \(a(\eta)=-1/(H\eta)\) with conformal
time \(\eta<0\), set both sound speeds to unity, and neglect self-interactions of the mediator. Since the inflaton does not couple directly to the bath, the Goldstone has the free quadratic action
\begin{equation}
S_\pi^{(2)}=\int d^4x\,a^3\left[
\dot\pi_a\dot\pi_r
-\frac{1}{a^2}\partial_i\pi_a\partial_i\pi_r
\right],
\label{eq:two-field-pi-quadratic}
\end{equation}
with Bunch--Davies initial conditions. The local quadratic action of the
mediator is
\begin{equation}
S_\sigma^{(2)}=\int d^4x\,a^3\bigg[
\dot\sigma_a\dot\sigma_r
-\frac{1}{a^2}\partial_i\sigma_a\partial_i\sigma_r
-m_{\sigma}^2\sigma_a\sigma_r
-\gamma_\sigma\sigma_a\dot\sigma_r
+iN_\sigma\sigma_a^2\bigg],
\label{eq:two-field-quadratic}
\end{equation}
where \(m_\sigma\) is the renormalized mediator mass, including thermal
loop corrections, \(\gamma_\sigma\) is its dissipation coefficient, and
\(N_\sigma\) is the coefficient of \(i\sigma_a^2\), so the stochastic force has local covariance \(2N_\sigma\) times the covariant delta function. When projected local DKMS is
imposed on the bath-induced \(\sigma\) kernels, it gives at quadratic order
the fluctuation--dissipation relation
\begin{equation}
N_\sigma=\frac{\gamma_\sigma}{\beta},
\qquad
\beta=T^{-1}.
\label{eq:sigma-local-fdt}
\end{equation}
As a minimal benchmark, we take the interactions of warm quasi-single-field
inflation~\cite{Tong:2018tqf},
\begin{equation}
S^{(3)}=\lambda\int d^4x\,a^3\sigma\,
\partial_\mu\pi\partial^\mu\pi,
\qquad
S^{(2)}_{\rm mix}=-\rho\int d^4x\,a^3\dot\pi\sigma .
\label{eq:two-field-interactions}
\end{equation}
Both arise, for example, from the dimension-five operator
\(\Lambda^{-1}\sigma\,\partial_\mu\phi\partial^\mu\phi\): expanding
\(\phi=\phi_0(t)+\pi\) gives \(\lambda=1/\Lambda\) and \(\rho=2\dot\phi_0/\Lambda\),
together with a tadpole that shifts the background value of \(\sigma\).
In conformal time and in the \(r/a\) basis, they read
\begin{equation}
\begin{aligned}
S^{(3)}={}&\lambda\int d\eta\,d^3x\,a^2\bigg[
\sigma_a\bigl\{-\pi_r'^2+(\partial_i\pi_r)^2\bigr\}
+2\sigma_r\bigl\{-\pi_r'\pi_a'
+\partial_i\pi_r\partial_i\pi_a\bigr\}
\\
&\hspace{40mm}
+\frac14\sigma_a\bigl\{-\pi_a'^2+(\partial_i\pi_a)^2\bigr\}
\bigg],
\\
S^{(2)}_{\rm mix}={}&-\rho\int d\eta\,d^3x\,a^3
\bigl(\pi_a'\sigma_r+\pi_r'\sigma_a\bigr).
\end{aligned}
\label{eq:two-field-ra-interactions}
\end{equation}
These interactions belong to the closed, unitary sector. They are
therefore not constrained by projected local DKMS, which applies only to
the bath-induced part of the influence functional.
 
The resulting cosmological collider signal is computed in \cref{subsec:warm-collider-signal}.


\section{Cosmological correlators from warm inflation}
\label{sec:warm-inflation-correlators}

We now compute primordial correlators in the EFTs of \cref{sec:warm-inflation-eft}.
\Cref{subsec:scalar-power-spectrum} presents the Green functions of the dissipative scalar and
compares the power spectrum obtained with the complete thermal noise with its white-noise limit,
which tests the accuracy of the projected local DKMS approximation.
\Cref{subsec:primordial-non-gaussianity} sets up the computation of the bispectrum generated by
the unitary and DKMS-induced cubic interactions of the Goldstone EFT.
\Cref{subsec:warm-collider-signal} computes the cosmological collider signal of the dissipative mediator
in the quasi-single-field EFT.

\subsection{Primordial power spectrum}
\label{subsec:scalar-power-spectrum}

The canonically normalized Goldstone is described by the quadratic action $S^{(2)}$ in \cref{eq:goldstone-quadratic-action}. We first derive the propagators allowing for an additional term $-m^2\pi_a\pi_r$ inside the integrand, so that the calculation also applies to a massive dissipative scalar. We then set $m=0$ to compute the Goldstone power spectrum. For the unmixed mediator of \cref{subsec:quasi-single-field-eft}, the same propagator construction applies with $m=m_\sigma$, $\gamma=\gamma_\sigma$, and $c_s=1$, with the leading local noise coefficient given by $N_\sigma=\gamma_\sigma/\beta$. Including the mass term, the retarded differential operator and its Green function satisfy 
\begin{equation}
\widehat D_R(k)
=
\partial_t^2+(3H+\gamma)\partial_t
+\frac{c_s^2k^2}{a^2(t)}+m^2,
\qquad
\widehat D_R(k)\, G^R(t,t';k)
=
\frac{\delta(t-t')}{a^3(t')}.
\label{eq:scalar-retarded-green-equation}
\end{equation}
The boundary conditions are
\begin{equation}\label{eq:scalar-causal-boundary-conditions}
G^R(t,t';k)=0
\quad\text{for}\quad t<t',
\qquad
G^A(t,t';k)=G^R(t',t;k).
\end{equation}
Writing $z=(c_sk)/(aH)$, the normalized retarded Green function is
\begin{equation}
\begin{aligned}
G^R(t_1,t_2;k)
={}&
\theta(t_1-t_2)\,
\frac{\pi}{2}\frac{H^2}{(c_sk)^3}
\left(\frac{z_1}{z_2}\right)^{
\frac32+\frac{\gamma}{2H}}
z_2^3
\left[
J_\nu(z_1)Y_\nu(z_2)
-
Y_\nu(z_1)J_\nu(z_2)
\right],
\end{aligned}
\label{eq:scalar-retarded-propagator}
\end{equation}
where
\begin{equation}
\nu
=
\sqrt{
\left(
\frac32+\frac{\gamma}{2H}
\right)^2
-\frac{m^2}{H^2}
}.
\label{eq:scalar-bessel-index}
\end{equation}
At late times,
\begin{equation}\label{eq:scalar-retarded-late-time-scaling}
G^R(t_1,t_2;k)\propto z_1^{\Delta_-},
\qquad
\Delta_\pm
=
\frac32+\frac{\gamma}{2H}\pm\nu.
\end{equation}
For \(m=0\),
\(\nu=\frac32+\frac{\gamma}{2H}\), so \(\Delta_-=0\) and the growing mode
approaches a constant.

Following the convention of Ref.~\cite{Salcedo:2024smn}, we define the
Keldysh propagator by
\begin{equation}
\left\langle
\pi_r(t_1,\mathbf k)\pi_r(t_2,-\mathbf k)
\right\rangle
=
-iG^K(t_1,t_2;k).
\label{eq:keldysh-convention}
\end{equation}
The derivative expansion of \cref{eq:goldstone-thermal-noise-action} gives the local Keldysh kernel
\begin{equation}
\widehat D_K(t)
=
a^3(t)
\left[
\frac{\gamma}{\beta}
-\frac{\beta\gamma}{12}\partial_t^2
+\cdots
\right],
\label{eq:local-keldysh-kernel}
\end{equation}
where derivatives act only on the function immediately to their right. The
Keldysh propagator decomposes as
\begin{equation}
\begin{aligned}
G^K(t_1,t_2;k)
={}&
i\int dt\,
G^R(t_1,t;k)
\widehat D_K(t)
G^A(t,t_2;k)
+
(t_1\leftrightarrow t_2)
+
G^K_{\rm initial}(t_1,t_2;k).
\end{aligned}
\label{eq:scalar-keldysh-convolution}
\end{equation}
We focus on the bath-sourced contribution and neglect
\(G^K_{\rm initial}\). At leading order,
\(\widehat D_K(t)=a^3(t)\gamma/\beta\), and \cref{eq:scalar-keldysh-convolution} becomes
\begin{equation}
G^K_{\rm LO}(t_1,t_2;k)
=
\frac{2i\gamma}{\beta}
\int_{-\infty}^{\min(t_1,t_2)}
dt\,a^3(t)
G^R(t_1,t;k)G^R(t_2,t;k).
\label{eq:white-noise-keldysh-convolution}
\end{equation}
This expression is symmetric under \(t_1\leftrightarrow t_2\). For
\(m=0\) and \(c_s=1\), let \(z_>=\max(z_1,z_2)\). Then
\begin{equation}
\begin{aligned}
G^K_{\rm LO}(t_1,t_2;k)
={}&
\frac{i\pi^2\gamma}{2\beta k^3}
(z_1z_2)^\nu
\Big[
Y_\nu(z_1)Y_\nu(z_2)\mathcal A_\nu(z_>)
\\
&\hspace{12mm}
-\bigl(Y_\nu(z_1)J_\nu(z_2)
      +J_\nu(z_1)Y_\nu(z_2)\bigr)\mathcal B_\nu(z_>)
+J_\nu(z_1)J_\nu(z_2)\mathcal C_\nu(z_>)
\Big],
\end{aligned}
\label{eq:white-noise-keldysh-bessel-form}
\end{equation}
where 
\begin{align}\label{eq:white-noise-bessel-integrals}
    \bigl(\mathcal A_\nu,\,\mathcal B_\nu,\,\mathcal C_\nu\bigr)(z)
={}&
\int_z^\infty dz'\,z'^{\,2-2\nu}
\bigl(J_\nu^2,\,J_\nu Y_\nu,\,Y_\nu^2\bigr)(z').
\end{align}

We now test the projected local-DKMS approximation by comparing the power spectrum
computed with the exact projected kernel \cref{eq:goldstone-thermal-noise-action} with its leading
white-noise limit \cref{eq:goldstone-noise-derivative-expansion}. Their difference measures whether the
nominally suppressed \(\mathcal{O}(\beta H,\beta\partial_t)\) corrections remain small
after convolution with the scalar response.
We first keep the thermal noise kernel unexpanded. For the analytic result we
set \(m=0\) and \(c_s=1\), so that
\(\nu=\frac32+\frac{\gamma}{2H}\). In the late-time limit, the retarded
bulk-to-boundary propagator can be written as
\begin{equation}
G^R(t_\ast,t;k)
=
C_\nu\frac{H^2}{k^3}u_\nu(z),
\qquad
C_\nu=2^{\nu-1}\Gamma(\nu),
\qquad
u_\nu(z)=z^{3-\nu}J_\nu(z),
\qquad
z=\frac{k}{a(t)H}.
\label{eq:power-spectrum-retarded-leg}
\end{equation}
Its Mellin transform is
\begin{equation}
\mathcal U_\nu(s)
\equiv
\int_0^\infty dz\,z^{s-1}u_\nu(z)
=
2^{s+2-\nu}
\frac{\Gamma\!\left(\frac{s+3}{2}\right)}
     {\Gamma\!\left(\nu-\frac{s+1}{2}\right)} .
\label{eq:power-spectrum-retarded-mellin-transform}
\end{equation}
Since \(\partial_t\) acts on the Mellin mode \(z^{-s}\) with eigenvalue
\(Hs\), the unexpanded DKMS kernel is represented by
\begin{equation}\label{eq:thermal-noise-mellin-symbol}
\mathcal D^K(s)
=
\gamma Hs\cot\!\left(\frac{\beta Hs}{2}\right).
\end{equation}
Using Mellin Parseval convolution, while keeping the factor \(a^3\) entirely
on one side of the thermal operator, gives the dimensionless power spectrum
\begin{equation}
\begin{aligned}
\mathcal P_\pi =\frac{k^3}{2\pi^2} P_\pi
&=
-\frac{ik^3}{2\pi^2}
G^K(t_\ast,t_\ast;k)
=
\frac{C_\nu^2}{2\pi^2}
\int_{c-i\infty}^{c+i\infty}
\frac{ds}{2\pi i}\,
\mathcal U_\nu(s)\,
\mathcal U_\nu(-3-s)\,
\mathcal D^K(-3-s)
\\
&=
\frac{\gamma H\Gamma(\nu)^2}{4\pi^2}
\int_{c-i\infty}^{c+i\infty}
\frac{ds}{2\pi i}\,
(s+3)
\cot\!\left(
\frac{\beta H(s+3)}{2}
\right)
\frac{
\Gamma\!\left(\frac{s+3}{2}\right)
\Gamma\!\left(-\frac{s}{2}\right)
}{
\Gamma\!\left(\nu-\frac{s+1}{2}\right)
\Gamma\!\left(\nu+1+\frac{s}{2}\right)
},
\end{aligned}
\label{eq:power-spectrum-mellin-integral}
\end{equation}
where $-3<c<0$. This is the complete thermal result. The shift \(-3-s\) follows from \(dt\,a^3\propto dz\,z^{-4}\).

The Mellin--Barnes integral can equivalently be evaluated by closing the
contour to the right. The enclosed poles consist of the Bessel poles
\(s=2n\) from \(\Gamma(-s/2)\) and the thermal poles
\(s=-3+2\pi l/(\beta H)\) from the cotangent factor. For \(\nu>3/2\), their
residues give the exact series
\begin{equation}
\begin{aligned}
\mathcal P_\pi
=
&
\frac{\gamma H\Gamma(\nu)^2}{2\pi^2}
\sum_{n\geq0}
\frac{
(-1)^n(2n+3)
\Gamma\!\left(n+\frac32\right)
}{
n!\,
\Gamma\!\left(\nu-n-\frac12\right)
\Gamma\!\left(\nu+n+1\right)
}
\cot\!\left[\frac{\beta H}{2}(2n+3)\right]
\\
&\qquad-
\frac{\gamma H\Gamma(\nu)^2}{\pi(\beta H)^2}
\sum_{l\geq1}
l\,
\frac{
\Gamma\!\left(\frac{\pi l}{\beta H}\right)
\Gamma\!\left(\frac32-\frac{\pi l}{\beta H}\right)
}{
\Gamma\!\left(\nu+1-\frac{\pi l}{\beta H}\right)
\Gamma\!\left(\nu-\frac12+\frac{\pi l}{\beta H}\right)
}.
\end{aligned}
\label{eq:power-spectrum-residue-series}
\end{equation}
Near-coincident Bessel and thermal poles give large residues that cancel in
the combined contour sum. The remaining residues decay algebraically, leaving
a remainder of order
\(R^{3-2\nu}=R^{-\gamma/H}\), where \(R\) is the contour cutoff. The residue
representation is therefore useful for analytic purposes but converges
slowly in the weak-dissipation regime; direct numerical evaluation of the Mellin
integral is generally more stable.

At leading order, \(\mathcal D^K(s)=2\gamma/\beta\) is constant and the
thermal poles disappear. Summing the residues of the Bessel poles gives
\begin{equation}
\begin{aligned}
\int_{c-i\infty}^{c+i\infty}
\frac{ds}{2\pi i}\,
\mathcal U_\nu(s)\mathcal U_\nu(-3-s)
&=
2^{2-2\nu}
\sum_{n=0}^{\infty}
\frac{
(-1)^n\Gamma\!\left(n+\frac32\right)
}{
n!\,
\Gamma\!\left(\nu-n-\frac12\right)
\Gamma(\nu+n+1)
}
\\
&=
\frac{2^{2-2\nu}\Gamma\!\left(\frac32\right)}
{\Gamma\!\left(\nu-\frac12\right)\Gamma(\nu+1)}
\,{}_2F_1\!\left(
\frac32,\frac32-\nu;\nu+1;1
\right).
\end{aligned}
\label{eq:power-spectrum-white-noise-residues}
\end{equation}
Using the Gauss summation formula,
\begin{equation}
{}_2F_1\!\left(
\frac32,\frac32-\nu;\nu+1;1
\right)
=
\frac{
\Gamma(\nu+1)\Gamma(2\nu-2)
}{
\Gamma\!\left(\nu-\frac12\right)
\Gamma\!\left(2\nu-\frac12\right)
},
\qquad
\nu>1,
\label{eq:power-spectrum-gauss-summation}
\end{equation}
together with the Gamma-function duplication identity, one obtains
\begin{equation}
\mathcal P_\pi^{\rm LO}
=
\frac{\gamma}{4\beta}\,
\frac{2^{2\nu}}{4\pi^2}
\frac{\Gamma(\nu-1)\Gamma(\nu)^2}
     {\Gamma\!\left(\nu-\frac12\right)
      \Gamma\!\left(2\nu-\frac12\right)},
\label{eq:white-noise-power-spectrum}
\end{equation}
which agrees with the result in Ref~\cite{Salcedo:2024smn}. When this leading order result cannot be distinguished from the full expression of the power spectrum given in Eq.~\eqref{eq:power-spectrum-residue-series}, we conclude that the \(\mathcal{O}(\beta H,\beta\partial_t)\) corrections remain perturbatively small. \footnote{For the corresponding stationary flat-space propagator and equal-time correlator, see \cref{subsec:flat-thermal-propagators}. }

\paragraph{Normalization to the observed amplitude.}

The curvature perturbation is related to the canonically normalized Goldstone by
\begin{equation}
\zeta=-\frac{H}{f_\pi^2}\pi,
\qquad
P_\zeta(k)=\frac{H^2}{f_\pi^4}P_\pi(k).
\label{eq:pi-zeta-conversion}
\end{equation}
Matching to the observed scalar amplitude at the pivot scale gives
\begin{equation}
A_s\equiv\frac{k_*^3}{2\pi^2}P_\zeta(k_*)
=\frac{H^2}{f_\pi^4}\mathcal P_\pi(k_*)\simeq2.1\times10^{-9},
\qquad
\left(\frac{f_\pi}{H}\right)^4
=\frac{\mathcal P_\pi(k_*)}{H^2A_s}.
\label{eq:fpi-observation}
\end{equation}
In the usual vacuum EFToI, the leading Bunch--Davies spectrum has $\mathcal P_\pi/H^2=1/(4\pi^2)$ for $c_s=1$, so the measured value of $A_s$ fixes $f_\pi/H \simeq 60$ \cite{Baumann:2011su}. Here the fluctuation amplitude also depends on dissipation and thermal noise. Consequently, $\mathcal P_\pi/H^2$ varies with $\gamma/H$ and $T/H$, and the observed scalar amplitude fixes $f_\pi/H$ only after these two parameters have been specified. At the fixed sound speed used in this calculation, \cref{eq:fpi-observation} therefore determines a different normalization at each point of the $(\gamma/H,T/H)$ plane.

\paragraph{Relation to warm-inflation results.}

Our leading white-noise result can be compared directly with the bath-sourced spectrum in warm inflation. We take $c_s=1$, treat $H$, $T$, and the dissipation coefficient as approximately constant, and neglect radiation perturbations. For this comparison, we adopt the minimal Markovian identification
\begin{equation}\label{eq:warm-inflation-damping-matching}
\Upsilon=\gamma,
\qquad
Q\equiv\frac{\Upsilon}{3H}=\frac{\gamma}{3H}.
\end{equation}
Under these assumptions, the warm-inflation literature gives a simple approximation to the noise-generated spectrum \cite{Bartrum:2013fia},
\begin{equation}
\frac{\mathcal P_{\pi}^{\rm LO}}{H^2/(4\pi^2)}
\simeq
\frac{T}{H}
\frac{2\sqrt{3}\pi Q}{\sqrt{3+4\pi Q}}
\longrightarrow
\begin{cases}
2\pi Q\,T/H, & Q\ll1,\\
\sqrt{3\pi Q}\,T/H, & Q\gg1.
\end{cases}
\label{eq:power-spectrum-warm-inflation}
\end{equation}
Our analytic expression for $\mathcal P_\pi^{\rm LO}$ reproduces both limits and differs from this interpolation by less than $0.5\%$ over the range scanned below. In particular, it gives $\mathcal P_\pi^{\rm LO}\propto T\sqrt{\gamma H}$ at strong dissipation, in agreement with stochastic warm-inflation calculations \cite{Bastero-Gil:2006ahd,Graham:2009bf,Bartrum:2013fia}.

This comparison concerns the fluctuations generated by the bath. Warm-inflation formulas may also include an additive contribution proportional to $1+2n_\ast$, where $n_\ast$ denotes the inflaton occupation number at horizon crossing. In our propagator decomposition, a separately specified initial population enters through $G^K_{\rm initial}$ in \cref{eq:scalar-keldysh-convolution}. We have neglected this contribution and retained the fluctuations continuously sourced by the noise. Including an initial population would require specifying its covariance and evolving it with the same dissipative dynamics.

Radiation perturbations can produce a further modification of the spectrum. For example, if $\Upsilon$ depends on temperature, a temperature perturbation changes the friction acting on the inflaton, coupling its fluctuations to those of the radiation. This feedback is excluded by our fixed-bath approximation $\delta T=\delta u^\mu=0$. The higher-derivative noise terms retained here account for the finite correlation time of the prescribed bath. Including radiation feedback would require treating the radiation perturbations dynamically, or integrating them out if their relaxation is sufficiently fast.

\paragraph{Numerical scan.}

We compare $\mathcal P_{\pi}^{\rm full}$, computed with the thermal noise kernel kept unexpanded, with $\mathcal P_{\pi}^{\rm LO}$, obtained by replacing that kernel with its leading white-noise limit. Both spectra use the same dissipative response, so their difference measures the effect of retaining the frequency dependence of the noise. We evaluate $\mathcal P_{\pi}^{\rm full}$ directly from the Mellin representation \cref{eq:power-spectrum-mellin-integral}. On the symmetric contour $s=-\tfrac32+ix$, the contributions at $x$ and $-x$ are complex conjugates. Normalizing to the free massless de Sitter spectrum, $\mathcal P_{\pi,0}=H^2/(4\pi^2)$, and setting $\nu=(3+\gamma/H)/2$, we obtain
\begin{equation}
\begin{aligned}
\frac{\mathcal P_{\pi}^{\rm full}}{H^2/(4\pi^2)}
&=
\frac{\gamma\Gamma(\nu)^2}{\pi H}
\int_0^\infty\!dx\,
\operatorname{Re}\!\left[
\left(\frac{3}{2}+ix\right)
\cot\!\left(
\frac{\beta H}{2}
\left(\frac{3}{2}+ix\right)
\right)
\right]
\left|
\frac{\Gamma\!\left(\tfrac34+\tfrac{ix}{2}\right)}
     {\Gamma\!\left(\nu+\tfrac14-\tfrac{ix}{2}\right)}
\right|^2,
\\
\frac{\mathcal P_{\pi}^{\rm LO}}{H^2/(4\pi^2)}
&=
\frac{\gamma}{\beta H^2}\,
\frac{2^{2\nu}}{4}
\frac{\Gamma(\nu-1)\Gamma(\nu)^2}
     {\Gamma\!\left(\nu-\tfrac12\right)
      \Gamma\!\left(2\nu-\tfrac12\right)} .
\end{aligned}
\label{eq:power-spectrum-numerical}
\end{equation}
Only the first line is evaluated numerically; the second is
\cref{eq:white-noise-power-spectrum} in dimensionless form, so the scan contains no bandwidth
parameter. 

\begin{figure}[t]
  \centering
  \includegraphics[width=0.98\textwidth]
  {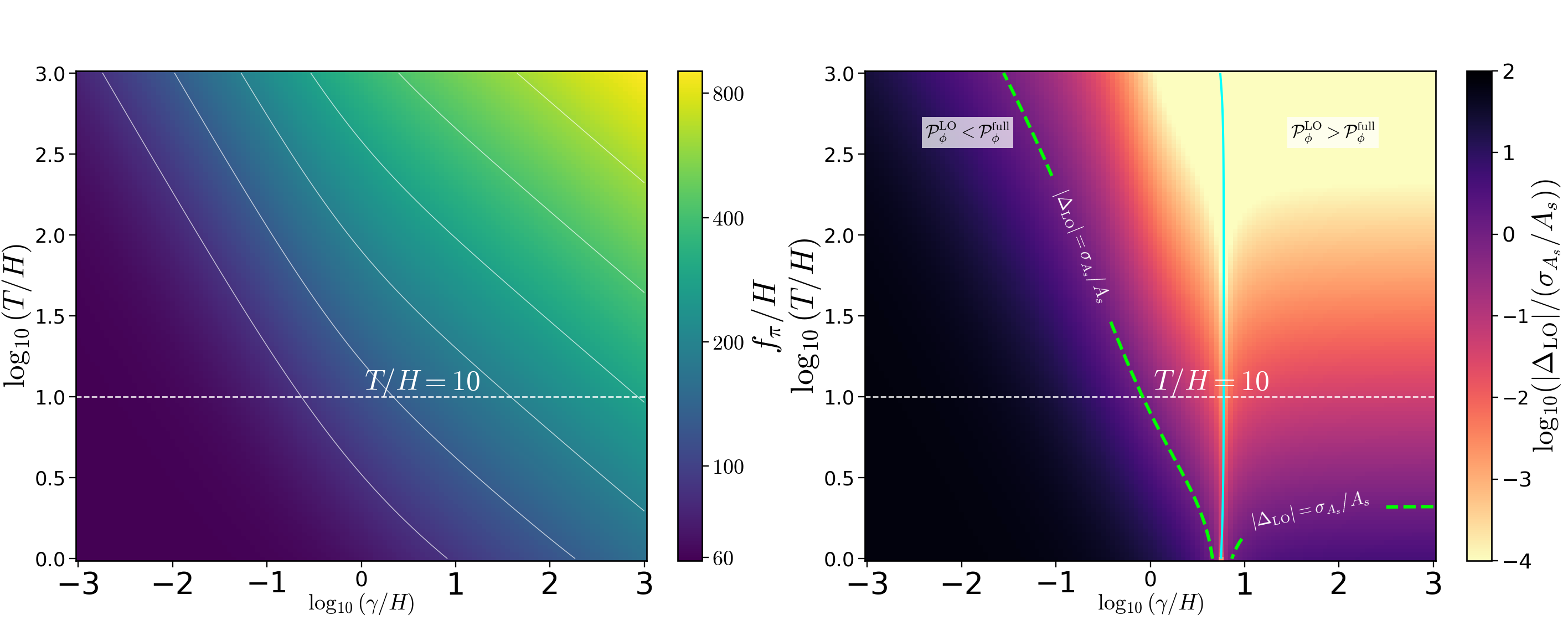}
 \caption{Power spectrum of warm inflation in the \((\gamma/H,T/H)\) plane. \textit{Left}: the value of \(f_\pi/H\) fixed by the observed scalar amplitude \(A_s=2.1\times10^{-9}\), evaluated using the full thermal spectrum. \textit{Right}: the fractional error of the leading white-noise approximation in units of the Planck 2018 relative uncertainty \(\sigma_{A_s}/A_s\simeq0.014\) \cite{Planck:2018vyg}. This provides an observationally motivated accuracy criterion, since a truncation error below the current \(1\sigma\) uncertainty cannot be resolved through the scalar amplitude alone. Light colors indicate that the white-noise approximation is well justified, whereas dark colors indicate an error larger than the observational uncertainty. The green dashed contour marks equality with this uncertainty. The cyan curve denotes \(\mathcal P_{\pi}^{\rm full}=\mathcal P_{\pi}^{\rm LO}\), with \(\mathcal P_{\pi}^{\rm LO}<\mathcal P_{\pi}^{\rm full}\) and \(\mathcal P_{\pi}^{\rm LO}>\mathcal P_{\pi}^{\rm full}\) labelled on its two sides. The white dashed line at \(T/H=10\) marks the conservative requirement that the thermal correlation time be at least one order of magnitude shorter than the Hubble time, as required for the local thermal equilibrium.}
  \label{fig:power-spectrum-accuracy-scan}
\end{figure}

Figure~\ref{fig:power-spectrum-accuracy-scan} shows how dissipation and temperature affect the power spectrum over $10^{-3}\leq\gamma/H\leq10^3$ and $10^{-3}\leq\beta H\leq1$. The left panel gives the value of $f_\pi/H$ required to reproduce the observed scalar amplitude scalar amplitude \(A_s=2.1\times10^{-9}\) using $\mathcal P_\pi^{\rm full}$. It illustrates how the observational normalization varies with the bath parameters, and how a large hierarchy can be reached at large dissipation and large temperature.
The right panel tests the accuracy of the leading white-noise spectrum $\mathcal P_\pi^{\rm LO}$, expressing its error relative to $\mathcal P_\pi^{\rm full}$ in units of the observational uncertainty on the scalar amplitude \(\sigma_{A_s}/A_s\simeq0.014\) \cite{Planck:2018vyg}. 
This uncertainty provides a practical benchmark for the accuracy of the approximation. Light regions satisfy this criterion, while dark regions have larger errors; the green dashed contour marks the boundary.
The white-noise approximation works well when the temperature is sufficiently high and dissipation is sufficiently strong. At lower temperatures or weaker dissipation, the frequency dependence of the noise can produce corrections larger than the observational uncertainty, requiring the unexpanded kernel to achieve the same accuracy. The cyan curve marks where the two spectra coincide, with the sign of their difference indicated on either side. The white dashed line at $T/H=10$ provides a reference hierarchy for which the thermal correlation time is at least ten times shorter than the Hubble time.

At weak dissipation, the difference between the two spectra receives an appreciable contribution from frequencies above $T$, where the white-noise expansion fails. This contribution can be extracted from the large-$|x|$ behaviour of the Mellin integral. Since the full integrand decreases as $|x|^{-1-\gamma/H}$, the region $|x|\gtrsim T/H$ produces a correction proportional to $(H/T)^{\gamma/H}$. In the weak-dissipation, high-temperature regime, this gives the approximation
\begin{equation}
\mathcal P_\pi^{\rm full}-\mathcal  P_\pi^{\rm LO}
\simeq
\frac{H^2}{4\pi^2} \left(\frac{H}{T}\right)^{\gamma/H}.
\label{eq:power-spectrum-zero-point-estimate}
\end{equation}
As \(\gamma/H\to0^+\), this estimate approaches the vacuum normalization
\(\mathcal P_{\pi,0}=H^2/(4\pi^2)\). This limit reflects the high-frequency
quantum noise of the bath, not the initial-state contribution
\(G^K_{\rm initial}\), which we neglect in both spectra. Recovering the
vacuum normalization here relies on extending the Ohmic response to
arbitrarily high frequencies before taking the weak-dissipation limit.
Physically, the bath sources fluctuations while the physical frequency
of the mode exceeds \(T\). From the time this frequency falls below \(T\)
until freeze-out, the mode redshifts for approximately \(\ln(T/H)\)
e-folds. Dissipation reduces the power in these earlier fluctuations
by a factor of \((H/T)^{\gamma/H}\). At weak dissipation, a substantial
fraction survives, so a high temperature alone does not guarantee an
accurate white-noise spectrum.

At moderate and strong dissipation, the fluctuations generated at early times are efficiently damped. The leading difference between the two spectra then comes from the first frequency-dependent correction to the white-noise kernel. Expanding the thermal factor and performing the response-weighted integral gives
\begin{equation}
1-\frac{\mathcal P_\pi^{\rm LO}}{\mathcal P_\pi^{\rm full}}
\simeq
\frac{(\beta H)^2}{16}\,
\frac{6-\gamma/H}{\gamma/H-1},
\qquad
\gamma>H.
\label{eq:power-spectrum-memory-estimate}
\end{equation}
This expression applies at sufficiently high temperature, where the correction is small, and away from $\gamma=H$, where the expansion ceases to be uniform. 
%
Equation~\eqref{eq:power-spectrum-memory-estimate} explains both the accuracy of the white-noise approximation at high temperature and the change of sign visible in \cref{fig:power-spectrum-accuracy-scan}. Below $\gamma/H=6$, the leading correction increases the spectrum relative to the white-noise result; above this value, it decreases it. At $\gamma/H=6$, this correction vanishes and the difference is determined by subleading terms, which shift the equality curve at finite temperature.

The comparison measures the effect of retaining the frequency dependence of the noise. Once these corrections become relevant at the desired accuracy, other effects omitted from the fixed-background, leading local-DKMS description must also be assessed. These include departures from local thermal equilibrium and fluctuations of the bath. The unexpanded result therefore provides a benchmark for this particular noise model; establishing the accuracy of a microscopic warm-inflation prediction requires control over these additional effects.


\subsection{Primordial non-Gaussianities}
\label{subsec:primordial-non-gaussianity}

We now compute the contact bispectrum using the Green functions of \cref{subsec:scalar-power-spectrum} and interaction vertices
derived from the open effective action of \cref{subsec:single-field-goldstone-eft},
\begin{equation}
    \begin{aligned}
        S^{(2)}&=S_{\mathrm U}^{(2)}+S_{\mathrm {FD}}^{(2)},\\
        S^{(3)}&=S_{\mathrm U}^{(3)}+S_{\mathrm T}^{(3)}+S_{\nabla}^{(3)}.
    \end{aligned}
\label{eq:contact-bispectrum-cubic-action}
\end{equation}
Here the Goldstone field and the couplings are canonically normalized, and the
lower-point descendants have been removed according to the hierarchy stated in \cref{subsec:single-field-goldstone-eft}. For simplicity, we set \(c_s=1\) and \(g_2=0\), so the unitary cubic sector contains only the \(g_1\) interaction.
The Green functions incorporate the quadratic dissipation and noise
parameters nonperturbatively, while each cubic vertex is treated to first
order in its coupling. All three templates are evaluated using Green
functions with the same quadratic parameters, so their differences arise
solely from the corresponding cubic interactions.

Let \(X\in\{\mathrm U,\mathrm T,\nabla\}\) label the remaining unitary
vertex and the two DKMS combinations. Including all external-leg
permutations, the contact diagrams of the canonically normalized Goldstone
field can be written as
\begin{equation}
\begin{aligned}
B_{\pi,X}
&=i\int d\eta\,
V^X_{ABC}(\eta;\boldsymbol k_i)
\big[-iG^{rA}(\eta_*,\eta;k_1)\big]\\
&\quad\times
\big[-iG^{rB}(\eta_*,\eta;k_2)\big]
\big[-iG^{rC}(\eta_*,\eta;k_3)\big]
+\mathrm{perms.},
\end{aligned}
\label{eq:contact-bispectrum-integral}
\end{equation}
where $A, B, C \in (r,a)$ with \(G^{ra}=G^R\) and \(G^{rr}=G^K\), so that each \(r\)-field at the vertex supplies the statistical propagator \(-iG^K=\langle\pi_r\pi_r\rangle'\) and each \(a\)-field supplies \(-iG^R\), as in \cref{eq:keldysh-convention}. The vertex function \(V^X\) contains the coupling constant, the scale factors, the derivatives, and any explicit factor of \(i\) of the corresponding monomial, and all six assignments of the external legs are included.

Using \cref{eq:pi-zeta-conversion}, we define the equilateral amplitude at the pivot scale by
\begin{equation}
\begin{aligned}
f_{\rm NL}^{X}(k_*)
&\equiv
\frac{5}{18}
\frac{B_{\zeta,X}(k_*,k_*,k_*)}{P_\zeta^2(k_*)}
=
-\frac{5}{18}\frac{f_\pi^2}{H}
\frac{B_{\pi,X}(k_*,k_*,k_*)}{P_\pi^2(k_*)}.
\end{aligned}
\label{eq:equilateral-fnl}
\end{equation}
The bispectrum and power spectrum are both evaluated using the leading white-noise Green functions of \cref{subsec:scalar-power-spectrum}. Since each cubic interaction is treated to first order, its contribution to $f_{\rm NL}^{X}$ is proportional to the corresponding dimensionless coupling $\widehat g_X$, defined in \cref{subsec:single-field-goldstone-eft}. We display the results for $\widehat g_X=1$; the amplitude for any other value follows by multiplication by $\widehat g_X$. At fixed dimensionless couplings, the dependence on $f_\pi$ cancels, leaving the amplitudes dependent only on $\gamma/H$ and $\beta H$ for the choice $c_s=1$ used here.
To describe the momentum dependence separately from the equilateral amplitude, we define
\begin{equation}
\mathcal S_X(x_2,x_3;k_*)
=
\frac{(x_2x_3)^2
B_{\pi,X}(k_*,x_2k_*,x_3k_*)}
{B_{\pi,X}(k_*,k_*,k_*)},
\qquad
x_2\equiv\frac{k_2}{k_1},
\qquad
x_3\equiv\frac{k_3}{k_1}.
\label{eq:shape-definition}
\end{equation}
Thus $f_{\rm NL}^{X}$ measures the equilateral amplitude, while $\mathcal S_X$ describes the shape across momentum triangles, with $\mathcal S_X(1,1;k_*)=1$. In the exact de Sitter limit with constant background parameters considered here, both quantities are independent of the pivot scale $k_*$. We also set $H=1$ in the numerical calculation, since the normalized results depend only on dimensionless ratios.

\paragraph{Equilateral amplitudes $f_{\rm NL}^{X}$.}

To clarify the role of the temperature chosen for the numerical plots, we examine how the three amplitudes $f_{\rm NL}^{X}$ depend on $T$ at fixed dimensionless couplings. This dependence follows from the propagators entering each diagram. At fixed quadratic response, every Keldysh propagator is proportional to $T$ in the white-noise approximation. The unitary vertex $\dot\pi_a\dot\pi_r^2$ supplies two Keldysh propagators, so its bispectrum scales as $T^2$. This factor cancels against the same dependence in $P_\pi^2$. The companion vertex $\dot\pi_a^3$ supplies only retarded propagators and gives a correction suppressed by $\mathcal{O}((\beta H)^2)$ at equilateral momenta, leaving a weak temperature dependence in $f_{\rm NL}^{\mathrm U}$. For the two bath-induced combinations, the temperature factors from the propagators, the explicit powers of $\beta$ in the vertices, and the normalization of the couplings cancel completely. Consequently, $f_{\rm NL}^{\mathrm T}$ and $f_{\rm NL}^{\nabla}$ are temperature independent at fixed dimensionless couplings at this order.

\begin{figure}[h]
\centering
\includegraphics[width=\textwidth]{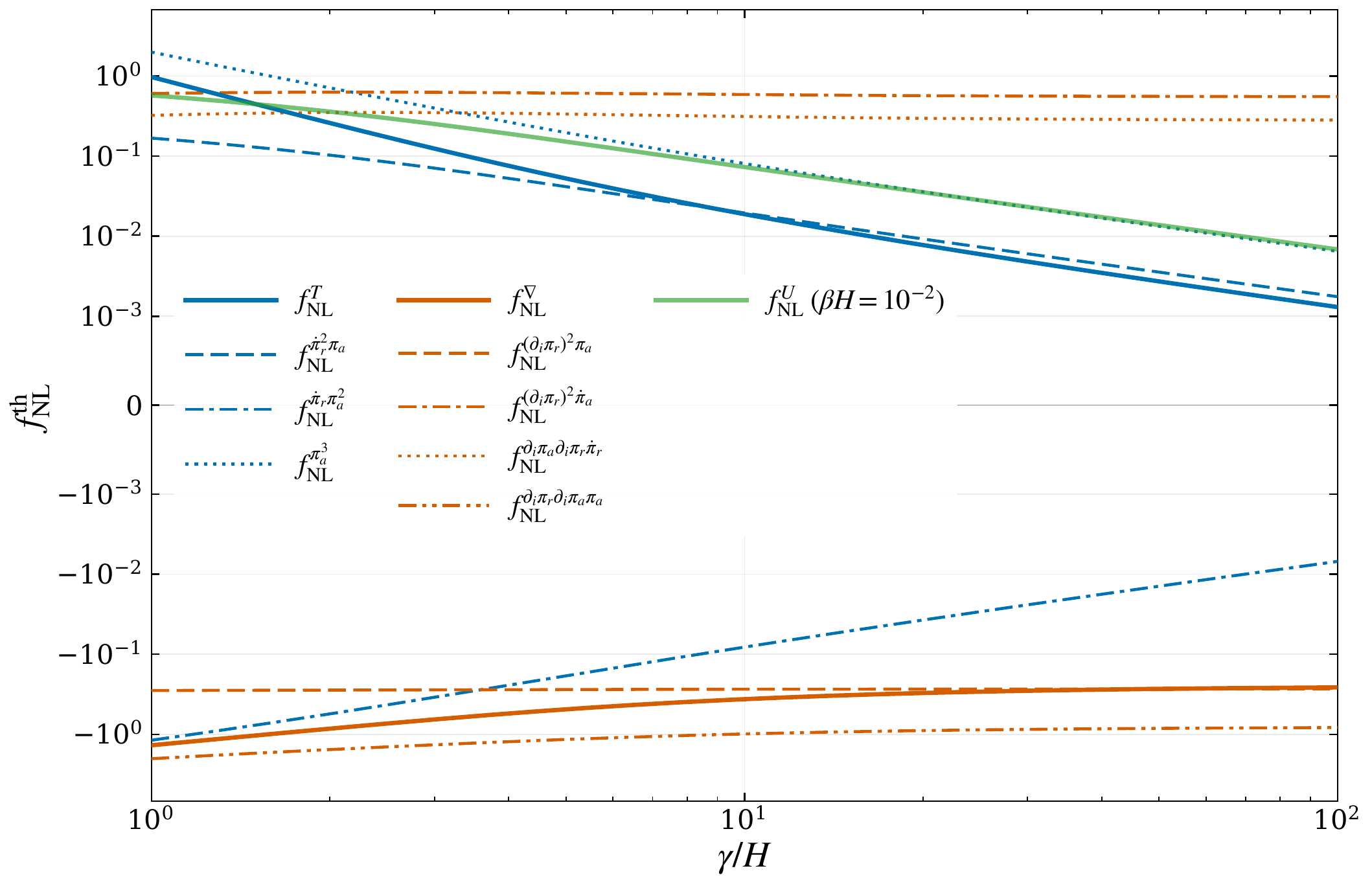}
\caption{
Equilateral bispectrum amplitudes as functions of $\gamma/H$, with
$\widehat g_{\mathrm U}=\widehat g_{\mathrm T}=\widehat g_\nabla=1$, $c_s=1$, and
$\beta H=10^{-2}$.
Blue and orange curves correspond to the temporal ($T$) and spatial
($\nabla$) combinations, respectively.
Solid curves show their total amplitudes, while the different dashed
and dotted curves show individual operator contributions.
The green solid curve denotes the full unitary benchmark $f_{\rm NL}^{U}$. Opposite-sign contributions partially cancel within each combination, reducing the total relative to the sum of the absolute individual
contributions. }
\label{fig:equilateral-amplitudes}
\end{figure}

We evaluate the bispectra for $1\leq\gamma/H\leq100$ and choose $\beta H=10^{-2}$ for the unitary reference and the normalized shapes. This parameter range lies within the region where the white-noise power spectrum is accurate according to the right panel of \cref{fig:power-spectrum-accuracy-scan}. The bath-induced amplitude curves also apply at other temperatures within the validity of the leading local approximation, provided that the dimensionless couplings are held fixed.
Figure~\ref{fig:equilateral-amplitudes} shows the equilateral amplitudes $f_{\rm NL}^{X}$ generated by the three cubic interactions. The temporal combination $S_{\mathrm T}^{(3)}$ contains $\pi_a^3$ and its DKMS partners with time derivatives, while the spatial combination $S_\nabla^{(3)}$ contains a contracted pair of spatial derivatives. Each combination produces several contributions with different signs. These contributions partially cancel, making the magnitude of the total temporal amplitude substantially smaller than the magnitudes of its individual terms. The spatial combination exhibits a similar, less complete cancellation.

As $\gamma/H$ increases, the magnitude of the temporal amplitude $f_{\rm NL}^{\mathrm T}$ decreases strongly. For the chosen couplings, the spatial amplitude $f_{\rm NL}^{\nabla}$ remains negative and varies more slowly. The unitary reference $f_{\rm NL}^{\mathrm U}$ includes both the $\dot\pi_a\dot\pi_r^2$ and $\dot\pi_a^3$ vertices, evaluated with the same dissipative propagators at $\beta H=10^{-2}$. Its temperature dependence comes entirely from the latter contribution, which is suppressed by $\mathcal{O}((\beta H)^2)$ at equilateral momenta.

\begin{figure}[h]
\centering
\includegraphics[width=\textwidth]{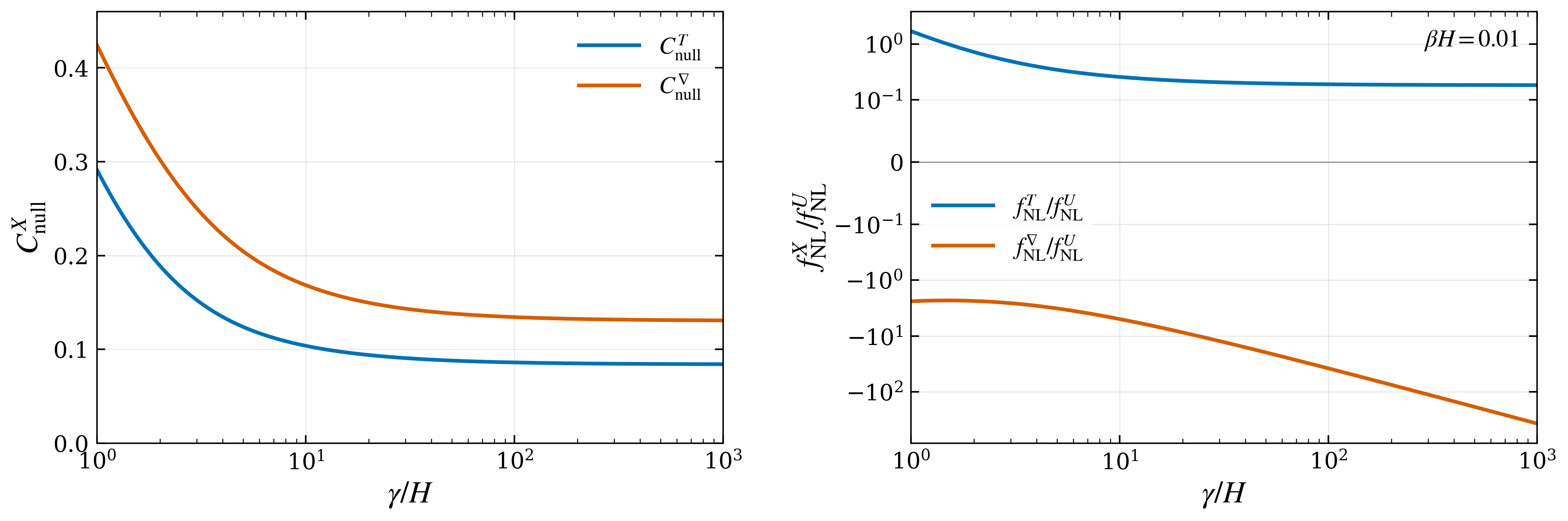}
\caption{
$f_{\mathrm{NL}}$ cancellation and amplitude ratios as functions of
$\gamma/H$, with $\widehat g_{\mathrm U}=\widehat g_{\mathrm T}=\widehat g_\nabla=1$,
$c_s=1$, and $\beta H=10^{-2}$.
Blue and orange curves denote the temporal ($T$) and spatial
($\nabla$) combinations, respectively.
\textit{Left}: The cancellation measure
$\mathcal C_{\rm null}^{X}=|f_{\rm NL}^{X}|/
\sum_{i\in X}|f_{{\rm NL},i}^{X}|$ defined in \cref{eq:bispectrum-cancellation-ratio}. \textit{Right}: $f_{\mathrm{NL}}^T$ and $f_{\mathrm{NL}}^{\nabla}$ relative to the unitary benchmark $f_{\mathrm{NL}}^U$. At fixed dimensionless couplings, $f_{\rm NL}^{T}$ and $f_{\rm NL}^{\nabla}$ are independent of $\beta H$, while
$f_{\rm NL}^{U}$ retains a weak dependence solely through the
$\dot{\pi}_a^{\,3}$ contribution, which scales as $(\beta H)^2$;
varying $\beta H$ from $10^{-3}$ to $10^{-1}$ changes
$f_{\rm NL}^{U}$ by at most $3.4\%$ over the plotted range.}
\label{fig:bispectrum-cancellation-and-ratios}
\end{figure}

To quantify the cancellation within a complete bath combination, we define the cancellation ratio
\begin{equation}
\mathcal C^{X}_{\mathrm{null}}(k_*)
\equiv
\frac{
\left|\displaystyle\sum_{m\in X}
B_{\pi,X}^{(m)}(k_*,k_*,k_*)\right|
}{
\displaystyle\sum_{m\in X}
\left|B_{\pi,X}^{(m)}(k_*,k_*,k_*)\right|
}
=
\frac{
\left|B_{\pi,X}(k_*,k_*,k_*)\right|
}{
\displaystyle\sum_{m\in X}
\left|B_{\pi,X}^{(m)}(k_*,k_*,k_*)\right|
}.
\label{eq:bispectrum-cancellation-ratio}
\end{equation}
where \(m\) runs over the monomials (single vertices) in \(X=\mathrm T,\nabla\). 
The left panel of Figure~\ref{fig:bispectrum-cancellation-and-ratios} plots the cancellation ratios
$\mathcal C_{\rm null}^{\mathrm T}$ and
$\mathcal C_{\rm null}^{\nabla}$.
At $\gamma/H=1$, their values are approximately $0.29$ and $0.42$,
respectively. As $\gamma/H$ increases, they decrease toward nonzero limiting
values of approximately $0.08$ and $0.13$, but remain appreciably larger than \(\beta H=10^{-2}\).  As discussed in
\cref{subsec:single-field-goldstone-eft}, the stationary flat-space cancellation relies on a relation between a late-time retarded leg and the derivative of a statistical leg. In de Sitter, this relation is approximately recovered deep inside the horizon
but is violated near freeze-out, where \(\Gamma_{\rm sys}(p_c)\sim H\). This explains why the cancellation
fractions depend on \(\gamma/H\) and remain nonzero in the leading local theory. 

The right panel of Figure~\ref{fig:bispectrum-cancellation-and-ratios} compares $f_{\rm NL}^{\mathrm T}/f_{\rm NL}^{U}$ and $f_{\rm NL}^{\nabla}/f_{\rm NL}^{U}$.
At equal $\widehat g_{\mathrm T}=\widehat g_\nabla$, the former approaches a positive constant at large dissipation, while the latter remains negative and grows in magnitude proportionally to $\gamma/H$. This relative enhancement follows the momentum factor $p_c^2/(c_s^2H^2)$ in the estimate of \cref{subsec:single-field-goldstone-eft}: for $c_s=1$, $p_c\sim H$ at weak dissipation, while $p_c^2\sim\gamma H$ in the overdamped regime. The ratios are not fixed by this scaling alone, because the combinations have different signed shape integrals and cancellation fractions.

\paragraph{Shape function $\mathcal S_X$.}

\begin{figure}[h]
\centering
\includegraphics[width=\textwidth]{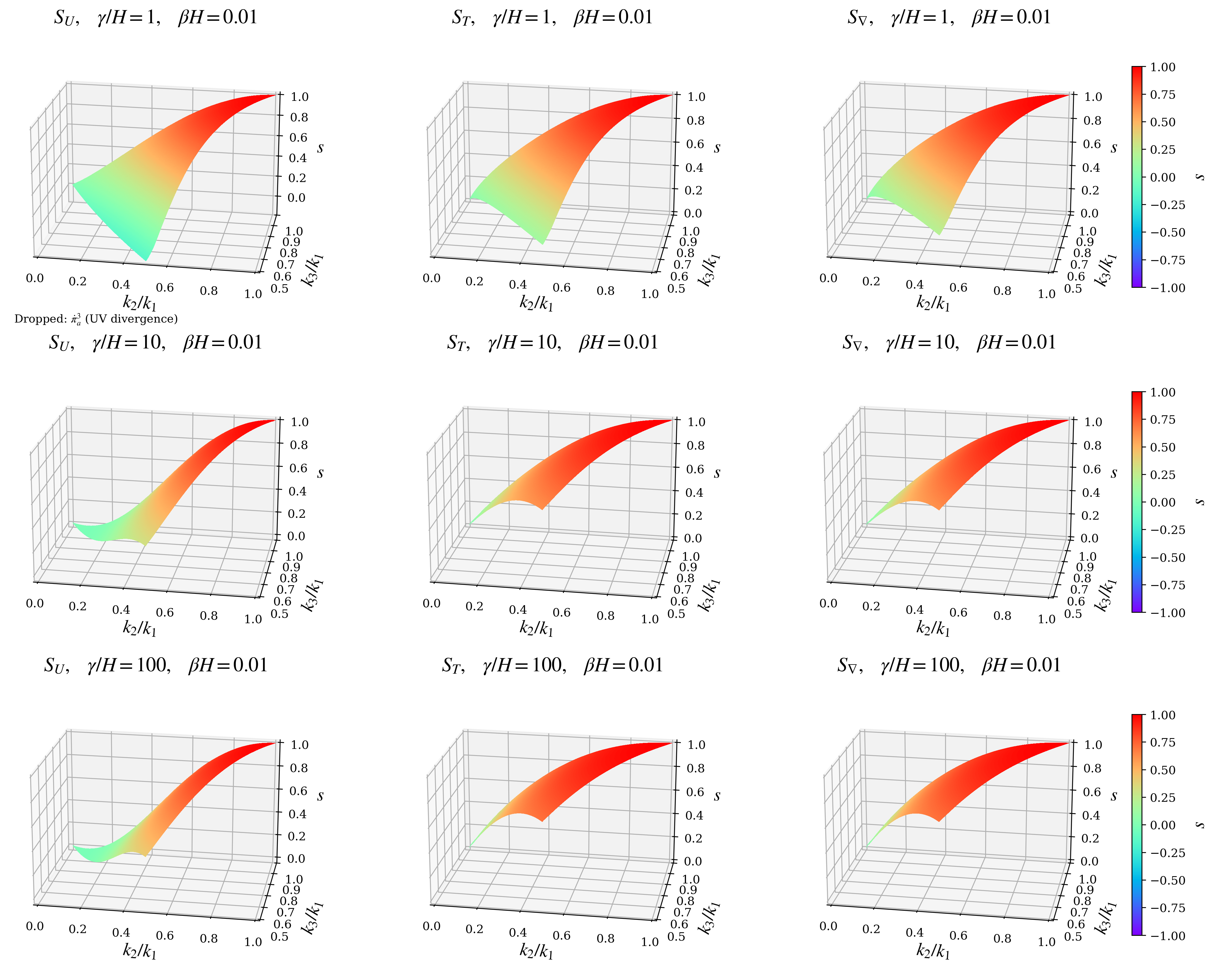}
\caption{Equilateral-normalized shapes
\(\mathcal S_{\mathrm U}\), \(\mathcal S_{\mathrm T}\), and
\(\mathcal S_\nabla\), shown by columns for
\(\gamma/H=1,10,100\) from top to bottom. We use
\(\beta H=10^{-2}\), \(c_s=1\), and equal unit
dimensionless couplings. The surfaces cover the ordered triangle
domain \(0\leq k_2/k_1\leq k_3/k_1\leq1\) with
\(k_2+k_3\geq k_1\). 
In the first-row unitary panel only
the \(\dot\pi_r^2\dot\pi_a\) vertex is plotted, since the omitted \(\dot\pi_a^3\) integral fails to converge at the exactly folded boundary for small dissipation \(\gamma=H\) (see main text).
}
\label{fig:normalized-bispectrum-shapes}
\end{figure}

We now compare the momentum dependence of the three bispectra using the shape functions $\mathcal S_X$ defined in \cref{eq:shape-definition}, which are normalized to unity at equilateral momenta. The normalized shapes in \cref{fig:normalized-bispectrum-shapes} peak near the equilateral configuration. The two bath-induced shapes  \(\mathcal S_{\mathrm T}\) and \(\mathcal S_\nabla\) have broadly similar profiles and exhibit a relative enhancement toward the folded edge compared with the unitary shape at all displayed dissipation rates. For \(\gamma/H\gtrsim10\), all three normalized shapes show little further variation with dissipation. The near-degeneracy of $\mathcal S_{\mathrm T}$ and $\mathcal S_\nabla$ at large dissipation can be understood directly from the cubic actions. For constant couplings, integration by parts in Eq.~(\ref{eq:goldstone-bath-cubic-actions}) gives, up to boundary terms,
\begin{equation}\label{eq:spatial-cubic-action-by-parts}
S_\nabla^{(3)}
= g_\nabla \int d^4x\,a^3
\left(\beta\pi_a\dot\pi_r-i\pi_a^2\right)
\frac{\partial_i^2\pi_r}{a^2}.
\end{equation}
At $c_s=1$, the quadratic equation of motion in the white-noise
approximation reads
\begin{equation}\label{eq:goldstone-white-noise-field-equation}
\frac{\partial_i^2\pi_r}{a^2}
= \ddot\pi_r+(3H+\gamma)\dot\pi_r
-\frac{2i\gamma}{\beta}\pi_a.
\end{equation}
Near freeze-out, the overdamped slow mode varies on a time scale
of order $H^{-1}$, so $\ddot\pi_r$ and $3H\dot\pi_r$ are suppressed
relative to $\gamma\dot\pi_r$ by $H/\gamma$.
Substitution therefore gives, at leading order,
\begin{equation}\label{eq:overdamped-cubic-proportionality}
S_\nabla^{(3)}
\simeq -\frac{2\gamma g_\nabla}{\beta g_{\mathrm T}}S_{\mathrm T}^{(3)}
= -\frac{2\gamma}{H}
\frac{\widehat g_\nabla}{\widehat g_{\mathrm T}}S_{\mathrm T}^{(3)}.
\end{equation} 
The two contact bispectra consequently differ by a momentum-independent
factor. This factor cancels in the equilateral
normalization of Eq.~(\ref{eq:shape-definition}), giving
$\mathcal S_\nabla=\mathcal S_{\mathrm T}+\mathcal{O}(H/\gamma)$ at large dissipation,
despite their different signed amplitudes. 

The first-row unitary panel \(\mathcal S_{\mathrm U}\) requires a separate qualification. At \(\gamma=H\), the time integral from the
\(\dot\pi_a^3\) vertex fails to converge on the squeezed boundary $k_2\ll k_1=k_3$. \footnote{With \(z=k_2/(aH)\), each early-time retarded
leg scales as \(z^{1-\gamma/(2H)}\). Three time derivatives
and the measure \(a^4d\eta\) make the non-oscillatory folded
integrand scale as \(dz\,z^{2-3\gamma/(2H)}\); at
\(\gamma=H\) this is \(dz\,z^{1/2}\). The local EFT
therefore needs an initial-time or UV prescription there.}
Its \(\mathcal{O}((\beta H)^2)\) suppression at equilateral momenta is not uniform as the folded boundary is approached. The plotted \(\gamma=H\) unitary surface therefore shows only the \(\dot\pi_r^2\dot\pi_a\) contribution. A quantitative statement about the full folded unitary shape requires a specified initial-time or UV prescription for the $\dot\pi_a^3$ term.

\subsection{Cosmological collider signal from mediator}
\label{subsec:warm-collider-signal}

The squeezed bispectrum can retain a distinctive imprint of massive particles present during inflation. Their exchange generates a nonanalytic dependence on the momentum ratio, with logarithmic oscillations whose frequency encodes the particle mass when the field is sufficiently heavy. This is the cosmological collider signal~\cite{Arkani-Hamed:2015bza}. In warm quasi-single-field inflation, the visibility of this signal is governed by two competing effects: dissipation damps the mediator, while thermal noise continually excites it. Our goal is to determine how this competition changes the information carried by the signal and its amplitude. We compute the dissipation-induced shifts in the oscillation frequency and squeezed-limit envelope, together with the amplitude generated through the bath-sourced Keldysh propagator. Projected local DKMS relates the leading noise strength to dissipation, allowing us to follow both effects within the same effective description.

\paragraph{Signal generation.}

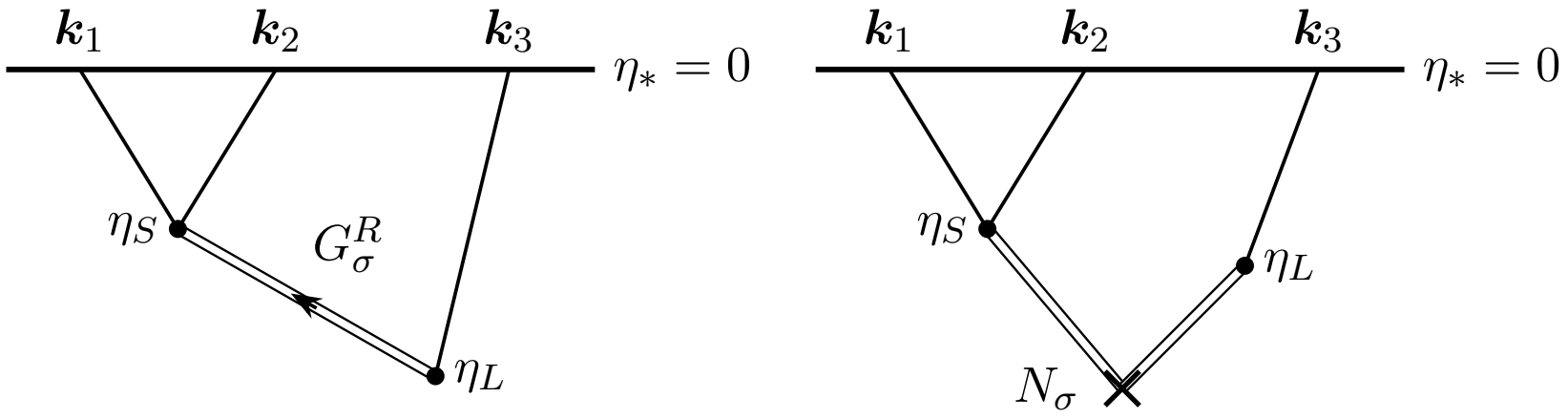
\begin{figure}[t]
\centering
\begin{tikzpicture}[
  scale=0.85, every node/.style={scale=0.9},
  line width=0.7pt,
  med/.style={double, double distance=1.4pt, line width=0.45pt},
  vtx/.style={circle, fill=black, inner sep=1.4pt},
  bdry/.style={line width=1.1pt}]
\begin{scope}
  \draw[bdry] (-0.2,0) -- (4.6,0);
  \node[right] at (4.6,0) {\(\eta_*=0\)};
  \coordinate (S) at (1.2,-1.3);
  \coordinate (L) at (3.3,-2.5);
  \draw (0.4,0) -- (S);
  \draw (2.0,0) -- (S);
  \draw (3.9,0) -- (L);
  \draw[med] (L) -- (S);
  \draw[-{Stealth[length=6pt]}] (2.33,-1.946) -- (2.12,-1.826);
  \node[vtx] at (S) {};
  \node[vtx] at (L) {};
  \node[above] at (0.4,0) {\(\boldsymbol k_1\)};
  \node[above] at (2.0,0) {\(\boldsymbol k_2\)};
  \node[above] at (3.9,0) {\(\boldsymbol k_3\)};
  \node[left] at (S) {\(\eta_S\)};
  \node[right] at (L) {\(\eta_L\)};
  \node[above right] at (2.15,-1.8) {\(G_\sigma^R\)};
  \node at (2.2,-3.5) {(a) retarded channel};
\end{scope}
\begin{scope}[xshift=6.6cm]
  \draw[bdry] (-0.2,0) -- (4.6,0);
  \node[right] at (4.6,0) {\(\eta_*=0\)};
  \coordinate (S) at (1.2,-1.3);
  \coordinate (L) at (3.3,-1.6);
  \coordinate (N) at (2.3,-2.6);
  \draw (0.4,0) -- (S);
  \draw (2.0,0) -- (S);
  \draw (3.9,0) -- (L);
  \draw[med] (N) -- (S);
  \draw[med] (N) -- (L);
  \draw[line width=1pt] (2.16,-2.74) -- (2.44,-2.46);
  \draw[line width=1pt] (2.16,-2.46) -- (2.44,-2.74);
  \node[vtx] at (S) {};
  \node[vtx] at (L) {};
  \node[above] at (0.4,0) {\(\boldsymbol k_1\)};
  \node[above] at (2.0,0) {\(\boldsymbol k_2\)};
  \node[above] at (3.9,0) {\(\boldsymbol k_3\)};
  \node[left] at (S) {\(\eta_S\)};
  \node[right] at (L) {\(\eta_L\)};
  \node[left] at (2.1,-2.6) {\(N_\sigma\)};
  \node at (2.2,-3.5) {(b) bath-sourced channel};
\end{scope}
\end{tikzpicture}
\caption{Exchange diagrams for the squeezed signal at order \(\lambda\rho\).
Thin lines are Goldstone bulk-to-boundary propagators, double lines are
mediator propagators, and the cross denotes the noise vertex with coefficient \(N_\sigma\). The hard modes
meet at \(\eta_S\) and the soft mode at \(\eta_L\). (a)~Retarded channel,
\(G_\sigma^R\). (b)~Noise-sourced channel, \(G_\sigma^K\) of
\cref{eq:collider-keldysh-convolution}}
\label{fig:collider-diagrams}
\end{figure}

For the effective action in \cref{subsec:quasi-single-field-eft}, the signal first appears at order \(\lambda\rho\), through a single-exchange diagram with one cubic vertex and one mixing vertex, as shown in Figure~\ref{fig:collider-diagrams}. Every Goldstone line therefore connects a bulk vertex to the late-time boundary \(\eta_*=0\). The corresponding bulk-to-boundary propagators are
\begin{equation}
\begin{aligned}
R_k(\eta)&\equiv G_\pi^R(0,\eta;k)
=\frac{H^2}{k^3}\bigl(\sin\kappa-\kappa\cos\kappa\bigr),
\\
K_k(\eta)&\equiv G_\pi^K(0,\eta;k)
=\frac{iH^2}{2k^3}\bigl(\cos\kappa+\kappa\sin\kappa\bigr),
\end{aligned}
\label{eq:collider-light-propagators}
\end{equation}
with $\kappa\equiv-k\eta   
$ such that the power spectrum is given by $P_\pi(k)\equiv-iK_k(0)= H^2/(2k^3)$.
Their derivatives with respect to the vertex time are
\begin{equation}
R_k'(\eta)=-\frac{H^2}{k^2}\,\kappa\sin\kappa,
\qquad
K_k'(\eta)=-\frac{iH^2}{2k^2}\,\kappa\cos\kappa .
\label{eq:collider-light-propagator-derivatives}
\end{equation}
The mediator propagators \(G_\sigma^R\) and \(G_\sigma^K\) are given by
\cref{eq:scalar-retarded-propagator,eq:white-noise-keldysh-bessel-form}, with \(\gamma\to\gamma_\sigma\) and
\(m\to m_\sigma\). 

The collider signal corresponds to the part of the bispectrum that is nonanalytic in
the momentum ratio $r$ defined below. In the squeezed configuration
\begin{equation}
k_1=k_2\equiv k_S,
\qquad
k_3\equiv k_L,
\qquad
r\equiv\frac{k_L}{k_S}\ll1 ,
\label{eq:collider-squeezed-variables}
\end{equation}
it arises from the permutation in which the soft mode \(k_L\) enters the
mixing vertex, at time \(\eta_L\), and the two hard modes meet at the cubic
vertex, at time \(\eta_S\), as illustrated in \cref{fig:collider-diagrams}.
The mediator propagates with comoving momentum $k_L$ from the mixing vertex, active around soft-mode horizon crossing, to the cubic vertex, active around hard-mode horizon crossing. Its evolution between these two times produces the characteristic dependence on $k_L/k_S$. 

The mixing
vertex is active around \(-k_L\eta_L=\mathcal{O}(1)\), when the soft mode crosses the
horizon, whereas the cubic vertex is active around \(-k_S\eta_S=\mathcal{O}(1)\), where
\(-k_L\eta_S=\mathcal{O}(r)\). The late-time behavior of the mediator at the hard
vertex, \((-k_L\eta_S)^{\Delta_\pm}\), therefore gives the nonanalytic
dependence \(r^{\Delta_\pm}\), with \(\Delta_\pm\) defined in
\cref{eq:collider-late-time-exponents}. In the other two permutations the
mediator carries a hard momentum, and the result is analytic in \(r\). 
To extract the nonanalytic squeezed signal, we retain the cubic terms containing $\sigma_r$,
\begin{equation}
S^{(3)}\supset
2\lambda\int d\eta\,d^3x\,a^2\sigma_r
\left[-\pi_r'\pi_a'+\partial_i\pi_r\partial_i\pi_a\right].
\label{eq:collider-relevant-cubic-vertex}
\end{equation}
The terms containing $\sigma_a$ contribute only to the smooth background. Indeed, contracting $\sigma_a$ at the hard vertex with $\sigma_a$ at the mixing vertex gives zero. Contracting it with $\sigma_r$ instead gives $G_\sigma^A(\eta_S,\eta_L;k_L)=G_\sigma^R(\eta_L,\eta_S;k_L)$, which requires the mixing vertex to occur later, $\eta_L>\eta_S$.
This ordering excludes the earlier soft-mode horizon-crossing region responsible for the collider signal. During and after the hard interaction, the soft mode is already outside the horizon. With the propagators and initial-state prescription used here, the remaining contribution can be expanded in integer powers of $k_L/k_S$ and belongs to the analytic background.

The two mixing insertions of \cref{eq:two-field-ra-interactions} that we reproduce here for clarity
\begin{align}\label{eq:collider-mixing-vertex}
    S^{(2)}_{\rm mix}={}&-\rho\int d\eta\,d^3x\,a^3
\bigl(\pi_a'\sigma_r+\pi_r'\sigma_a\bigr).
\end{align}
define
two channels appearing in \cref{fig:collider-diagrams}. In the retarded channel,
selected by \(-\rho a^3\pi_r'\sigma_a\), the fluctuation of the soft Goldstone
converts into the mediator at \(\eta_L\), and the mediator propagates causally
through \(G_\sigma^R\) to the later hard vertex. In the bath-sourced channel,
selected by \(-\rho a^3\pi_a'\sigma_r\), the mediator line is the Keldysh
function \(G_\sigma^K\). A noise kick at an earlier time excites a mediator
fluctuation that reaches both vertices. At \(\eta_L\) it drives the soft
Goldstone through its retarded response, and at \(\eta_S\) it modulates the
hard pair, so the mixing time may lie on either side of \(\eta_S\). In the
unitary theory the same channel is present, with the bath noise replaced by
the vacuum fluctuations of \(\sigma\).

\paragraph{Evaluating the warm cosmological collider signal.}

We now express the two exchange channels as integrals over the mixing and cubic vertex times, separating the common contribution of the two hard external legs from the soft Goldstone and mediator propagators.
For the contribution in which the two hard external legs $1,2$ attach to the cubic vertex and the soft leg $3$ attaches to the mixing vertex, denoted by $12|3$, the two channels combine into
\begin{equation}
\begin{split}
    B'_{12|3}
&=2\lambda\rho\int_{-\infty}^{0}d\eta_S\,a^2(\eta_S)\,
\mathcal W^K_{k_S}(\eta_S) \\
&\times \int_{-\infty}^{0}d\eta_L\,a^3(\eta_L)
\Bigl[K_{k_L}'(\eta_L)\,G_\sigma^R(\eta_S,\eta_L;k_L)
+R_{k_L}'(\eta_L)\,G_\sigma^K(\eta_S,\eta_L;k_L)\Bigr],
\end{split}
\label{eq:collider-two-channels}
\end{equation}
where
\begin{equation}
\mathcal W^K_{k_S}(\eta_S)
\equiv2\Bigl[-K_{k_S}'(\eta_S)R_{k_S}'(\eta_S)
+k_S^2K_{k_S}(\eta_S)R_{k_S}(\eta_S)\Bigr]
\label{eq:collider-hard-kernel-definition}
\end{equation}
collects the two hard legs at the cubic vertex. The prefactor
\(2\lambda\rho=i^2(-i)^4(2\lambda)(-\rho)\) comes from the two insertions, the
four contractions, and the two couplings. The first term in the bracket is
the retarded channel, restricted to \(\eta_L<\eta_S\) by the step function in \(G_\sigma^R\). The second is the noise-sourced channel; its mediator Keldysh propagator \(G_\sigma^K\) is symmetric under exchange of the two time variables. \\

To extract the squeezed signal, we first measure each vertex time in units of the momentum entering that vertex,
\begin{equation}
x\equiv-k_S\eta_S,
\qquad
y\equiv-k_L\eta_L.
\label{eq:collider-dimensionless-times}
\end{equation}
The hard interaction occurs around $x=\mathcal{O}(1)$, while soft-mode horizon crossing corresponds to $y=\mathcal{O}(1)$. Since $r=k_L/k_S\ll1$, the mediator's soft momentum at the hard vertex satisfies $-k_L\eta_S=rx\ll1$. This separation will allow us to use its late-time expansion at the hard vertex while retaining its full evolution at the mixing vertex. Under this change of variables, the transformed measures are
\begin{equation}\label{eq:collider-vertex-measures}
a^2(\eta_S)\,|d\eta_S|
=\frac{k_S}{H^2}\frac{dx}{x^2},
\qquad
a^3(\eta_L)\,|d\eta_L|
=\frac{k_L^2}{H^3}\frac{dy}{y^3}.
\end{equation}
The external Goldstone propagators are elementary functions in these variables. Using \cref{eq:collider-light-propagators,eq:collider-light-propagator-derivatives}, the soft factors become
\begin{equation}\label{eq:collider-soft-goldstone-legs}
K_{k_L}'(\eta_L)
=-\frac{iH^2}{2k_L^2}\,y\cos y,
\qquad
R_{k_L}'(\eta_L)
=-\frac{H^2}{k_L^2}\,y\sin y,
\end{equation}
while the two hard legs combine into
\begin{equation}
\mathcal W^K_{k_S}(\eta_S)
=\frac{iH^4}{k_S^4}\,w(x),
\qquad
w(x)\equiv
\frac12\sin(2x)-x\cos(2x)-x^2\sin(2x).
\label{eq:collider-hard-weight}
\end{equation}
We similarly factor out the dimensional normalization of the mediator propagators,
\begin{equation}\label{eq:collider-dimensionless-propagators}
G_\sigma^{R,K}(\eta_S,\eta_L;k_L)
=\frac{H^2}{k_L^3}\,\widehat G^{R,K}(rx,y).
\end{equation}
Substituting these expressions into \cref{eq:collider-two-channels} gives
\begin{equation}
\begin{split}
\frac{B'_{12|3}}{P_\pi(k_S)P_\pi(k_L)}
={}&
\frac{8i\lambda\rho}{H}
\int_0^\infty\frac{dx}{x^2}\,w(x)
\int_0^\infty\frac{dy}{y^2}
\left[
-\frac{i}{2}\cos y\,\widehat G^R(rx,y)
-\sin y\,\widehat G^K(rx,y)
\right].
\end{split}
\label{eq:collider-dimensionless-bispectrum}
\end{equation}
The function $w(x)$ contains the common hard-vertex contribution. The two terms in brackets describe the retarded and noise-sourced channels, respectively. At the order retained here, the momentum ratio $r$ enters through the mediator propagators.

We now determine their behaviour when the hard-vertex argument $rx$ becomes small. The relevant late-time exponents are
\begin{equation}
\alpha\equiv\frac32+\frac{\gamma_\sigma}{2H},
\qquad
\mu\equiv\sqrt{\frac{m_\sigma^2}{H^2}-\alpha^2},
\qquad
\Delta_\pm\equiv\alpha\pm i\mu.
\label{eq:collider-late-time-exponents}
\end{equation}
We take $\mu$ real, corresponding to an oscillating heavy mediator. The real part $\alpha$ controls its decay, while $\mu$ controls its oscillation frequency in logarithmic time. For the derivation of the nonanalytic coefficients, we initially restrict to $3/2<\alpha<2$; their extension outside this interval is obtained by analytic continuation, as described in \cref{app:noise-channel-mellin-barnes}.

To extract the powers governed by $\Delta_\pm$, we express the mediator propagators in terms of Bessel functions and expand their hard-vertex endpoint at late times. The propagators can be written compactly using $J_\pm(z)\equiv J_{\pm i\mu}(z)$ and
\begin{equation}
\mathcal J_\mu(z_1,z_2)
\equiv
\frac{
J_+(z_1)J_-(z_2)-J_-(z_1)J_+(z_2)
}{
i\sinh(\pi\mu)
}.
\label{eq:collider-bessel-combination}
\end{equation}
The retarded propagator follows from \cref{eq:scalar-retarded-propagator},
\begin{equation}
\widehat G^R(\xi,y)
=
-\frac{\pi}{2}\,\Theta(y-\xi)\,
\xi^\alpha y^{3-\alpha}\mathcal J_\mu(\xi,y),
\label{eq:sigma-retarded}
\end{equation}
where $\xi=rx$ denotes the soft momentum times the hard-vertex conformal time. The step function enforces propagation from an earlier mixing time, which corresponds to $y>\xi$.
The bath-sourced Keldysh propagator follows from \cref{eq:white-noise-keldysh-convolution}, with $\gamma/\beta\to N_\sigma$,
\begin{equation}
\widehat G^K(\xi,y)
=
\frac{2iN_\sigma}{H^2}
\int_{\max(\xi,y)}^\infty\frac{dz}{z^4}\,
\widehat G^R(\xi,z)\,\widehat G^R(y,z).
\label{eq:collider-keldysh-convolution}
\end{equation}
Here $z=-k_L\eta'$ labels the noise-insertion time. The lower limit requires the noise insertion to precede both vertices: the resulting mediator fluctuation propagates from that common source to each endpoint.

In the hard-interaction region $x=\mathcal{O}(1)$, the squeezed limit gives $\xi=rx\ll1$. We can therefore expand the Bessel functions at this endpoint,
\begin{equation}\label{eq:collider-bessel-small-argument}
J_\pm(\xi)
=
c_\pm\xi^{\pm i\mu}\left[1+\mathcal{O}(\xi^2)\right],
\qquad
c_+=c_-^*
\equiv\frac{2^{-i\mu}}{\Gamma(1+i\mu)}.
\end{equation}
Keeping the full dependence on the earlier time $y>rx$, the retarded propagator becomes
\begin{equation}
\widehat G^R(rx,y)
\simeq
\frac{i\pi}{2\sinh(\pi\mu)}
\left[
c_+(rx)^{\Delta_+}\,y^{3-\alpha}J_-(y)
-{\rm c.c.}
\right].
\label{eq:collider-retarded-late-branch}
\end{equation}
The omitted terms contain two additional powers of $rx$ in each branch. Here c.c.\ denotes the complex-conjugate branch obtained by $\mu\to-\mu$. The factors $(rx)^{\Delta_\pm}=r^{\Delta_\pm}x^{\Delta_\pm}$ expose the nonanalytic squeezed dependence and separate it from the remaining vertex integrals.\\

We are now able to evaluate the mixing-time integral in \cref{eq:collider-dimensionless-bispectrum}. Our aim is to isolate the coefficients multiplying the two late-time powers $(rx)^{\Delta_\pm}$. We treat the retarded and noise-sourced channels separately before combining them.
In the retarded channel, causality restricts the mixing time to $y>rx$. Substituting the late-time propagator \cref{eq:collider-retarded-late-branch} leaves the mixing integral
\begin{equation}\label{eq:collider-retarded-incomplete-moment}
\int_{rx}^\infty dy\,y^{1-\alpha}\cos y\,J_{-i\mu}(y)
\end{equation}
multiplying the $(rx)^{\Delta_+}$ branch, together with its complex-conjugate counterpart.
The noise-sourced channel contains an additional integral over the noise-insertion time $z$. It is useful to perform the mixing-time integral first. The integration domain can be written equivalently as
\begin{equation}\label{eq:collider-noise-integration-order}
\int_0^\infty dy\int_{\max(rx,y)}^\infty dz
=
\int_{rx}^\infty dz\int_0^z dy.
\end{equation}
For each noise insertion at $z$, the inner integral now includes all later mixing times, $0<y<z$. Both orderings relative to the hard vertex, $y>rx$ and $y<rx$, remain included.

Using \cref{eq:sigma-retarded,eq:collider-keldysh-convolution}, this exact rearrangement gives
\begin{equation}
\begin{aligned}
\int_0^\infty\frac{dy}{y^2}\,\sin y\,\widehat G^K(rx,y)
&=
\frac{i\pi^2N_\sigma}{2H^2}\,(rx)^\alpha
\int_{rx}^\infty dz\,
z^{2-2\alpha}\mathcal J_\mu(rx,z)\,\mathcal F(z),
\\
\mathcal F(z)
&\equiv
\int_0^z dy\,y^{\alpha-2}\sin y\,\mathcal J_\mu(y,z).
\end{aligned}
\label{eq:collider-full-keldysh-transfer}
\end{equation}
The function $\mathcal F(z)$ integrates the soft Goldstone response over the mixing times following a given noise insertion. It is independent of $r$. The remaining integral describes propagation from that noise insertion to the hard vertex.

We can now apply the late-time expansion at the hard endpoint. Using \cref{eq:collider-retarded-late-branch} with $y\to z$, the mixing and noise integrals accompanying the $(rx)^{\Delta_+}$ branch reduce to
\begin{equation}\label{eq:collider-noise-incomplete-moment}
\int_{rx}^\infty dz\,z^{2-2\alpha}J_{-i\mu}(z)\mathcal F(z).
\end{equation}
Thus both channels have a late-time power multiplying an integral whose lower limit is $rx$. To isolate the coefficient of the leading nonanalytic power, we extend this lower limit to zero and define
\begin{equation}
\begin{aligned}
\mathcal I_R(\alpha,\mu)
&\equiv
\int_0^\infty dy\,y^{1-\alpha}\cos y\,J_{-i\mu}(y) =
\frac{
\cos\!\left[\frac\pi2(2-\alpha-i\mu)\right]
\Gamma\!\left(\alpha-\frac32\right)
\Gamma(2-\alpha-i\mu)
}{
2^{2-\alpha}\sqrt\pi\,\Gamma(\alpha-1-i\mu)
},
\\[2mm]
\mathcal I_K(\alpha,\mu)
&\equiv
\int_0^\infty dz\,z^{2-2\alpha}J_{-i\mu}(z)\mathcal F(z).
\end{aligned}
\label{eq:collider-soft-integrals}
\end{equation}
These soft moments converge for $3/2<\alpha<2$. The retarded moment $\mathcal I_R$ has the closed expression given above, while a residue-series representation of the noise-sourced moment $\mathcal I_K$ is derived in \cref{app:noise-channel-mellin-barnes}.

Note that extending the lower limits to zero also introduces contributions from the intervals $0<y<rx$ and $0<z<rx$, which must be subtracted. After combining the two complex-conjugate branches, these subtractions give only integer powers: $(rx)^{2+2n}$ in the retarded channel and $(rx)^{3+2n}$ in the noise-sourced channel. For the latter, this follows from the endpoint expansion of $\mathcal F(z)$ as $z^\alpha$ times a series in $z^2$. These terms belong to the analytic background and do not change the leading nonanalytic coefficients.

Combining the two channels, the mixing-time integral therefore has the small-$rx$ expansion
\begin{align}\label{eq:collider-transfer-branches}
&\int_0^\infty\frac{dy}{y^2}
\left[
-\frac i2\cos y\,\widehat G^R(rx,y)
-\sin y\,\widehat G^K(rx,y)
\right]
\\
&\qquad=
\frac{\pi}{4\sinh(\pi\mu)}
\left\{
c_+
\left[
\mathcal I_R-\frac{2\pi N_\sigma}{H^2}\mathcal I_K
\right]
(rx)^{\Delta_+}
-{\rm c.c.}
\right\}
+\mathcal{O}\!\left((rx)^{\Delta_\pm+2}\right)
+\text{analytic terms}. \nonumber
\end{align}
Here c.c.\ denotes the complex-conjugate branch obtained by $\mu\to-\mu$. The coefficients $\mathcal I_R$ and $\mathcal I_K$ determine the relative contributions of the retarded response and bath noise to each nonanalytic branch.

It remains to integrate over the hard-vertex time $x$. Each power $(rx)^\Delta$ contributes the hard integral
\begin{equation}
\mathcal H(\Delta)
\equiv
\int_0^\infty dx\,x^{\Delta-2}w(x)
=
-\frac{\Delta(\Delta+1)}{2^{\Delta+1}}\,
\Gamma(\Delta-1)
\cos\!\left(\frac{\pi\Delta}{2}\right).
\label{eq:collider-hard-integral}
\end{equation}
Since $w(x)\simeq-2x^3/3$ at small $x$ and contains only oscillatory factors $e^{\pm2ix}$ at large $x$, the integral initially converges for $-2<{\rm Re}\,\Delta<0$. In this interval, the result follows from the Mellin transforms of $\sin2x$ and $\cos2x$. For the physical exponents ${\rm Re}\,\Delta=\alpha>0$, we use its analytic continuation, corresponding to the Bunch--Davies contour prescription for the oscillatory terms. The continued function has no poles for ${\rm Re}\,\Delta>-2$ and obeys $\mathcal H(\Delta^*)=\mathcal H(\Delta)^*$.

The leading nonanalytic bispectrum then factorizes into the soft moments and this hard integral,
\begin{equation}
\begin{split}
\frac{B'_{12|3}}{P_\pi(k_S)P_\pi(k_L)}
\supset{}&
\frac{2\pi i\lambda\rho}{H\sinh(\pi\mu)}
\Biggl\{
c_+\,\mathcal H(\Delta_+)
\left[
\mathcal I_R-\frac{2\pi N_\sigma}{H^2}\mathcal I_K
\right]
r^{\Delta_+}
-{\rm c.c.}
\Biggr\}.
\end{split}
\label{eq:collider-factorized-bispectrum}
\end{equation}
This expression extracts the asymptotic squeezed signal.\footnote{The endpoint expansion in \cref{eq:collider-transfer-branches} applies for $rx\ll1$ and cannot be substituted uniformly over the entire hard-time integral. With the Bunch--Davies $i\epsilon$ prescription, the Mellin convolution extracts the small-$r$ coefficients from the soft-transfer poles. Since $\mathcal H(\Delta)$ has no poles for ${\rm Re}\,\Delta>-2$, this procedure gives the stated asymptotic coefficients, but does not determine the complete bispectrum at finite $r$.}

The hard integral also determines which analytic terms survive. Since $\mathcal H(3+2n)=0$, the analytic noise-sourced terms proportional to $r^{3+2n}$ vanish after the hard-time integration. The retarded terms proportional to $r^{2+2n}$ survive; for example, $\mathcal H(2)=3/4$. For $3/2<\alpha<2$, their leading $r^2$ contribution is suppressed relative to a nonzero signal envelope $r^\alpha$ by $r^{2-\alpha}$. For $\alpha>2$, the $r^2$ background decays more slowly and can dominate the squeezed bispectrum. The collider signal remains identifiable through its nonanalytic powers $r^{\Delta_\pm}$.

\begin{figure}[t]
\centering
\includegraphics[width=\textwidth]{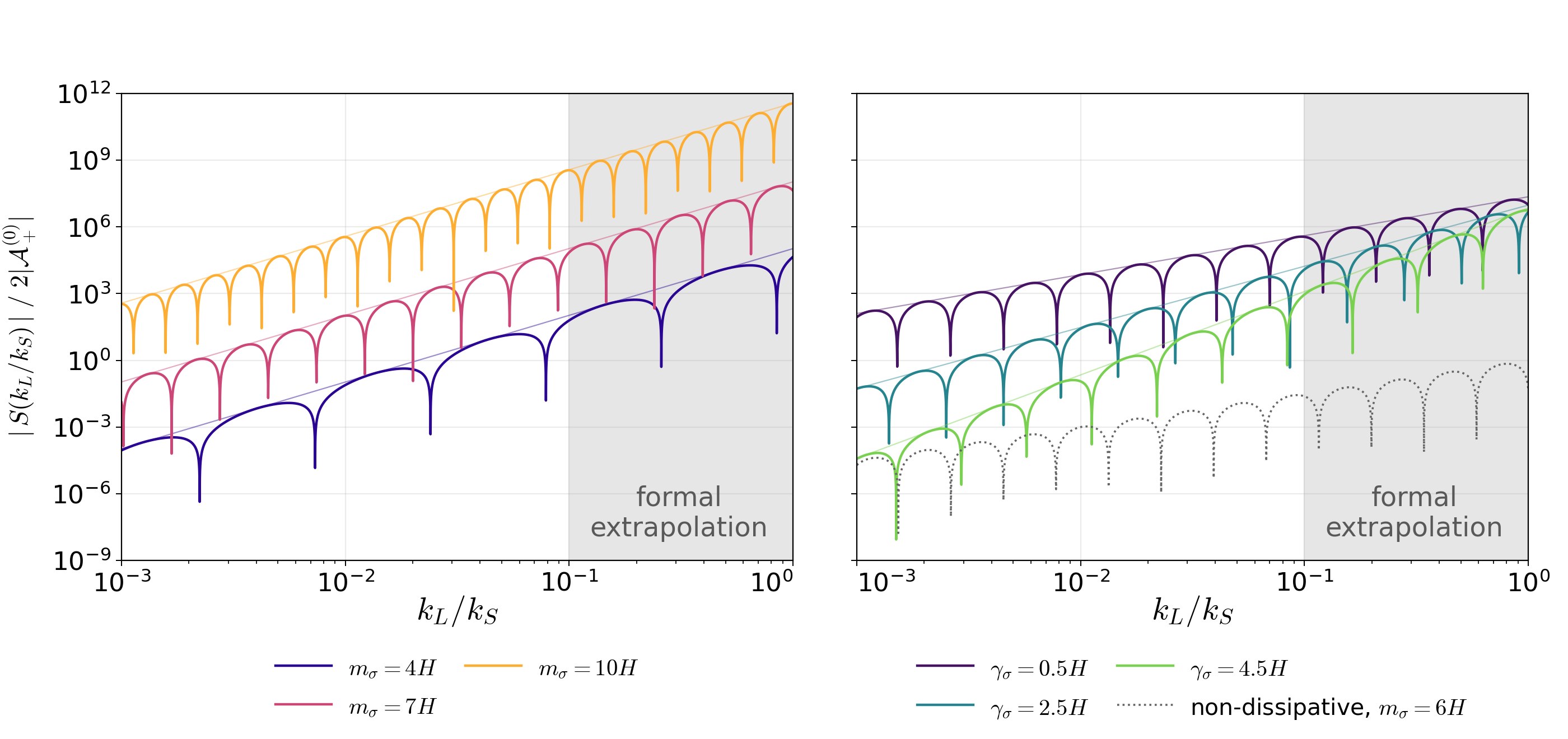}
\caption{Warm collider signal \cref{eq:collider-clock-signal} at
\(T=100H\), with \(N_\sigma=\gamma_\sigma/\beta\), as a function of the
momentum ratio, normalized to twice the coefficient \(\mathcal A_+^{(0)}\)
of the non-dissipative signal for the same mass given in \cref{eq:collider-unitary-coefficient}. \textit{Left}: \(\gamma_\sigma=3H\) and
\(m_\sigma=4H\), \(7H\), \(10H\). \textit{Right}: \(m_\sigma=6H\) and
\(\gamma_\sigma=0.5H\), \(2.5H\), \(4.5H\). Thin lines show the envelopes
\(|\mathcal A_+/\mathcal A_+^{(0)}|\,(k_L/k_S)^{3/2+\gamma_\sigma/2H}\), and
the oscillation frequency in \(\log(k_L/k_S)\) is
\([m_\sigma^2/H^2-(3/2+\gamma_\sigma/2H)^2]^{1/2}\). The grey dotted curve in the
right panel is the non-dissipative signal for \(m_\sigma=6H\),
\((k_L/k_S)^{3/2}|\cos[(m_\sigma^2/H^2-9/4)^{1/2}\log(k_L/k_S)+\arg\mathcal A_+^{(0)}]|\).
At fixed dissipation, heavier mediators oscillate faster, and their
normalized amplitude grows because \(\mathcal A_+^{(0)}\) is Boltzmann
suppressed. At fixed mass, stronger dissipation steepens the envelope and
slows the oscillation. The curves are extended to \(k_L/k_S=1\) (shaded),
where the squeezed-limit expression is only a formal extrapolation. There
the envelope equals \(|\mathcal A_+/\mathcal A_+^{(0)}|\), the quantity
shown in the left panel of \cref{fig:collider-signal-background}.}
\label{fig:collider-signal}
\end{figure}

We are now in position to extract the signal:

\begin{tcolorbox}[
title=\textbf{Main result: Warm cosmological collider signal.},
colback=black!4,
colframe=black!55,
colbacktitle=black!12,
coltitle=black,
breakable
]
Combining the retarded and noise-sourced channels, the leading nonanalytic signal in the squeezed limit $r=k_L/k_S\ll1$ is
\begin{equation}
\begin{aligned}
\frac{B_{\pi,\mathrm{signal}}'(k_S,k_S,k_L)}
     {P_\pi(k_S)P_\pi(k_L)}
&=
\mathcal A_+r^{\Delta_+}
+\mathcal A_+^*r^{\Delta_-}
\\
&=
2|\mathcal A_+|\,r^\alpha
\cos\!\left(\mu\log r+\arg\mathcal A_+\right),
\end{aligned}
\label{eq:collider-clock-signal}
\end{equation}
where
\begin{equation*}
\alpha=\frac32+\frac{\gamma_\sigma}{2H},
\qquad
\mu=\sqrt{\frac{m_\sigma^2}{H^2}-\alpha^2},
\qquad
\Delta_\pm=\alpha\pm i\mu.
\end{equation*}
The amplitude and phase are determined by
\begin{equation}
\begin{aligned}
\mathcal A_+
={}&
\frac{2\pi i\lambda\rho}{H\sinh(\pi\mu)}\,
\frac{2^{-i\mu}}{\Gamma(1+i\mu)}\,
\mathcal H(\Delta_+)
\left[
\mathcal I_R(\alpha,\mu)
-\frac{2\pi N_\sigma}{H^2}\,
\mathcal I_K(\alpha,\mu)
\right].
\end{aligned}
\label{eq:collider-coefficient}
\end{equation}
The two terms in brackets are the retarded and noise-sourced contributions. The conjugate branches in \cref{eq:collider-clock-signal} ensure that the signal is real. \\

\indent The signal oscillates in $\log r$ with frequency $\mu$ and has an envelope proportional to $r^\alpha=r^{3/2+\gamma_\sigma/(2H)}$. Oscillations require
\begin{equation}
m_\sigma>\alpha H
=\left(\frac32+\frac{\gamma_\sigma}{2H}\right)H.
\label{eq:collider-oscillatory-domain}
\end{equation}
At fixed mediator mass, increasing dissipation lowers the oscillation frequency and increases the suppression towards the squeezed limit, as seen in \cref{fig:collider-signal}. Below this threshold, the exponents become real and the signal consists of power laws, which can remain nonanalytic when their exponents are non-integer.
The factor $r^{\gamma_\sigma/(2H)}$ has a direct physical interpretation. Between soft- and hard-mode horizon crossing, the mediator evolves for a time $\Delta t\simeq H^{-1}\log(k_S/k_L)$. Friction supplies an additional damping factor $e^{-\gamma_\sigma\Delta t/2}=r^{\gamma_\sigma/(2H)}$, reducing the mediator amplitude that reaches the hard vertex. Positivity of the leading noise, together with $N_\sigma=\gamma_\sigma T$ and $T>0$, requires $\gamma_\sigma\geq0$. This factor therefore suppresses the signal towards increasingly squeezed configurations.
\end{tcolorbox}

\paragraph{Thermal enhancement.} 

To isolate the effect of the bath, we compare \(\mathcal A_+\) with
the same exchange in the unitary theory, \(\gamma_\sigma=N_\sigma=0\), with
\(\sigma\) in the Bunch--Davies vacuum. The mediator then has the mode
function
\(u_k(\eta)=\frac{\sqrt\pi}{2}e^{-\pi\mu_0/2}H(-\eta)^{3/2}H^{(1)}_{i\mu_0}(-k\eta)\),
with
\begin{equation}
\mu_0\equiv\sqrt{\frac{m_\sigma^2}{H^2}-\frac94},
\label{eq:collider-unitary-mu}
\end{equation}
and its Keldysh propagator is the vacuum one,
\(G_\sigma^K=i\,{\rm Re}[u_{k_L}(\eta_S)u_{k_L}^*(\eta_L)]\), instead of the
noise convolution \cref{eq:collider-keldysh-convolution}. The two
channels must now be combined before the late-time limit is taken, because
at \(\alpha=3/2\) the retarded moment \(\mathcal I_R\) diverges on its own.
Extracting the \(x^{3/2+i\mu_0}\) branch of \(u_{k_L}(\eta_S)\) and rotating
the mixing-time contour, \(y\to\mp it\), the bracket in
\cref{eq:collider-coefficient} is replaced by
\begin{equation}
\mathcal I^{(0)}(\mu_0)=\sqrt{2\pi}\,
\frac{\cosh\bigl(\frac{\pi\mu_0}{2}+\frac{i\pi}{4}\bigr)}{\cosh(\pi\mu_0)},
\qquad
\mathcal A_+^{(0)}
=\frac{2\pi i\lambda\rho}{H\sinh(\pi\mu_0)}\,
\frac{2^{-i\mu_0}}{\Gamma(1+i\mu_0)}\,
\mathcal H\!\left(\tfrac32+i\mu_0\right)\mathcal I^{(0)}(\mu_0),
\label{eq:collider-unitary-coefficient}
\end{equation}
where we used
\(\int_0^\infty dt\,t^{-1/2}e^{-t}K_{i\mu_0}(t)=\sqrt{\pi/2}\,\pi/\cosh(\pi\mu_0)\).
For \(\mu_0\gg1\), \(|\mathcal A_+^{(0)}|\) falls as \(e^{-\pi\mu_0}\) times a
power of \(\mu_0\). This is the \textit{Boltzmann suppression} of the standard collider
signal: in the vacuum, the mediator can only be produced by the expansion of the background spacetime. Since
\(\mathcal A_+\) and \(\mathcal A_+^{(0)}\) are both proportional to
\(\lambda\rho\), their ratio depends only on \(\gamma_\sigma/H\),
\(m_\sigma/H\) and \(T/H\). 

The Boltzmann factor can be traced in
\cref{eq:collider-coefficient,eq:collider-unitary-coefficient}.
Both coefficients share the prefactor
\(P(\alpha,\mu)\equiv c_+\mathcal H(\Delta_+)/\sinh(\pi\mu)\), which for
\(\mu\gg1\) behaves as
\begin{equation}
|P(\alpha,\mu)|\simeq\frac{\mu^{\alpha}}{2^{\alpha+1}}\,e^{-\pi\mu/2},
\label{eq:collider-prefactor-asymptotics}
\end{equation}
and therefore supplies only half of the Boltzmann exponent. In the unitary
theory the other half comes from the soft coefficient,
\(\mathcal I^{(0)}\simeq\sqrt{2\pi}\,e^{i\pi/4}e^{-\pi\mu_0/2}\). This is
the remainder of a cancellation between the retarded and vacuum-Keldysh
moments, each of which grows as \(e^{\pi\mu_0/2}\). The cancellation is
enforced by the Bunch--Davies state. Its mode functions are analytic in the
lower half of the complex time plane, which allows the rotation
\(y\to\mp it\) onto decaying integrands. Physically,
\(e^{-\pi\mu_0}\simeq e^{-m_\sigma/2T_{\rm GH}}\), with
\(T_{\rm GH}=H/2\pi\), is the cost of producing the mediator from the vacuum
through the expansion.

\begin{figure}[t]
\centering
\includegraphics[width=\textwidth]{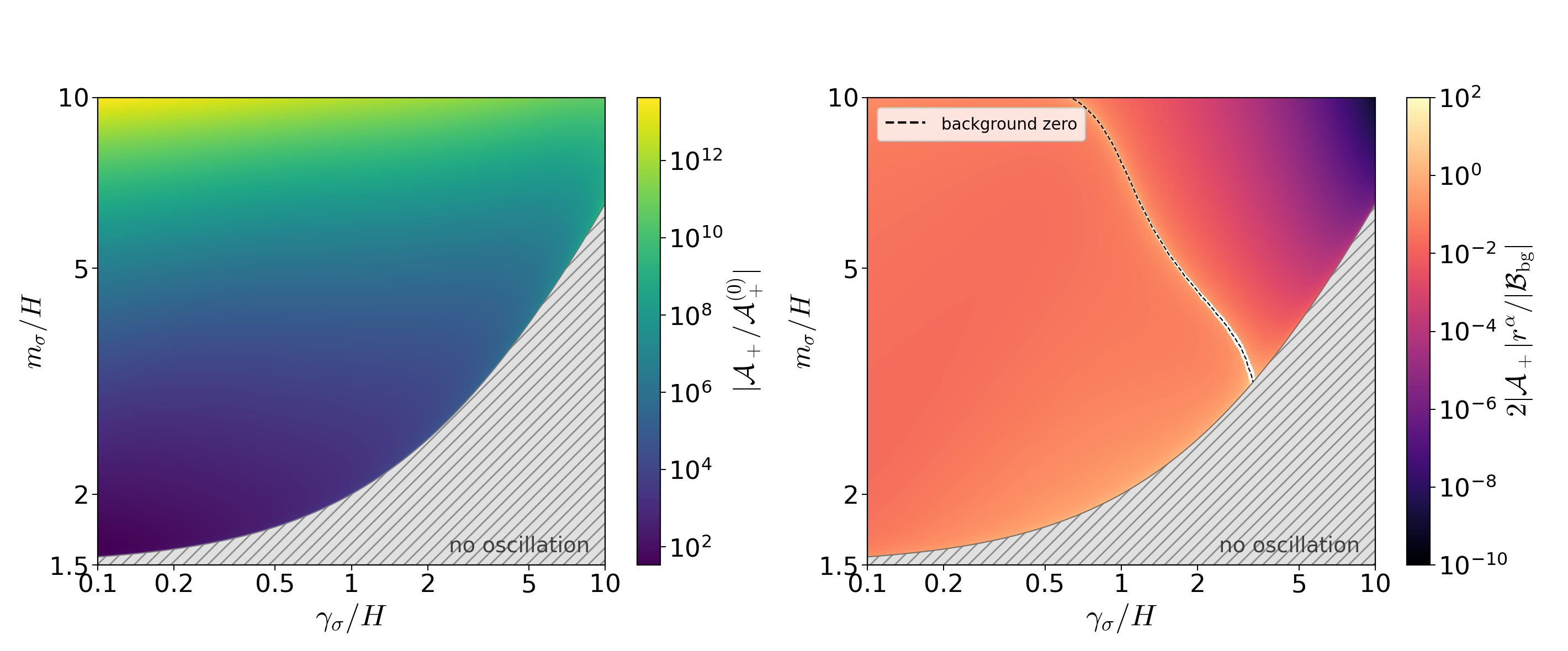}
\caption{Warm collider coefficient \(\mathcal A_+\) as a function
of mediator dissipation and mass, with \(N_\sigma=\gamma_\sigma T\).
Both axes and colour scales are logarithmic. The hatched region has
\(m_\sigma<(3/2+\gamma_\sigma/2H)H\), where the signal is non-oscillatory.
\textit{Left}: \(|\mathcal A_+/\mathcal A_+^{(0)}|\) at \(T=100H\), with the same
unitary reference as in \cref{fig:collider-signal}.
\textit{Right}: the signal-to-background ratio
\cref{eq:collider-signal-background-ratio} at \(r=0.05\), also at
\(T=100H\). The background includes the finite-\(r\) hard-mediator
permutations and the soft analytic terms through \(r^3\),
\cref{eq:collider-soft-background-expanded}. 
The black dashed line marks a zero of the signed background; white gaps
mark insufficient numerical resolution near that zero or unavailable interpolation data.}
\label{fig:collider-signal-background}
\end{figure}

In the open EFT, the mediator Keldysh Green function is given by the bath-sourced convolution \cref{eq:collider-keldysh-convolution}. Its weight is fixed by \(N_\sigma\), and the sum of the two channels need not reproduce the Bunch--Davies cancellation. For finite \(\gamma_\sigma>0\), the retarded moment has the large-mass behaviour
\begin{equation}
|\mathcal I_R|\simeq\frac{\Gamma(\gamma_\sigma/2H)}{2^{3-\alpha}\sqrt\pi}\,
\mu^{3-2\alpha}e^{\pi\mu/2},
\qquad \text{s.t.}\qquad
|P(\alpha,\mu)\,.\,\mathcal I_R|\simeq\frac{\Gamma(\gamma_\sigma/2H)}{16\sqrt\pi}\,
\mu^{3-\alpha},
\label{eq:collider-retarded-asymptotics}
\end{equation}
The noise moment \(\mathcal I_K\) likewise compensates the exponential suppression of the common prefactor, up to powers of \(\mu\). Both channel amplitudes thus have power-law rather than Boltzmann-suppressed large-mass behaviour, and \(|\mathcal A_+/\mathcal A_+^{(0)}|\sim e^{\pi\mu_0}\) up to powers of \(\mu\). Physically, a mediator in contact with a bath at \(T\gg m_\sigma\) pays only \(e^{-m_\sigma/T}\simeq1\).\footnote{A related removal of the vacuum Boltzmann suppression occurs in warm quasi-single-field inflation~\cite{Tong:2018tqf}, where a changing thermal mass as modes leave the thermal regime generates an excited non-Bunch--Davies state, followed by unitary evolution. Here instead we retain continuous dissipation and bath-sourced noise in the mediator propagators.}$^{,}$\footnote{Chemical-potential mechanisms draw energy from the
rolling inflaton rather than a thermal bath~\cite{Chen:2018xck, Wang:2019LargeSignals, Sou:2021juh, Bodas:2021ScalarChemicalPotential, Tong:2022cdz}.
Our illustrative amplitudes can be comparable, but the additional
\(r^{\gamma_\sigma/(2H)}\) suppression and smooth exchange background
prevent a direct claim of improved observability without a full-shape
comparison at consistent couplings.} The signal is then exponentially enhanced compared to the vacuum case, as shown in the left panel of Fig.~\ref{fig:collider-signal-background}.

\paragraph{Background}
We compare the signal envelope with the smooth contribution of the same mediator-exchange diagram. This background includes the analytic part of the soft-mediator permutation, the two hard-mediator permutations, and the \(\sigma_a\) cubic vertices. We sum their signed contributions before taking the absolute value and define
\begin{equation}
\mathcal B_{\rm bg}(r)
\equiv\frac{B'_{\pi,\rm bg}(k_S,k_S,k_L)}
{P_\pi(k_S)P_\pi(k_L)},\qquad
\mathcal R_{\rm signal/bg}(r)
\equiv\frac{2|\mathcal A_+|r^\alpha}{|\mathcal B_{\rm bg}(r)|}.
\label{eq:collider-signal-background-ratio}
\end{equation}
For the soft-mediator permutation we retain the analytic background
through cubic order in \(r\):
\begin{equation}
\frac{B'_{\pi,\mathrm{soft,analytic}}}{P_\pi(k_S)P_\pi(k_L)}
=\frac{\lambda\rho}{H}\left[
\frac{3r^2}{(2-\alpha)^2+\mu^2}
-\frac{3r^3}{m_\sigma^2/H^2}
+\mathcal{O}(r^4)\right].
\label{eq:collider-soft-background-expanded}
\end{equation}
The \(r^2\) term comes from the retarded channel and the
\(r^3\) term from the \(\sigma_a\) vertices. The hard-mediator permutations are evaluated numerically at finite \(r\). For the white-noise, with the infinite-past and Abel prescription used here, the total background has the nonzero strict squeezed limit
\begin{equation}
\lim_{r\to0}\mathcal B_{\rm bg}(r)
=-\frac{4\lambda\rho}{\gamma_\sigma},
\qquad \gamma_\sigma>0 .
\label{eq:collider-background-constant}
\end{equation}
Consequently, this signal-to-background ratio tends to zero as \(r^\alpha\) when \(r\to0\). At finite \(r\), cancellations among the smooth contributions can produce peaks in the signal-to-background ratio.\footnote{The frequency dependence of the thermal kernel, quantum zero-point noise of the bath, and surviving vacuum initial-state contributions may modify both the signal and its smooth background. Their size is not computed here. A quantitative treatment requires a specified bath spectrum and initial state, together with consistent matching and renormalisation of the allowed bulk and initial-boundary terms.}

\paragraph{Numerical results}
We evaluate \(\mathcal I_R\) from
\cref{eq:collider-soft-integrals} and \(\mathcal I_K\) from the residue series of \cref{app:noise-channel-mellin-barnes}. \Cref{fig:collider-signal} shows the signal at \(T=100H\) for representative masses and dissipation rates. The left panel of \cref{fig:collider-signal-background} compares the coefficient with its unitary counterpart; the right panel shows the exchange-only signal-to-background ratio at \(r=0.05\), defined above.

The warm coefficient exceeds its cold-vacuum counterpart by many orders of magnitude in the displayed scan. Its enhancement relative to the cold result grows with mass primarily because \(\mathcal A_+^{(0)}\) is exponentially suppressed by mass, whereas the warm coefficient has power-law mass dependence. As the left panel of \cref{fig:collider-signal-background} shows, the ratio \(|\mathcal A_+/\mathcal A_+^{(0)}|\) therefore grows roughly as \(e^{\pi m_\sigma/H}\), from \(\sim10^{2}\)--\(10^{3}\) at \(m_\sigma\approx2H\) to \(\sim5\times10^{10}\)-- \(4\times10^{13}\) at \(m_\sigma=10H\).

At \(T=100H\), the bath-sourced Keldysh channel dominates over much of the scanned parameter range, although the retarded channel remains larger in part of the weak-dissipation region. The thermal enhancement motivates a dedicated primordial non-Gaussianity analysis, but a large ratio to the cold signal is not itself an observational amplitude or signal-to-noise ratio. Existing Planck collider searches~\cite{Sohn:2024Collider} provide a starting point; our case requires templates with a dissipation-dependent envelope, jointly fitted with the smooth backgrounds \cite{Salcedo:2026sdn, Salcedo:2026xxx}. Quantitative constraints at mildly squeezed configurations require the full bispectrum rather than an extrapolation of the squeezed expression. We leave these for future work.


\section{Conclusion}
\label{sec:conclusion}

In this work, we asked what additional predictions follow when the
environment of the Open EFT of Inflation \cite{Salcedo:2024smn} is in local thermal equilibrium.
Using dynamical KMS symmetry, we derived fluctuation--dissipation relations
and their nonlinear extensions, and investigated their implications for
primordial non-Gaussianities. In flat-space, certain
bath-induced interactions cancel in equal-time tree-level correlators;
during inflation, freeze-out prevents these cancellations from being
complete. We computed the bispectra generated by temporal and spatial
bath-induced interactions, finding different dependences on dissipation
and a relative enhancement towards folded configurations. At leading
order in the white-noise approximation, their normalized amplitudes are
temperature independent at fixed dimensionless couplings.

Our main phenomenological result is the cosmological collider signal of
a massive mediator subject to continuous dissipation and noise. Its oscillatory squeezed-limit contribution has the momentum
dependence
\begin{equation}\label{eq:conclusion-collider-scaling}
\begin{aligned}
\frac{B_{\pi}'(k_S,k_S,k_L)}
     {P_\pi(k_S)P_\pi(k_L)}
&\propto
\left( \frac{k_L}{k_S}\right)^{\frac32+\frac{\gamma_\sigma}{2H}}
\cos\!\left[\mu\log \left( \frac{k_L}{k_S}\right)+\varphi\right],
\quad
\mu^2
=\frac{m_\sigma^2}{H^2}
-\left(\frac32+\frac{\gamma_\sigma}{2H}\right)^2\,.
\end{aligned}
\end{equation}
Thermal noise can substantially enhance its coefficient relative to the
cold-vacuum benchmark, while dissipation suppresses the mediator memory
between soft- and hard-mode horizon crossing. Increasing dissipation
therefore steepens the squeezed envelope and lowers the oscillation
frequency, eventually replacing oscillations with non-oscillatory power laws.

A principal assumption of our reduced description is the neglect of
temperature and velocity fluctuations of the bath. Local thermal
equilibrium and a small radiation energy fraction do not, by themselves,
justify removing these collective modes. Moreover, the full covariant
thermal symmetry also transforms the metric and bath variables omitted
on a fixed background; controlling subleading thermal corrections thus
requires a more complete treatment. Such a treatment should also clarify
the Goldstone normalization and the relation between background
dissipation and perturbative damping, since radiation contributes to
$-2M_{\rm Pl}^2\dot H$. The thermal relations used here require high
temperature, rapid environmental equilibration and a local response at
the frequencies of interest; establishing these conditions is part of
matching to a microscopic model. Finally, local thermal equilibrium of the bath does not imply
thermalization of the inflaton fluctuations. In our collider
calculation, we use vacuum inflaton propagators and treat the
mixing with the noisy mediator perturbatively. Including the
mediator-induced corrections to the inflaton propagators
would determine the extends to which the background expansion prevents thermalization of the inflaton sector.

A natural next step is a dynamical clock--fluid completion, building on
hydrodynamic effective actions~\cite{Crossley:2015evo,Glorioso:2017dissipativeII} for dynamical gravity \cite{Salcedo:2025ezu, Christodoulidis:2025vxz}
and the substantial progress of Ref.~\cite{Nishii:2026mlo}. Matching our
nonlinear EFT to this framework would establish when environmental modes
can be eliminated and how their fluctuations modify the predictions.
Explicit microscopic matching and an extension beyond weak mixing would determine how the inflaton dissipation and noise can grow large and affect the collider signal and its normalization.

Further directions include radiative corrections and the EFT
cutoff~\cite{Baumann:2011su}, and the extension of causality, analyticity
and positivity constraints to dissipative correlators, drawing on
Refs.~\cite{Green:2023ids,Lee:2025kgs}. A covariant completion would also
allow thermal tensor production and mixed correlators to be studied
consistently~\cite{Salcedo:2025ezu,Nishii:2026mlo}.
Most directly, computing the full collider bispectrum would provide
templates incorporating the dissipation-dependent envelope and its
interplay with smooth backgrounds. The priority is then a joint
power-spectrum and bispectrum analysis of CMB data, extending our previous
searches for dissipative primordial
non-Gaussianities to signatures of thermal environments~\cite{Salcedo:2026sdn,Salcedo:2026xxx}. 

\paragraph{Note added.}
While this manuscript was being completed, Nishii, Noumi and
Sano~\cite{Nishii:2026mlo} developed a gravitational Schwinger--Keldysh
description of warm inflation with a dynamical reactive fluid, studying
its background and linear perturbations. Our work emphasizes the
complementary computation of primordial non-Gaussianities, such as the thermal
relations among cubic interactions and massive-particle exchange with
continuous dissipation and noise. Matching these two complementary approaches would be an interesting future direction.

\paragraph{Acknowledgements.}

We would like to thank Santiago Agui-Salcedo, Simon Caron-Huot, Perseas Christodoulidis, Lennard Dufner, Mar Bastero Gil, Sumer Jaitly, Kanji Nishii, Toshifumi Noumi, Enrico Pajer, Riccardo Penco, Guilherme Pimentel, Zhehan Qin, Fumiya Sano, Rajat Sharma, Xi Tong and Yi Wang for helpful discussions. We used Claude and ChatGPT to assist with proofreading and to improve the clarity, concision and structure of the text. The authors reviewed and verified all scientific content, factual claims and references, and take full responsibility for the research and the final manuscript. This work has been supported by STFC consolidated grants ST/P000673/1 and ST/X001113/1. This work was supported by the HERMES project, funded by the France 2030 programme through the IdEx Université Paris Cité (ANR-18-IDEX-0001).

\appendix

\section{Top-down open EFT of warm inflation}
\label{app:top-down-warm-inflation}

This appendix asks how the coupling to a thermal bath determines the leading terms in the Open EFT of Inflation. We first study a direct coupling,
showing how the influence functional supplies the background tadpole as well as the dissipation and noise of the fluctuations. We then turn to a two-stage coupling through a mediator. Comparing the strong and weak realizations of the shift symmetry explains why a thermal bath can induce different leading operators in the two cases.


\subsection{Direct coupling to the thermal bath}
\label{subsec:direct-bath-coupling}

We first classify the direct couplings of the inflaton clock to the bath. We then use the field-value coupling to derive the dissipative background force and the Langevin equation for the fluctuations.

\subparagraph{Two different couplings between the bath and the clock.}
At the level of the UV action, a scalar bath operator $\chi$ can couple to the clock
field $\phi$ in two inequivalent scalar channels,\footnote{We write $\sigma^A$ for the coordinates on the auxiliary fluid spacetime
and $h_{s,AB}$ for the metric induced there by the branch-$s$ embedding,
with $h_s\equiv\det(h_{s,AB})$ and $s=\pm$ \cite{Crossley:2015evo, Esposito:2026diu}.}
\begin{equation}
S_{\rm int}=\sum_{s=\pm}s\int \dd^4\sigma\sqrt{-h_s}\,
\Big[-g(\phi_s)\,{\cal O}_1[\chi_s]
+f(X_s)\,{\cal O}_2[\chi_s]\Big],
\qquad
X\equiv-h^{\mu\nu}\partial_\mu\phi\,\partial_\nu\phi :
\label{eq:microscopic-bath-couplings}
\end{equation}
the \emph{field-value} channel \(g(\phi)\), which is sensitive to the clock itself, and the kinetic channel \(f(X)\), which couples only to the Lorentz invariant gradient of the clock and is exactly shift symmetric, \(\phi\to\phi+c\).  
Both channels are Lorentz scalars, with one consequence worth stating explicitly: if the UV theory is Lorentz invariant, the influence functional inherits that invariance in \textit{spurionic} form.  Tracing out the bath leaves kernels that depend on the state only through its local rest frame, i.e.\ through the thermal vector \(\beta_B^\mu=u_B^\mu/T\); every derivative structure they
generate is either a full Lorentz contraction (from the couplings) or a frame contraction with \(u_B^\mu\) (from the state), so the effective action
is Lorentz covariant once \(u_B^\mu\) is transformed as a vector.  The main text subsequently chooses its comoving frame. Note that once the vector is fixed, the effective vertices seem to break Lorentz. 

The further replacement
\(u_B^\mu=u_\phi^\mu\) defines the clock-aligned specialization. This is also the top-down
counterpart of the two-parameter unitary sector of the main text, and it parallels the two couplings (potential versus kinetic) of the heavy-field reduction of Ref.~\cite{Achucarro:2012sm}.

\subparagraph{Goldstone substitution and building blocks.}
Introducing the Goldstone by the clock substitution \(\phi_s=t+\pi_s\),
with \(\pi_s\) in the original clock normalization, and passing to the
\(r/a\) basis, the two channels expand
into a small set of elementary blocks.  The field-value channel produces
\begin{equation}
g(\phi_s)=g(t)+g'(t)\,\pi_s+\tfrac12 g''(t)\,\pi_s^2+\cdots
\;\;\Longrightarrow\;\;
\text{field-value blocks:}\quad \pi_a,\;\;\pi_a\pi_r,\;\;\pi_a^2,\;\dots
\label{eq:field-value-goldstone-expansion}
\end{equation}
weighted by derivatives of \(g\) at the background clock reading, while the
derivative channel, with \(P_\mu\equiv\partial_\mu\phi_r\) and
\(X_r\equiv-P^\mu P_\mu\) at the retained order, produces the
Lorentz blocks
\begin{align}
\label{eq:clock-kinetic-average}X_r-1&= -(P^\mu P_\mu+1)
=2\dot\pi_r+\dot\pi_r^2-\frac{(\partial_i\pi_r)^2}{a^2}+\dots,
\\
X_a&=-2\,P^\mu\partial_\mu\pi_a
=2(1+\dot\pi_r)\dot\pi_a-\frac{2}{a^2}\partial_i\pi_r\partial_i\pi_a ,
\label{eq:clock-kinetic-difference}
\end{align}
weighted by derivatives of \(f\) at \(X=1\), together with the quadratic
noise-type blocks \(\pi_a^2\), \((P^\mu\partial_\mu\pi_a)^2\),
\((\partial\pi_a)^2\) from the second cumulant.  These are the four
elementary structures \(\{\pi_a,\;P^\mu\partial_\mu\pi_a,\;
P^\mu P_\mu+1,\;(\partial\pi_a)^2\}\) out of which the projected kernels
of the main text are built.  The physical distinction is sharp:
\begin{itemize}
\item the \emph{field-value} channel breaks the clock shift symmetry through
\(g'(\phi_0)\); it is the channel of the background friction and of the
temporal dissipative sector 
--- the kernels \(\tilde K_0\) and \(\tilde K_{\mathrm T}^+\) appearing in Eqs.~\eqref{eq:clock-even-kernel-action} and \eqref{eq:two-cubic-dkms-combinations} respectively
(which give contributions to \(\gamma\) and
\(g_{\mathrm T}\) after canonical normalization)
descend from it, with the \(\phi\)-dependence of \(g\) generating the tower of operators related to the
nonlinear force;
\item the \emph{derivative} channel is shift symmetric; on a uniform
background (\(X_0=1\), \(\dot X_0=0\)) it exerts no leading friction, and it
renormalizes the kinetic sector (the \(\tilde K_1\)-type blocks in Eq.~\eqref{eq:clock-odd-kernel-action}) while its
gradient content \(-2a^{-2}\partial_i\pi_r\partial_i\pi_a\) is the natural
origin of one spatial coupling \(g_\nabla\).  Additional bath-frame
contractions are organized by \(u_B^\mu\) and by the relative velocity
\(w^\mu\), not by identifying \(P^\mu\) with the bath velocity.
\end{itemize}

\subparagraph{Setup for the background expansion.}
For the rest of this subsection, we take the linear field-value coupling
\(g(\phi)=\kappa\phi\) and set aside the derivative channel. The quadratic
influence functional fixes the physical role of every
term generated by a rolling background: integrating the bath out around the
background, in the spirit of the tree-level reduction of
Ref.~\cite{Achucarro:2012sm}, gives order by order in the fluctuations
(i) the background dissipative force (the tadpole),
(ii) the dissipative kernel of the fluctuations, and (iii) the noise kernel ---
the three entries of a Langevin equation.

\subparagraph{Kernels and conventions.}
Integrating out the bath to second order in \(\kappa\) gives a real
retarded bath correlator \(G^R_{\cal O}\) and a real symmetric noise kernel \(N_\phi\). As in \cref{subsec:quasi-single-field-eft}, \(N_\phi\) multiplies the imaginary quadratic term in the action, and the stochastic force has covariance \(2N_\phi\).
In the common-metric limit \(h_+=h_-=h\), the influence action is
\begin{equation}
\begin{aligned}
S_{\IF}^{(2)}={}&
\kappa^2\!\int\! \dd^4\sigma\,\dd^4\sigma'
\sqrt{-h(\sigma)}\,\phi_a(\sigma)G^R_{\cal O}(\sigma,\sigma')
\sqrt{-h(\sigma')}\,\phi_r(\sigma')
\\
&+i\!\int\! \dd^4\sigma\,\dd^4\sigma'
\sqrt{-h(\sigma)}\,\phi_a(\sigma)N_\phi(\sigma,\sigma')
\sqrt{-h(\sigma')}\,\phi_a(\sigma') \,,
\end{aligned}
\label{eq:direct-quadratic-influence-action}
\end{equation}
with
\begin{equation}
G^R_{\cal O}(\sigma,\sigma')=i\,\theta(t-t')\big\langle[{\cal O}(\sigma),
{\cal O}(\sigma')]\big\rangle_B,
\qquad
N_\phi(\sigma,\sigma')=\tfrac{\kappa^2}{4}\big\langle\{{\cal O}(\sigma),
{\cal O}(\sigma')\}\big\rangle_B,
\label{eq:bath-response-and-noise}
\end{equation}
both real.  For the stationary bath, in frequency space and in terms of the
spectral function \(\rho_{\cal O}=G^>_{\cal O}-G^<_{\cal O}\), the
bath KMS relation \(G^>_{\cal O}(\omega)=e^{\beta\omega}G^<_{\cal O}(\omega)\)
gives
\begin{equation}
{\rm Im}\,G^R_{\cal O}(\omega)=\tfrac12\rho_{\cal O}(\omega),
\qquad
N_\phi(\omega)=\tfrac{\kappa^2}{4}\coth\Big(\frac{\beta\omega}{2}\Big)\rho_{\cal O}(\omega),
\qquad
\omega\,\rho_{\cal O}(\omega)\ge0 ,
\label{eq:bath-spectral-fdt}
\end{equation}
where the last inequality expresses bath passivity.

\subparagraph{(i) The tadpole is the background dissipative force.}
Expand around the rolling clock, \(\phi_r=\phi_0(t)+\delta\phi_r\),
\(\phi_a=\delta\phi_a\).  Because \eqref{eq:direct-quadratic-influence-action} is bilinear the split is
exact, and the linear-in-\(\delta\phi_a\) piece is
\begin{equation}
S_{\IF}^{(1)}
=\int \dd t\,\dd^3x\,a^3\,\delta\phi_a(t)\,f[\phi_0](t),
\qquad
f[\phi_0](t)=\kappa^2\!\int\! \dd t'\,a^3(t')\,G^R_{\cal O}(t,t')\,\phi_0(t') .
\label{eq:background-influence-tadpole}
\end{equation}
For a slowly rolling background the retarded response is adiabatic and can be
expanded in time derivatives of the source (the same tree-level reduction as
integrating out a heavy field \cite{Achucarro:2012sm}); using
\(G^R_{\cal O}(\omega)=G^R_{\cal O}(0)+\omega\,\partial_\omega G^R_{\cal O}(0)+\cdots\), the even (real)
part renormalizes the potential and the odd (imaginary) part gives the force
\begin{equation}
f[\phi_0]
=\kappa^2G^R_{\cal O}(0)\,\phi_0
-\Upsilon\,\dot\phi_0+\cdots,
\qquad
\;\Upsilon
=\kappa^2\lim_{\omega\to0}\frac{\rho_{\cal O}(\omega)}{2\omega}
=\kappa^2\,\partial_\omega{\rm Im}\,G^R_{\cal O}(0)\;\ge0\;\,.
\label{eq:bath-kubo-friction}
\end{equation}
Equation~\eqref{eq:bath-kubo-friction} gives the Kubo formula for the friction
coefficient $\Upsilon$ in terms of the low-frequency slope of the
bath spectral function. The static response can be checked for a single
unit-mass bath oscillator of frequency $\omega_k$, for which
$G^R_{\cal O}(0)=1/\omega_k^2$. The resulting contribution to the effective
potential is $-\kappa^2\phi_0^2/(2\omega_k^2)$, the same quadratic shift
that is cancelled by the counterterm in the Caldeira--Leggett
model~\cite{CaldeiraLeggett1983}. The background equation of motion,
from \(\delta(S_{\rm sys}+S_{\IF})/\delta\phi_a=0\) at zeroth order in
fluctuations, is therefore
\begin{equation}
\ddot\phi_0+3H\dot\phi_0+V_{\rm eff}'(\phi_0)+\Upsilon\,\dot\phi_0=0 .
\label{eq:inflaton-background-friction}
\end{equation}
The tadpole is thus a physical, generically nonvanishing one-point term: a
clock in uniform motion through a thermal bath is not force-free.  Its
cancellation is supplied by the system's own background dynamics --- the
potential tilt and the expansion --- i.e.\ the tadpole condition \emph{is} the
background equation of motion.  It is not a constraint to be solved by tuning
fluctuation couplings.  For a nonlinear coupling \(g(\phi){\cal O}\) the same
steps give the field-dependent friction
\(\Upsilon(\phi_0;T)=g'(\phi_0)^2\lim_{\omega\to0}\rho_{\cal O}/2\omega
+\cdots\), and the tower of higher tadpole descendants assembles the nonlinear
dissipative force \(\Upsilon(\phi_0,\dot\phi_0;T)\,\dot\phi_0\): the
tadpole tower is the derivative expansion of the background force.

\subparagraph{(ii)+(iii) The quadratic variation is the Langevin equation.}
At quadratic order in the fluctuations, \eqref{eq:direct-quadratic-influence-action} contributes the
retarded \(ar\) kernel and the noise \(aa\) kernel.  A Hubbard--Stratonovich
transformation of the noise term,
\begin{equation}
\exp\Big[-\!\int\!\!\int\delta\phi_a N_\phi\delta\phi_a\Big]
=\int{\cal D}\xi\,
\exp\Big[-\frac14\!\int\!\!\int\xi N_\phi^{-1}\xi
+i\!\int\xi\,\delta\phi_a\Big],
\label{eq:bath-hubbard-stratonovich}
\end{equation}
renders the action linear in \(\delta\phi_a\); its variation enforces, for
every noise realization,
\begin{equation}
\delta\ddot\phi+3H\,\delta\dot\phi+V_{\rm eff}''\,\delta\phi
-\kappa^2\!\int\!G^R_{\cal O}\,\delta\phi=\xi,
\qquad
\langle\xi(t)\xi(t')\rangle=2N_\phi(t,t') .
\label{eq:nonlocal-langevin-equation}
\end{equation}
In the local (Markovian) limit the retarded kernel reduces to the same Kubo
coefficient, \(-\kappa^2\!\int G^R_{\cal O}\,\delta\phi\to+\Upsilon\,\delta\dot\phi\)
(plus mass renormalization), and the noise whitens,
\begin{equation}
\delta\ddot\phi+(3H+\Upsilon)\,\delta\dot\phi+V_{\rm eff}''\,\delta\phi=\xi,
\qquad
\langle\xi\xi\rangle(\omega)=2N_\phi(\omega)
=\frac{\kappa^2}{2}\coth\Big(\frac{\beta\omega}{2}\Big)\rho_{\cal O}(\omega)
\;\xrightarrow{\;\beta\omega\ll1\;}\;2\Upsilon T ,
\label{eq:markovian-langevin-equation}
\end{equation}
the Einstein relation, following from the bath KMS \eqref{eq:bath-spectral-fdt} alone.  The
correspondence is term by term:
\begin{center}
\renewcommand{\arraystretch}{1.4}
\begin{tabular}{ll}
\hline
influence-functional term & Langevin-equation entry \\
\hline
linear (\(\delta\phi_a\), background \(r\)-legs) &
background dissipative force \(-\Upsilon\dot\phi_0\) in \eqref{eq:inflaton-background-friction} \\
quadratic \(ar\) (retarded kernel \(G^R_{\cal O}\)) &
memory friction \(+\Upsilon\,\delta\dot\phi\) in \eqref{eq:markovian-langevin-equation} \\
quadratic \(aa\) (noise kernel \(N_\phi\)) &
fluctuation \(\xi\), \(\langle\xi\xi\rangle=2\Upsilon T\) \\
\hline
\end{tabular}
\end{center}

\subparagraph{Consequence for the Goldstone construction.}
Two lessons carry over to \cref{sec:warm-inflation-eft}. First,
in the original clock normalization \(\phi_r=t+\pi_r\), the one-point
influence term is \(-\Upsilon\dot\phi_0^2\pi_a\) in the action density. First, the term linear in $\pi_a$ contributes to the background clock
equation. The corresponding energy transfer from the inflaton to the
bath sources the radiation density,
$\dot\rho_R+4H\rho_R=\Upsilon\dot\phi_0^2$, as in
\eqref{eq:warm-background}. Second, the fluctuation FDT is a property of the bath pair \((G^R_{\cal O},N_\phi)\) at the
coincident background, inherited from \eqref{eq:bath-spectral-fdt}; it is untouched by the
background matching. In the canonical Goldstone normalization, a consistent
local truncation must therefore keep the
fluctuation pair \(-\gamma\,\pi_a\dot\pi_r+i(\gamma/\beta)\pi_a^2\)
intact, as in \eqref{eq:goldstone-leading-fdt}, and assign the tadpole to the background
balance. This quadratic pair determines the linear propagators. In the
stationary limit, these propagators enter the cancellation theorem of
\cref{subsec:thermal-correlator-constraints} and \cref{subsec:flat-tree-cancellation}.

\subsection{Two-stage coupling through a mediator}
\label{subsec:mediator-induced-kernels}

We now apply the two-channel classification to the quasi-single-field
setup of \cref{fig:qsf-setup}. The gauge plasma couples directly to
\(\sigma\), so tracing it out at fixed \(\pi\) and \(\sigma\) gives an
influence functional for \(\sigma\) but not for \(\pi\), as in
\cref{subsec:quasi-single-field-eft}. The inflaton-only influence functional is obtained by
integrating out \(\sigma\) in a second step.

\subparagraph{{Channels.}}
The operator
$\Lambda^{-1}\sigma\,\partial_\mu\phi\partial^\mu\phi
=-\Lambda^{-1}\sigma X$, which generates
\cref{eq:two-field-interactions}, couples the inflaton to $\sigma$
through the derivative channel of \cref{eq:microscopic-bath-couplings}, with
$f(X)=-X/\Lambda$ and $\sigma$ in the role of ${\cal O}_2$.
The inflaton shift symmetry also allows a direct coupling to the gauge
bath through the value channel, with $g(\phi)=\phi/f_\phi$ and
${\cal O}_1=(\alpha/16\pi)\,G\widetilde G$, as in
\cref{eq:axion-gauge}. By the Kubo formula \eqref{eq:bath-kubo-friction}, this
coupling would generate sphaleron friction
$\Upsilon=\Gamma_{\rm sph}/(2f_\phi^2T)=(f/f_\phi)^2\gamma_\sigma$.
With the direct coupling alone, integrating out the gauge bath gives
the single-field description of minimal warm inflation
\cite{Berghaus:2019whh}, discussed in
\cref{subsec:single-field-goldstone-eft}.
In the two-field EFT of \cref{subsec:quasi-single-field-eft}, we retain $\sigma$ as a
propagating degree of freedom and take $f_\phi\gg f$. This hierarchy
suppresses the direct inflaton friction, $\Upsilon\ll\gamma_\sigma$.
At leading order, the gauge bath damps $\sigma$, which communicates
the bath's effects to the inflaton through the derivative coupling
above. Gravitational couplings between $\pi$ and the bath are negligible
in the decoupling limit of \cref{subsec:de-sitter-thermal-equilibrium}.

\subparagraph{{Strong and weak shift symmetry.}}
{With only the \textit{derivative channel}, the clock shift \(\phi\to\phi+c\) acts on
neither \(\sigma\) nor the plasma. The influence functional obtained by tracing
them out is therefore invariant under independent shifts of \(\pi_+\) and
\(\pi_-\), and \(\pi_a\) can enter only through derivatives. The leading pair
\(-\gamma\,\pi_a\dot\pi_r+i(\gamma/\beta)\pi_a^2\) of \cref{eq:goldstone-leading-fdt} is then
forbidden. The quadratic dynamics of $\pi$ is therefore conservative at zeroth
order in the $\pi$--$\sigma$ mixing, with bath-induced dissipation and
noise entering through $\sigma$ at order $\rho^2$. We say that the system has a \textit{strong symmetry} \cite{Lessa:2024gcw, Firat:2025upx}. On the contrary, a \textit{value-channel} coupling realizes the shift only on the diagonal. In
minimal warm inflation, for instance, the shift changes the action by
\(c\int{\cal O}_1/f_\phi\), a total derivative. This change cancels between the
two branches when they are shifted together, but not when they are shifted
independently, because sphaleron transitions change the Chern--Simons number of
the plasma. Under this \textit{weak symmetry}, $\pi_a$ is invariant under the diagonal
shift, so the quadratic Goldstone action can contain direct Ohmic
friction and noise, whose coefficients are related by the
fluctuation--dissipation relation when the bath is in local thermal
equilibrium.}

\subparagraph{{Induced kernels.}}
{Integrating out \(\sigma\) at tree level with the mixing in
\cref{eq:two-field-ra-interactions} gives, exactly at \(\mathcal{O}(\rho^2)\),
\begin{equation}
\Delta S_\pi^{(2)}=\rho^2\!\int_x\!\int_{x'}\dot\pi_a(x)\Big[
G^R_\sigma(x,x')\,\dot\pi_r(x')+\tfrac12\,G^K_\sigma(x,x')\,\dot\pi_a(x')\Big],
\qquad \int_x\equiv\int d^4x\,a^3 .
\label{eq:induced-pi-exact}
\end{equation}
In the quasi-single-field regime, \(m_\sigma=\mathcal{O}(H)\), \(\sigma\) is retained and
\cref{eq:induced-pi-exact} is not part of the EFT; it only shows that the
bath reaches \(\pi\) through the \(\sigma\) propagators. When instead
\(m_\sigma\gg H\), \(\sigma\) can be integrated out, and its propagators can be
expanded in derivatives, \(G^R_\sigma=(\Box+m_\sigma^2+\gamma_\sigma\partial_t)^{-1}\)
with \(\Box\equiv a^{-3}\partial_ta^3\partial_t-a^{-2}\partial_i^2\), and
\(G^K_\sigma=2iN_\sigma G^R_\sigma G^A_\sigma\) by \cref{eq:white-noise-keldysh-convolution}. The leading terms are \cite{Colas:2025ind}
\begin{equation}
\Delta S_\pi^{(2)}=\int d^4x\,a^3\bigg[
\frac{\rho^2}{m_\sigma^2}\,\dot\pi_a\dot\pi_r
-\frac{\rho^2\gamma_\sigma}{m_\sigma^4}\,\dot\pi_a\ddot\pi_r
+\frac{i\rho^2N_\sigma}{m_\sigma^4}\,\dot\pi_a^2
-\frac{\rho^2}{m_\sigma^4}\,\dot\pi_a\Box\dot\pi_r+\cdots\bigg].
\label{eq:induced-pi-kernels}
\end{equation}
The first term reduces the sound speed, \(c_s^{-2}=1+\rho^2/m_\sigma^2\), as for any
heavy field mixed with the Goldstone~\cite{Chen:2009zp,Achucarro:2012sm}. The
second and third terms are bath-induced dissipation and noise for \(\pi\). Their
ratio is again \(T\), so they inherit DKMS from the \(\sigma\) sector. As required
by the strong shift symmetry, \(\pi_a\) appears only through \(\dot\pi_a\): compared
with the value-channel pair of \cref{eq:goldstone-leading-fdt}, these kernels are \( \mathcal{O}(\rho^2)\) and
carry two additional time derivatives, in line with the statement above that the
derivative channel exerts no leading friction. Around horizon crossing,
\(\omega\sim H\), they act as an effective dissipation
\(\gamma_\pi^{\rm eff}\sim\rho^2\gamma_\sigma H^2/m_\sigma^4\), and their contribution
to the power spectrum is parametrically of relative size
\(\rho^2\gamma_\sigma T/m_\sigma^4\). Whether integrating out a heavy mediator
produces the leading Goldstone kernels of
\cref{subsec:single-field-goldstone-eft} therefore depends on the
inflaton--mediator coupling: value-channel couplings, such as the
\(g^2\phi^2X^2\)-type couplings of the two-stage models \cref{eq:two-stage},
produce them, whereas derivative-channel couplings produce only
\cref{eq:induced-pi-kernels}.}

\subparagraph{{Consequence for the quasi-single-field EFT.}}
{The observables of \cref{subsec:warm-collider-signal} are computed at order
\(\rho^0\) in \(P_\pi\) and \(\lambda\rho\) in the bispectrum, where
\cref{eq:induced-pi-exact} does not contribute. Treating \(\pi\) as a closed
system with the free action \cref{eq:two-field-pi-quadratic} is therefore
exact at this order. For \(m_\sigma\gg H\), the omitted \(\mathcal{O}(\rho^2)\) corrections
remain small provided \(\rho^2\ll m_\sigma^2\) and
\(\rho^2\gamma_\sigma T\ll m_\sigma^4\). 
}


\section{Quadratic and cubic DKMS kernel construction}
\label{app:dkms-kernel-construction}

This appendix derives the relations between response and noise
coefficients in the quadratic and cubic Goldstone action from
dynamical KMS symmetry.

\subsection{Quadratic kernels and local derivative expansion}
\label{subsec:quadratic-dkms-kernels}

We work in the minisuperspace truncation of dynamical gravity described in \cref{subsec:de-sitter-thermal-equilibrium}, retaining the doubled scale factors \(a_\pm\). We choose a branch-coincident measure and construct the quadratic and cubic DKMS kernels before taking the decoupling limit to a fixed FLRW background. The resulting expressions are then expanded in thermal gradients to obtain the local representatives.

For a field at time \(t_i\), define
\begin{equation}
\begin{aligned}
\mathsf S_i&\equiv\sinh\!\left(\frac{i\beta}{2}\partial_{t_i}\right),
  &\qquad
  \mathsf C_i&\equiv\cosh\!\left(\frac{i\beta}{2}\partial_{t_i}\right),
\\
\mathsf S&\equiv\sinh\!\left(\frac{i\beta}{2}\partial_t\right),
  &\qquad
  \mathsf C&\equiv\cosh\!\left(\frac{i\beta}{2}\partial_t\right),
\\
\mathsf S_H&\equiv i\sin\frac{\beta H}{2},
  &\qquad
  \mathsf C_H&\equiv\cos\frac{\beta H}{2}.
\end{aligned}
\label{eq:thermal-translation-operators}
\end{equation}
After applying the full DKMS transformation in \cref{eq:dkms-branch-transformation}, all terms in the transformed action share the same time reflection. We change the integration variable \(t\mapsto-t\) and denote the remaining thermal-translation partners by tildes:
\begin{equation}
\begin{aligned}
\widetilde\phi_{i,a}&\equiv
\mathcal T_\beta\phi_{i,a}
=\mathsf C_i\phi_{i,a}+2\mathsf S_i\phi_{i,r},
\\
\widetilde\phi_{i,r}&\equiv
\mathcal T_\beta\phi_{i,r}
=\mathsf C_i\phi_{i,r}+\frac12\mathsf S_i\phi_{i,a},
\\
\widetilde a_r&\equiv
\mathcal T_\beta a_r
=\mathsf C a_r+\frac12\mathsf S a_a,
\end{aligned}
\label{eq:scalar-scale-factor-thermal-partners}
\end{equation}
The full DKMS operation \(\mathcal K=\Theta\mathcal T_\beta\) obeys
\(\mathcal K^2=1\). The KMS half-shift acts as \(\phi_1(t)\to\phi_1(t+i\beta/2)\), \(\phi_2(t)\to\phi_2(t-i\beta/2)\) for
\(\rho_B\propto e^{-\beta H_B}\), in the contour-slide orientation of
\cref{eq:dkms-branch-transformation}. This fixes the plus signs above. Under \(\partial_{t_i}\to-\partial_{t_i}\) on every leg,
\(\tilde K^-\) is odd, whereas \(\tilde K^+\) is even.
The two exact quadratic branch-coincident kernel functions are
\begin{equation}
\begin{aligned}
\mathcal V_-^{(2)}&\equiv
i\tilde K^-\big[
 a_r^{\,p}\,\phi_{1,a}\widetilde\phi_{2,a}
 -\widetilde a_r^{\,p}\,\widetilde\phi_{1,a}\phi_{2,a}
\big],
\\
\mathcal V_+^{(2)}&\equiv
i\tilde K^+\big[
 a_r^{\,p}\,\phi_{1,a}\widetilde\phi_{2,a}
 +\widetilde a_r^{\,p}\,\widetilde\phi_{1,a}\phi_{2,a}
\big].
\end{aligned}
\label{eq:quadratic-scalar-kernel-pairs}
\end{equation}
Each kernel function contains a bare advanced field, so the unitary constraint is manifest. On the fixed background, \(a_a=0\), \(a_r\to a\), and \(\widetilde a_r\to\mathsf C_Ha\). The power \(p\) accounts for the volume measure and spatial contractions: the measure contributes \(a^3\), while each contracted pair of spatial derivatives contributes \(a^{-2}\), giving \(p=3\) without spatial derivatives and \(p=1\) with one such pair. The projected kernel functions and their leading \(\beta H\) limit are
\begin{equation}
\begin{aligned}
\mathcal V_-^{(2)}
  ={}&
  i\tilde K^-a^p\big[
  \phi_{1,a}(\mathsf C_2\phi_{2,a})
  +2\phi_{1,a}(\mathsf S_2\phi_{2,r})
  -\mathsf C_H^p(\mathsf C_1\phi_{1,a})\phi_{2,a}
  -2\mathsf C_H^p(\mathsf S_1\phi_{1,r})\phi_{2,a}
  \big],
  \\
\mathcal V_+^{(2)}
  ={}&
  i\tilde K^+a^p\big[
  \phi_{1,a}(\mathsf C_2\phi_{2,a})
  +2\phi_{1,a}(\mathsf S_2\phi_{2,r})
  +\mathsf C_H^p(\mathsf C_1\phi_{1,a})\phi_{2,a}
  +2\mathsf C_H^p(\mathsf S_1\phi_{1,r})\phi_{2,a}
  \big].
\end{aligned}
\label{eq:quadratic-fixed-background-kernels}
\end{equation}
\begin{equation}
\begin{aligned}
\mathcal V_-^{(2)}
  ={}&
  i\tilde K^-a^p\big[
  \phi_{1,a}(\mathsf C_2\phi_{2,a})
  +2\phi_{1,a}(\mathsf S_2\phi_{2,r})
  -(\mathsf C_1\phi_{1,a})\phi_{2,a}
  -2(\mathsf S_1\phi_{1,r})\phi_{2,a}
  \big]
  +\mathcal{O}\!\left((\beta H)^2\right),
  \\
\mathcal V_+^{(2)}
  ={}&
  i\tilde K^+a^p\big[
  \phi_{1,a}(\mathsf C_2\phi_{2,a})
  +2\phi_{1,a}(\mathsf S_2\phi_{2,r})
  +(\mathsf C_1\phi_{1,a})\phi_{2,a}
  +2(\mathsf S_1\phi_{1,r})\phi_{2,a}
  \big]
  +\mathcal{O}\!\left((\beta H)^2\right).
\end{aligned}
\label{eq:quadratic-leading-expansion-kernels}
\end{equation}
Expanding the field operators in \cref{eq:quadratic-leading-expansion-kernels} to first order in \(\beta\partial_t\) gives
\begin{equation}
\begin{aligned}
\mathcal V_-^{(2)}
  ={}&
  -\beta\,\tilde K^-a^p
  \left[
  \phi_{1,a}(\partial_{t_2}\phi_{2,r})
  -(\partial_{t_1}\phi_{1,r})\phi_{2,a}
  \right]
  +\mathcal{O}\!\left((\beta H)^2,(\beta\partial_t)^2\right),
\\
\mathcal V_+^{(2)}
  ={}&
  i\tilde K^+a^p
  \left[
  2\phi_{1,a}\phi_{2,a}
  +i\beta\left(
  \phi_{1,a}\partial_{t_2}\phi_{2,r}
  +(\partial_{t_1}\phi_{1,r})\phi_{2,a}
  \right)
  \right]
  +\mathcal{O}\!\left((\beta H)^2,(\beta\partial_t)^2\right).
\end{aligned}
\label{eq:quadratic-local-thermal-expansion}
\end{equation}
The antisymmetric kernel function generates the conservative response, whereas the symmetric kernel function generates dissipation and its FDT noise. 
Exchanging the two field arguments allows us to represent the leading
antisymmetric term in \(\tilde K^-\) by \(\partial_{t_2}\). In the Taylor
expansion of \(\tilde K^+\), we keep both ways of distributing two time
derivatives: $\partial_{t_2}^2$ acts twice on the same field, while
$\partial_{t_1}\partial_{t_2}$ acts once on each field. Their
contributions to the local action are related by FLRW integration by
parts, as shown below. The Taylor expansions are
\begin{equation}
\tilde K^-
  =
  \frac12\left[\tilde K_1\partial_{t_2}+\cdots\right],
  \qquad
\tilde K^+
  =
  \frac{1}{2}
  \left(\tilde K_0-\tilde K_{2A}\partial_{t_2}^2-\tilde K_{2B}\partial_{t_1}\partial_{t_2}
  +\cdots\right).
\label{eq:quadratic-kernel-taylor-coefficients}
\end{equation}
Performing time IBP with the no-spatial FLRW measure,
\(\int dt\,a^3(\partial_t X+3HX)=0\), gives
\begin{equation}
S_{\rm IF,-}^{(2)}
  =
  \int dt\,d^3x\,a^3
  \left[
  \beta \tilde K_1\,\dot\phi_a\dot\phi_r
  +\frac{3}{2}\beta H\tilde K_1\,\phi_a\dot\phi_r
  +\mathcal{O}(\beta H,\beta\partial_t)
  \right].
\label{eq:quadratic-odd-kernel-ibp}
\end{equation}
The dissipative block is normalized so that its lowest local \(ar\) term is
\(-\beta\tilde K_0\phi_a\dot\phi_r\). At this local order the finite-\(H\)
descendant of the pure-leg \(\tilde K_{2A}\) term can be absorbed into the leading
\(\tilde K_0\) block, while the mixed \(\tilde K_{2B}\) term only shifts the
coefficient of \(\dot\phi_a\ddot\phi_r\).  Explicitly, denoting by
\(M_0\), \(M_{2A}\), and \(M_{2B}\) the FLRW-reduced representatives of the
three blocks of \cref{eq:quadratic-kernel-taylor-coefficients} at unit coefficient (constant,
\(-\partial_{t_2}^2\), and \(-\partial_{t_1}\partial_{t_2}\)), the
FLRW-measure IBP gives the exact relation
\begin{equation}
M_{2A}+M_{2B}=-\frac92H^2M_0,
\qquad
M_0=-\beta\,\phi_a\dot\phi_r+i\,\phi_a^2 ,
\label{eq:quadratic-even-kernel-ibp-blocks}
\end{equation}
modulo FLRW total derivatives \(\int dt\,a^3(\partial_tX+3HX)=0\).  Hence only
two combinations of the three Taylor coefficients appear at this derivative
order.  With
\(\overline{\tilde K}_0\equiv\tilde K_0-\frac92H^2\tilde K_{2A}\) and
\(\overline{\tilde K}_2\equiv\tilde K_{2A}-\tilde K_{2B}\), the FDT partner gives
\begin{equation}
S_{\rm IF,+}^{(2)}
  =
  \int dt\,d^3x\,a^3
  \left[
  -\beta\overline{\tilde K}_0\,\phi_a\dot\phi_r
  -\beta\overline{\tilde K}_2\,\dot\phi_a\ddot\phi_r
  +i\overline{\tilde K}_0\,\phi_a^2
  +i\overline{\tilde K}_2\,\dot\phi_a^2
  +\mathcal{O}(\beta H,\beta\partial_t)
  \right].
\label{eq:quadratic-even-kernel-ibp}
\end{equation}
In \cref{eq:quadratic-even-kernel-ibp}, \(\overline{\tilde K}_0\) and \(\overline{\tilde K}_2\) fix the leading response--noise pair and its higher-derivative counterpart, respectively. These pairings follow from DKMS; the total coefficient of \(\phi_a\dot\phi_r\) also receives the \(H\)-dependent \(\tilde K_1\) contribution in \cref{eq:quadratic-odd-kernel-ibp}.
The local dissipative/FDT spatial block starts from
\begin{equation}
\tilde K^+_{\nabla^2}
  =
  \frac{1}{2}\tilde K_{\nabla^2,0}\!\left(-\nabla^2\right)
  +\cdots .
\label{eq:quadratic-spatial-kernel-expansion}
\end{equation}
After spatial IBP the two-spatial-derivative quadratic terms are
\begin{equation}
S_{\rm IF,\nabla^2}^{(2)}
  =
  \int dt\,d^3x\,a
  \left[
  -\beta \tilde K_{\nabla^2,0}\,\partial_i\phi_a\,\partial_i\dot\phi_r
  +i \tilde K_{\nabla^2,0}\,\partial_i\phi_a\,\partial_i\phi_a
  +\mathcal{O}(\beta H,\beta\partial_t)
  \right].
\label{eq:quadratic-spatial-noise-and-response}
\end{equation}
The two terms in \cref{eq:quadratic-spatial-noise-and-response} form the spatial dissipation/noise pair. Conservative kernels containing inverse time derivatives remain nonlocal and are not included in this local basis.

\subsection{Cubic DKMS kernels for an ordinary scalar field}
\label{subsec:cubic-dkms-kernels}

At cubic order, the branch-coincident measure gives four paired kernels:

\begin{equation}
\begin{aligned}
\mathcal V_{1,+}^{(3)}&\equiv
\widetilde K_1^+\big[
a_r^{\,p}\phi_{1,a}\phi_{2,a}\widetilde\phi_{3,a}
\,+\widetilde a_r^{\,p}\widetilde\phi_{1,a}\widetilde\phi_{2,a}\phi_{3,a}
\big],
  &
  \mathcal V_{1,-}^{(3)}&\equiv
\widetilde K_1^-\big[
a_r^{\,p}\phi_{1,a}\phi_{2,a}\widetilde\phi_{3,a}
\,-\widetilde a_r^{\,p}\widetilde\phi_{1,a}\widetilde\phi_{2,a}\phi_{3,a}
\big],
  \\
  \mathcal V_{2,-}^{(3)}&\equiv
  i\widetilde K_2^-\big[
  a_r^{\,p}\phi_{1,r}\phi_{2,a}\widetilde\phi_{3,a}
  -\widetilde a_r^{\,p}\widetilde\phi_{1,r}\widetilde\phi_{2,a}\phi_{3,a}
  \big],
  &
  \mathcal V_{2,+}^{(3)}&\equiv
  i\widetilde K_2^+\big[
  a_r^{\,p}\phi_{1,r}\phi_{2,a}\widetilde\phi_{3,a}
  +\widetilde a_r^{\,p}\widetilde\phi_{1,r}\widetilde\phi_{2,a}\phi_{3,a}
  \big].
\end{aligned}
\label{eq:cubic-scalar-kernel-pairs}
\end{equation}
On the physical slice \(a_r\to a\), \(\widetilde a_r\to\mathsf C_Ha\) with
\(\mathsf C_H^p=1+\mathcal{O}((\beta H)^2)\); we work at leading order in \(\beta H\).
After ordinary time IBP these four combinations coincide with the cubic kernels \(R_3\), \(I_3\), \(R_{1,2}\), \(I_{1,2}\) of Ref.~\cite{Firat:2025upx} in the flat-space limit.

The subscripts \(1,2\) in \cref{eq:cubic-scalar-kernel-pairs} distinguish the two field
structures, whereas \(\mathrm T,\nabla\) in
\cref{eq:two-cubic-dkms-combinations} label the terms selected
in their derivative expansions. For the displayed ordering of the fields,
\begin{equation}
\widetilde K_1^+
=\tilde K_{\mathrm T}^+ + \cdots,
\qquad
\widetilde K_2^+
=\widetilde K_2^+(0)
+\tilde K_\nabla^+\,\partial_{1i}\partial_{2i}+\cdots .
\label{eq:cubic-kernel-derivative-selection}
\end{equation}
Here \(0\) sets all derivatives to zero, and \(\partial_{1i}\partial_{2i}\)
places one spatial derivative on each of the first two fields, with the
spatial index contracted. The factor \(a^{-2}\) is already included
through \(p=1\). The ellipses denote other derivative structures.

The derivative-free term in \(\widetilde K_1^+\) gives
\(2\tilde K_{\mathrm T}^+\mathcal B_{\mathrm T}\) after stripping off
the volume factor, where
\begin{equation}
\mathcal B_{\mathrm T}
=
\phi_a^3+\frac{3i\beta}{2}\phi_a^2\dot\phi_r
-\frac{\beta^2}{2}\phi_a\dot\phi_r^2 .
\label{eq:cubic-temporal-combination}
\end{equation}
The leading Taylor coefficients of \(\widetilde K_2^-\) and \(\widetilde K_1^-\) each
carry one time derivative. At leading order in \(\beta H\), their
antisymmetric brackets in \cref{eq:cubic-scalar-kernel-pairs} start with one further time
derivative from the thermal shift, so both kernels start at two time
derivatives before integration by parts. We omit them at the order
retained in the Wilsonian derivative expansion of
\cref{eq:derivative-hierarchy}. The leading coefficient of
\(\widetilde K_2^+\) carries no time derivatives. Without spatial
derivatives, this kernel contains \(\phi_r\phi_a^2\), which violates the
diagonal shift symmetry of the Goldstone EFT.

With one contracted pair of spatial derivatives, the \(\widetilde K_2^+\)
kernel gives the following combination. We include the overall \(i\) from \cref{eq:cubic-scalar-kernel-pairs} in the definition of \(\mathcal B_\nabla\) to match \cref{eq:goldstone-bath-cubic-actions}:
\begin{equation}
\mathcal B_{\nabla}
=
2i\phi_a\,\partial_i\phi_a\,\partial_i\phi_r
-\beta\,\dot\phi_r\,\partial_i\phi_a\,\partial_i\phi_r
+\frac{\beta}{2}\dot\phi_a(\partial_i\phi_r)^2
+\frac{\beta H}{2}\phi_a(\partial_i\phi_r)^2 .
\label{eq:cubic-spatial-combination}
\end{equation}
Together with the quadratic dissipation--noise pair in \cref{eq:quadratic-even-kernel-ibp},
these kernels give the EFT coefficients \(\gamma\), \(g_{\mathrm T}\),
and \(g_\nabla\) in the main text.

\section{Thermal Green functions and correlators in flat space}
\label{app:flat-space-correlators}
This appendix uses the stationary flat-space limit to check the thermal propagators and diagrammatic cancellations discussed in the main text.
We first compute the two-point functions without expanding the thermal noise kernel, and then prove the tree-level cancellation theorem and
illustrate it with contact and exchange diagrams. Finally, we relate the stationary propagators to their Matsubara counterparts and and then show how a Gibbs density matrix is represented on the extended Schwinger--Keldysh contour in equilibrium. 

\subsection{Non-perturbative thermal Green functions and equal-time correlator}
\label{subsec:flat-thermal-propagators}
We take the flat limit of the minimal scalar sector,
\(H\to0\), \(a\to1\), with \(\tilde K_1=0\),
\(c_s=1\), and \(\gamma=\beta \tilde K_0\).
For \(E_k^2=k^2+m^2\), the retarded and advanced operators obey
\begin{align}\label{eq:flat-response-operators}
    \widehat D_{R,\rm flat}
  =
  \partial_t^2+\gamma\partial_t-\nabla^2+m^2,
  \qquad
\widehat D_{A,\rm flat}
  =
  \partial_t^2-\gamma\partial_t-\nabla^2+m^2,
\end{align}
such that corresponding Green functions are defined from
\begin{equation}\label{eq:flat-retarded-green-equation}
\begin{aligned}
\widehat D_{R,\rm flat}\,G^R_{\rm flat}(x-x')=\delta^{(4)}(x-x'),
  \quad
  G^R_{\rm flat}=0\quad(t<t'),
  \quad
G^A_{\rm flat}(x-x')=G^R_{\rm flat}(x'-x)\,
\end{aligned}
\end{equation}
which leads to 
\begin{align}
    G^R_{\rm flat}(t-t';k)
  =
  \theta(t-t')\,e^{-\gamma(t-t')/2}\,
  \frac{\sin\!\left[\omega_k(t-t')\right]}{\omega_k},
  \qquad
  \omega_k=\sqrt{E_k^2-\frac{\gamma^2}{4}}.
\label{eq:flat-retarded-propagator}
\end{align}
The oscillatory expression continues to the overdamped
regime by \(\omega_k\to i|\omega_k|\). Using the convention of \cref{eq:scalar-keldysh-convolution}, we write \(N_{\rm flat}\equiv\widehat D_{K,\rm flat}\) for the noise kernel in the action, so the noise covariance is \(2N_{\rm flat}\). The Keldysh propagator separates into a bath-sourced term and a
homogeneous term fixed by the initial state:
\begin{equation}
G_{\rm flat}^K(t,t';k)=2i\int\dd s\,\dd s'\;
G^R_{\rm flat}(t-s;k)\,N_{\rm flat}(s-s')\,G^A_{\rm flat}(s'-t';k)
+G_{\rm initial}^K(t,t';k).
\label{eq:flat-keldysh-convolution}
\end{equation}
For \(\gamma>0\) and an initial time sent to
\(-\infty\), the homogeneous term decays. For an Ohmic response, the stationary bath FDT in \cref{eq:bath-spectral-fdt} gives the symmetrized noise spectrum
\(2N_{\rm flat}(\Omega)=\gamma\Omega\coth(\beta\Omega/2)\). Its time-domain kernel is
\begin{equation}
2N_{\rm flat}(t-t')
  =
  \gamma\int\frac{\dd\Omega}{2\pi}\,
  \Omega\coth\frac{\beta\Omega}{2}\,
  e^{-i\Omega(t-t')}
  =
  -\frac{\pi\gamma}{\beta^2}\,
  \frac{1}{\sinh^2\!\left[\pi(t-t')/\beta\right]},
\label{eq:flat-ohmic-noise-kernel}
\end{equation}
The equality at separated times is interpreted as
a finite-part distribution. Its low-frequency limit is
\(2N_{\rm flat}(\Omega)\to2\gamma T\); equivalently, the local derivative expansion is
\begin{equation}
2N_{\rm flat}(t-t')
  =
  \frac{2\gamma}{\beta}
  \sum_{n=0}^{\infty}
  \frac{B_{2n}\,\beta^{2n}}{(2n)!}\,
  \left(-\partial_t^2\right)^{n}\delta(t-t'),
\label{eq:flat-noise-derivative-expansion}
\end{equation}
The full \(\coth\) kernel retains the Matsubara poles
that this derivative series does not resolve.

Under Fourier transformation \(f(\Omega)=\int dt\,e^{i\Omega t}f(t)\), the retarded/advanced Green functions are
\begin{equation}
G^R_{\rm flat}(\Omega;k)
  =
  \int_0^\infty\dd t\,
  e^{(i\Omega-\gamma/2)t}\,
  \frac{\sin(\omega_k t)}{\omega_k}
  =
  \frac{1}{E_k^2-\Omega^2-i\gamma\Omega},
\label{eq:flat-retarded-frequency}
\end{equation}
with $G^A_{\rm flat}(\Omega;k)
  =
  G^R_{\rm flat}(-\Omega;k)
  =
  \bigl[G^R_{\rm flat}(\Omega;k)\bigr]^{*}$.
The convolution therefore becomes a simple product
\begin{equation}
G^K_{\rm flat}(\Omega;k)
  =
  2iG^R_{\rm flat}(\Omega;k)\,N_{\rm flat}(\Omega)\,G^A_{\rm flat}(\Omega;k)
  =
  \frac{i\gamma\Omega\coth\!\left(\beta\Omega/2\right)}
  {\left(\Omega^2-E_k^2\right)^2+\gamma^2\Omega^2},
\label{eq:flat-keldysh-frequency}
\end{equation}
from which we recover
\begin{equation}
G_{\rm flat}^K(t-t';k)
  =
  i\int\frac{\dd\Omega}{2\pi}\,
  \frac{\gamma\Omega\coth\!\left(\beta\Omega/2\right)}
  {\left(\Omega^2-E_k^2\right)^2+\gamma^2\Omega^2}\,
  e^{-i\Omega(t-t')}\,.
\label{eq:flat-keldysh-fourier-integral}
\end{equation}

For completeness, its nonperturbative time-domain evaluation can be written using
\(\lambda_\pm=\gamma/2\pm i\omega_k\),
\(x=e^{-2\pi|t-t'|/\beta}\), and
\(a_\pm=\beta\lambda_\pm/(2\pi)\):
\begin{equation}
\begin{aligned}
&G^K_{\rm flat}(t-t';k)
  ={}
  \frac{ie^{-\gamma|t-t'|/2}}{2\omega_k}\,
  \frac{\sinh(\beta\omega_k)\cos\!\bigl(\omega_k(t-t')\bigr)
        +\sin\!\bigl(\tfrac{\beta\gamma}{2}\bigr)\sin\!\bigl(\omega_k|t-t'|\bigr)}
       {\cosh(\beta\omega_k)-\cos\!\bigl(\tfrac{\beta\gamma}{2}\bigr)}
  \\&\quad
  -\frac{x}{4\pi \,\omega_k}
  \Bigl[
  \Phi(x,1,1-a_+)+\Phi(x,1,1+a_+)
  -\Phi(x,1,1-a_-)-\Phi(x,1,1+a_-)
  \Bigr],
\end{aligned}
\label{eq:flat-keldysh-pole-expansion}
\end{equation}
where
\begin{equation}
\Phi(x,1,s)=\sum_{k\ge0}x^k/(k+s)
\label{eq:lerch-transcendent}
\end{equation}
The first line of \cref{eq:flat-keldysh-pole-expansion} comes from the damped oscillator poles and carries the decay of the system response. The second line sums the
nonzero Matsubara poles of the thermal \(\coth\) factor; the Lerch transcendent is a compact representation of this sum. Taking the equal--time limit gives
\begin{equation}
G^K_{\rm flat}(0;k)
  =
  \frac{i}{\beta E_k^2}
  +\frac{\psi(1+a_+)-\psi(1+a_-)}{2\pi \,\omega_k},
\label{eq:flat-equal-time-variance}
\end{equation}
The first term gives classical equipartition in $-iG^K_{\rm flat}$; the digamma term collects the quantum correction. Keeping only
\(2N_{\rm flat}^{\rm LO}=2\gamma T\,\delta(t-t')\) instead gives
\begin{equation}
G^{K,\mathrm{LO}}_{\rm flat}(t-t';k)
  =
  \frac{i}{\beta E_k^2}\,
  e^{-\gamma|t-t'|/2}
  \left[
  \cos\!\left(\omega_k(t-t')\right)
  +\frac{\gamma}{2\omega_k}\,
  \sin\!\left(\omega_k|t-t'|\right)
  \right],
\label{eq:flat-white-noise-keldysh}
\end{equation}
Thus the white-noise result is the leading
high-temperature limit of the nonperturbative correlator, not an
independent choice of noise normalization.

\subsection{Tree-level cancellation theorem and examples}
\label{subsec:flat-tree-cancellation}

\paragraph{Proof.}
Consider the connected equal-time correlator of $n$ $r$-type fields.
At order $N\geq1$ in the interaction density
\eqref{eq:tree-cancellation-vertices}, its tree-level correction is
\begin{equation}
\frac{1}{N!}\left(\frac{i}{\hbar}\right)^N
\int \prod_{v=1}^{N} d^4x_v\,
\left\langle
  \prod_{j=1}^{n} O_r(t_*,\boldsymbol x_j)
  \prod_{v=1}^{N}\mathcal V_{\rm IF}(x_v)
\right\rangle_{0,\mathrm{conn.,tree}},
\label{eq:flat-cancellation-tree-expansion}
\end{equation}
where the subscript $0$ denotes Wick contractions with the stationary
Gaussian propagators.

At the derivative order used for the vertices, the Gaussian
contractions obey the latest- and earliest-time identities of
\cref{eq:earliest-latest-time-identities}:
\begin{equation}
\begin{aligned}
\big\langle O_a(x_l)O_A(x')\big\rangle_0&=0,\qquad t_l>t',\\
\big\langle\widetilde O_a(x_e)O_A(x')\big\rangle_0&=0,\qquad t_e<t',
\end{aligned}
\qquad A\in\{r,a\}.
\label{eq:flat-cancellation-time-identities}
\end{equation}
For a later \(r\)-type field, the second identity also follows
directly from the leading local FDT. In the \(\hbar=1\) convention of
\cref{subsec:flat-thermal-propagators}, we have
\begin{equation}
\big\langle O_r(t)\widetilde O_a(t')\big\rangle_0
=-i\left[G^R(t,t')+i\beta\,\partial_{t'}G^K(t,t')\right]=0,
\qquad t>t'.
\label{eq:flat-cancellation-fdt}
\end{equation}
Here \(G^K\) is taken at leading local order, as in
\cref{eq:flat-white-noise-keldysh}. For a later \(a\)-type field, the contraction vanishes
by retarded support and \(\langle O_aO_a\rangle_0=0\).

First take all vertex times to be distinct and earlier than $t_*$. Let
$x_e$ be the earliest vertex and consider its factor
$\widetilde O_a(x_e)$. An internal line must join distinct vertices at
tree level, since a self-contraction forms a tadpole loop. Every allowed
partner of $\widetilde O_a(x_e)$ is therefore at a later time,
so the contraction vanishes by \cref{eq:flat-cancellation-time-identities}.
The contraction also vanishes if the later field carries derivatives,
which act on the vanishing function within the open region $t'>t_e$.
This covers a later $\widetilde O_a$ by its definition. If some vertex
lies after $t_*$, choose instead the latest vertex and its factor $O_a$.
Every allowed
partner is earlier, so the latest-time identity in
\eqref{eq:earliest-latest-time-identities} sets the contraction to zero. The two
arguments cover every strictly ordered region.
At separated times, this proof only uses the two factors in
\cref{eq:tree-cancellation-vertices} and the propagator identities;
it does not require \(\mathcal F_\lambda\) to be separately DKMS invariant.

The remaining contributions can only be supported at coincident times
or at contour endpoints. For example, differentiating both ends of a
retarded line of the form
$G^R(t,t')=\theta(t-t')G_\Delta(t,t')$, with $G_\Delta(t,t)=0$,
gives
\begin{equation}
\partial_t\partial_{t'}G^R(t,t')
=\theta(t-t')\,\partial_t\partial_{t'}G_\Delta(t,t')
+\delta(t-t')\left.\partial_{t'}G_\Delta(t,t')\right|_{t'=t}.
\label{eq:flat-cancellation-time-boundary}
\end{equation}
Contour endpoint
terms can also arise from explicit total time derivatives in the
action. When these terms sum to zero, so does the tree-level correction
to the equal-time correlator at each order in the interaction. The
equilibrium input to the proof is the earliest-time identity for the
Gaussian contractions.

\paragraph{Three-point contact diagram.}
For the flat-space scalar, set $\hbar=1$ and write
$\widetilde\phi_a=\phi_a+i\beta\dot\phi_r$. The leading temporal and
spatial cubic combinations take the form
\begin{equation}
\begin{aligned}
\mathcal L_{\mathrm T}
&=\frac{g_{\mathrm T}}{2}\phi_a\widetilde\phi_a(\phi_a+\widetilde\phi_a),\\
\mathcal L_\nabla
&=ig_\nabla\,\partial_i\phi_r\,
      \partial_i(\phi_a\widetilde\phi_a)
  +\partial_t\!\left[\frac{\beta g_\nabla}{2}
        \phi_a(\partial_i\phi_r)^2\right].
\end{aligned}
\label{eq:flat-cubic-contact-vertices}
\end{equation}
The local fluctuation--dissipation relation gives the contraction
\begin{align}
\big\langle\phi_r(t_*,{-}\boldsymbol k)\,
             \widetilde\phi_a(t,\boldsymbol k)\big\rangle_0
&=-iG^R_{\rm flat}(t_*,t;k)
  +\beta\,\partial_t G_{\rm flat}^{K,\rm LO}(t_*,t;k)
=0,\qquad t<t_* .
\label{eq:flat-boundary-contraction}
\end{align}
Every bulk contraction of either complete cubic combination contains
this factor or a spatial derivative of it. The total time derivative
in $\mathcal L_\nabla$ must be evaluated with the endpoint prescription
of the original contour. For related examples of boundary
operators in cosmological correlators, see
Refs.~\cite{Wang:2025InteractOrTwist,Ma:2026BoundaryContributions}.

\paragraph{Four-point exchange diagram.}
\label{par:flat-exchange-diagram}
For two temporal cubic vertices at $t_1,t_2<t_*$, neither
$\widetilde\phi_a$ can attach to an external field. There is only one
internal line, so the only candidate joins the two thermal-difference
fields. Suppressing the momentum label and setting $\tau=t_1-t_2$,
we obtain
\begin{align}
\big\langle\widetilde\phi_a(t_1)\widetilde\phi_a(t_2)\big\rangle_0
&=\beta\partial_\tau(G^R_{\rm flat}-G^A_{\rm flat})
  -i\beta^2\partial_\tau^2 G_{\rm flat}^{K,\rm LO}
=0 .
\label{eq:flat-exchange-contraction}
\end{align}
The last equality follows from
\(-i\beta\,\partial_\tau G_{\rm flat}^{K,\rm LO}
=G^A_{\rm flat}-G^R_{\rm flat}\).
For the propagators in \cref{eq:flat-retarded-propagator,eq:flat-white-noise-keldysh},
$G^R_{\rm flat}-G^A_{\rm flat}$ is continuous at $\tau=0$, and
\(G_{\rm flat}^{K,\rm LO}\) has a continuous first derivative there.
The equality therefore holds distributionally at this order, with
no delta function on the internal line. For the temporal vertex as
written above, the exchange thus vanishes with the same contour
prescription as the contact diagram.

\subsection{Schwinger--Keldysh versus Matsubara}
\label{subsec:sk-matsubara-correspondence}
The preceding subsections used real-time propagators to study thermal correlations and diagrammatic cancellations in flat space. In stationary equilibrium, the same two-point functions can also be obtained from the Euclidean theory on the thermal circle~\cite{Delacretaz:2026boulder}. We illustrate this correspondence using the propagators of \cref{subsec:flat-thermal-propagators}, and then show how a Gibbs density matrix is represented on the extended Schwinger--Keldysh contour in equilibrium.

\paragraph{One spectral density for both formalisms.}
For a Hermitian bosonic operator \(O\), we define \(G_E(\tau,\mathbf k)=\langle T_\tau O(\tau,\mathbf k)O(0,-\mathbf k)\rangle_{\beta}'\), with Matsubara frequencies \(\omega_n=2\pi nT\). Let \(\rho(\omega,\mathbf k)\) be the Fourier transform of the thermal commutator. For the relaxing scalar modes considered here, the Euclidean and retarded/advanced correlators admit a common spectral representation
\begin{equation}
G_E(i\omega_n,\mathbf k)=\int_{-\infty}^{\infty}\frac{\dd\omega'}{2\pi}\,\frac{\rho(\omega',\mathbf k)}{\omega'-i\omega_n}.
\label{eq:matsubara-spectral-representation}
\end{equation}
The real-time retarded function is governed by the \emph{same} spectral density,
\begin{equation}
G^R(\omega,\mathbf k)=-\int_{-\infty}^{\infty}\frac{\dd\omega'}{2\pi}\,
\frac{\rho(\omega',\mathbf k)}{\omega-\omega'+i\eta},\qquad \eta\to0^{+}.
\label{eq:retarded-spectral-representation}
\end{equation}
The positive Matsubara frequencies sample the retarded function in the upper half-plane. Continuing from that half-plane gives
\begin{equation}
G^R(\omega,\mathbf k)=\left.G_E(i\omega_n,\mathbf k)\right|_{i\omega_n\to\omega+i0^+},
\qquad G^A(\omega,\mathbf k)=G^R(\omega,\mathbf k)^*.
\label{eq:matsubara-retarded-continuation}
\end{equation}
The equilibrium KMS relation \(G^>(\omega)=e^{\beta\omega}G^<(\omega)\) fixes the Keldysh function through the stationary FDT in \cref{eq:propagator-fdt}: 
\begin{equation}
G^K(\omega,\mathbf k)=\frac12\coth\!\left(\frac{\beta\omega}{2}\right)
\bigl[G^R(\omega,\mathbf k)-G^A(\omega,\mathbf k)\bigr].
\label{eq:stationary-spectral-fdt}
\end{equation}
For the Ohmic model of \cref{subsec:flat-thermal-propagators}, the Euclidean propagator is
\begin{equation}
G_{E,\rm flat}(i\omega_n;k)=\frac{1}{E_k^2+\omega_n^2+\gamma|\omega_n|}.
\label{eq:ohmic-euclidean-propagator}
\end{equation}
On the positive-frequency branch, the denominator is \(E_k^2-(i\omega_n)^2-i\gamma(i\omega_n)\). Continuing \(i\omega_n\) to \(\omega+i0^+\) reproduces the retarded propagator in \cref{eq:flat-retarded-frequency}, and the FDT then gives the Keldysh function in \cref{eq:flat-keldysh-frequency}.

At higher points, a single continuation prescription does not give all real-time orderings. In equilibrium, the SK components can be reconstructed from boundary values and discontinuities of the Matsubara correlator in different analytic regions~\cite{Ge2024}. Working directly on the SK contour specifies the ordering needed for each response or noise vertex from the outset.

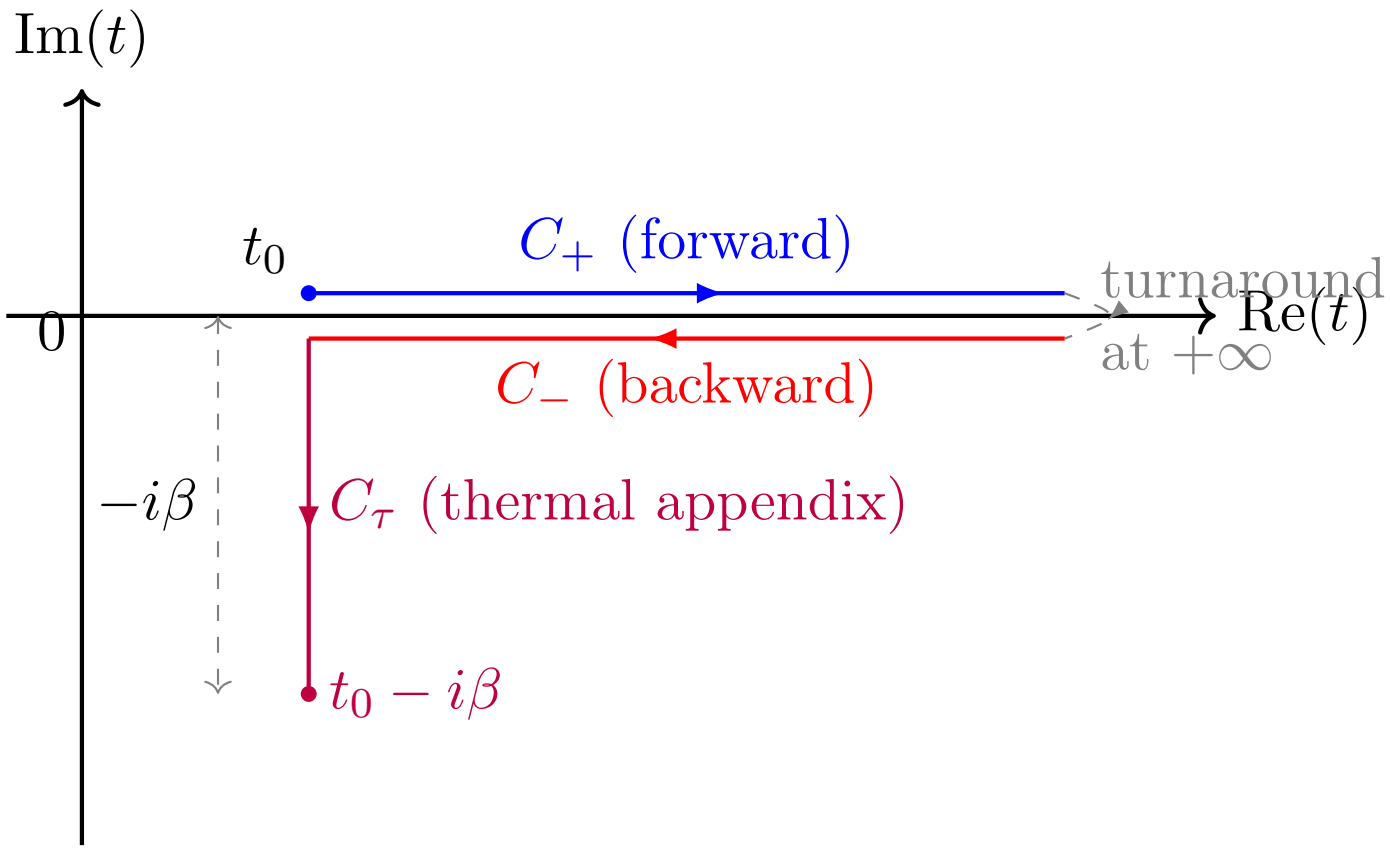
\begin{figure}[htbp]
    \centering
    \begin{tikzpicture}[arrow path/.style={decoration={markings, mark=at position #1 with {\arrow{latex}}}, postaction={decorate}}]
        \def\tzero{1.5}\def\tmax{6.5}\def\gap{0.15}\def\betaLen{2.5}
        \draw[->, thick] (-0.5,0) -- (7.5,0) node[right] {$\mathrm{Re}(t)$};
        \draw[->, thick] (0,-\betaLen-1.0) -- (0,1.5) node[above] {$\mathrm{Im}(t)$}; \node at (-0.2,-0.1) {$0$};
        \draw[blue, thick, arrow path=0.55] (\tzero,\gap) -- (\tmax,\gap); \node[blue, above] at ({(\tzero+\tmax)/2},\gap) {$C_+$ (forward)};
        \fill[blue] (\tzero,\gap) circle (1.5pt); \node[above left] at (\tzero,\gap) {$t_0$};
        \draw[gray, dashed, arrow path=0.55] (\tmax,\gap) .. controls (\tmax+0.4,0) .. (\tmax,-\gap); \node[gray,right,align=left] at (\tmax+0.1,0) {turnaround\\at $+\infty$};
        \draw[red, thick, arrow path=0.55] (\tmax,-\gap) -- (\tzero,-\gap); \node[red, below] at ({(\tzero+\tmax)/2},-\gap) {$C_-$ (backward)};
        \draw[purple, thick, arrow path=0.55] (\tzero,-\gap) -- (\tzero,-\betaLen); \fill[purple] (\tzero,-\betaLen) circle (1.5pt);
        \node[purple, right] at (\tzero,-\betaLen) {$t_0-i\beta$}; \node[purple, right] at (\tzero,{-\betaLen/2}) {$C_\tau$ (thermal appendix)};
        \draw[<->, dashed, gray] (\tzero-0.6,0) -- (\tzero-0.6,-\betaLen) node[midway,left,black] {$-i\beta$};
    \end{tikzpicture}
    \caption{The unified Matsubara--Keldysh complex-time contour: forward (\(C_+\)) and backward (\(C_-\)) real-time branches and a vertical thermal branch (\(C_\tau\)) carrying the initial thermal density matrix \(\rho(t_0)=e^{-\beta\revmark{\widehat H}}/Z\).}
    \label{fig:kadanoff-baym-contour}
\end{figure}

\paragraph{Contour convolutions and the Langreth rules.}
We use the extended Kadanoff--Baym contour in \cref{fig:kadanoff-baym-contour}: a forward branch \(C_+\) from \(t_0\) to \(+\infty\), a backward branch \(C_-\) returning to \(t_0\), and a vertical branch \(C_\tau\) from \(t_0\) to \(t_0-i\beta\). For an equilibrium initial state, the vertical branch represents \(\rho(t_0)=e^{-\beta{\widehat H}}/Z\).

For two kernels \(A\) and \(B\) defined on this contour, consider the convolution
\begin{equation}
C(z_1,z_2)=\int_{C_+\cup C_-\cup C_\tau}\!\dd z\,A(z_1,z)B(z,z_2).
\label{eq:thermal-contour-convolution}
\end{equation}
The Langreth rules decompose this contour convolution into real-time and mixed real-/imaginary-time contributions
~\cite{Langreth1976, Hyrkas2019}. 
This decomposition is distinct from the analytic continuation of Matsubara data discussed above.
With the figure's convention that \(C_+\) is forward and \(C_-\) is backward, \(A^>(t,t')=A^{-+}(t,t')\) and \(A^<(t,t')=A^{+-}(t,t')\), and similarly for \(B\) and \(C\). For a field propagator we use \(A(z,z')=i\langle T_{\mathcal C}O(z)O(z')\rangle\), consistently with \cref{eq:keldysh-convention}, so \(A^>\) and \(A^<\) already include the factor of \(i\). The causal combinations are
\begin{align}
\label{eq:retarded-contour-component}A^R(t,t')&=\theta(t-t')\,[A^>(t,t')-A^<(t,t')],\\
A^A(t,t')&=-\theta(t'-t)\,[A^>(t,t')-A^<(t,t')].
\label{eq:advanced-contour-component}
\end{align}
For two real external times, the retarded and advanced components contain only real-time integrals:
\begin{align}
C^R(t_1,t_2)&=\int_{t_0}^{\infty}\!\dd s\,A^R(t_1,s)B^R(s,t_2),\nonumber\\
C^A(t_1,t_2)&=\int_{t_0}^{\infty}\!\dd s\,A^A(t_1,s)B^A(s,t_2).
\label{eq:langreth-causal-convolutions}
\end{align}
For the lesser component, however, the vertical branch also contributes:
\begin{align}
C^<(t_1,t_2)={}&\int_{t_0}^{\infty}\!\dd s\,
\bigl[A^R(t_1,s)B^<(s,t_2)+A^<(t_1,s)B^A(s,t_2)\bigr]\nonumber\\
&-i\int_0^\beta\!\dd\tau\,A^{\rceil}(t_1,\tau)B^{\lceil}(\tau,t_2).
\label{eq:langreth-lesser-convolution}
\end{align}
The corner superscripts label mixed arguments: \(A^{\rceil}(t,\tau)=A(t,t_0-i\tau)\) and \(B^{\lceil}(\tau,t')=B(t_0-i\tau,t')\), where \(0\leq\tau\leq\beta\). Similarly, \(B^M(\tau,\tau')=B(t_0-i\tau,t_0-i\tau')\) has both arguments on the vertical branch. The imaginary-time integral in \cref{eq:langreth-lesser-convolution} is an initial-correlation term; moving \(t_0\) to \(-\infty\) does not alone establish that it vanishes.

If all contributions with an imaginary-time integration vanish in the \(t_0\to-\infty\) limit, the lesser component of the three-kernel convolution \(D=A*B*C\) reduces to
\begin{align}
D^<(t_1,t_2)={}&\int_{-\infty}^{\infty}\!\dd s\int_{-\infty}^{\infty}\!\dd u\,
A^R(t_1,s)B^R(s,u)C^<(u,t_2)\nonumber\\
&+\int_{-\infty}^{\infty}\!\dd s\int_{-\infty}^{\infty}\!\dd u\,
A^R(t_1,s)B^<(s,u)C^A(u,t_2)\nonumber\\
&+\int_{-\infty}^{\infty}\!\dd s\int_{-\infty}^{\infty}\!\dd u\,
A^<(t_1,s)B^A(s,u)C^A(u,t_2).
\label{eq:langreth-triple-convolution}
\end{align}
In each term, retarded factors lie to the left of the lesser insertion and advanced factors to its right. The real-time SK formulation makes this causal ordering explicit~\cite{Crossley:2015evo}. The same real-time rule holds for \(D^K=(D^>+D^<)/2\), with the lesser component in each term replaced by its Keldysh counterpart. The bath-sourced propagator in \cref{subsec:flat-thermal-propagators} has this causal structure: a noise insertion connects the retarded and advanced responses. The full three-branch convolution can also contain terms with one or two integrations along \(C_\tau\). Equation~\eqref{eq:langreth-triple-convolution} retains only the real-time terms under the assumption stated above. 

The Matsubara correspondence above concerns a stationary KMS state. On the expanding background studied in the main text, local thermal equilibrium constrains the bath kernels without making the system propagators stationary. The real-time formulation lets us impose those constraints while retaining the time evolution of the system.


\section{Mellin-Barnes evaluation of the noise channel}
\label{app:noise-channel-mellin-barnes}

In this appendix we justify the late-time expansion used in
\cref{subsec:warm-collider-signal}. We show that: (i) apart from the nonanalytic branches
\(\xi^{\Delta_\pm+2n}\), the complete transfer functions \(\mathcal R\) and
\(\mathcal K\) contain only integer powers of \(\xi=rx\), so that in particular
the bath-sourced channel has no double-frequency branch; (ii) each power in the soft expansion contributes its coefficient
times the corresponding hard moment \(\mathcal H\) to the squeezed
expansion; and (iii) the nested noise
moment \(\mathcal I_K\) admits a Mellin--Barnes representation that can be
evaluated as a residue series. Statements (i) and (ii) follow from an
elementary endpoint analysis. A Mellin--Barnes representation is needed
only for (iii), for which we follow the partial Mellin--Barnes strategy
of~\cite{QinXianyu:2022PMB,QinXianyu:2023Factorization}. We first take
\(3/2<\alpha<2\) and real \(\mu>0\), for which all soft moments converge
at their lower endpoints, and discuss larger \(\alpha\) afterwards.

\paragraph{The noise domain.}
Substituting the retarded propagator \cref{eq:sigma-retarded} into
the convolution \cref{eq:collider-keldysh-convolution} and setting
\(z=-k_L\eta'\), we obtain
\begin{equation}
\widehat G^K(\xi,y)
=\frac{i\pi^2N_\sigma}{2H^2}\,\xi^\alpha y^\alpha
\int_{\max(\xi,y)}^\infty dz\,z^{2-2\alpha}\,
\mathcal J_\mu(\xi,z)\mathcal J_\mu(y,z).
\label{eq:noise-channel-integration-domain}
\end{equation}
The mixing-time integral in the bath-sourced channel runs over
\(0<y<\infty\). For fixed \(\xi\), its domain in the \((y,z)\) plane is
therefore
\(\{0<y<\infty,\ z\geq\max(\xi,y)\}=\{z\geq\xi,\ 0<y\leq z\}\), and
exchanging the order of integration gives
\cref{eq:collider-full-keldysh-transfer} without approximation. Both
mixing-time orderings, \(y>\xi\) and \(y<\xi\), are contained in
\(\mathcal F(z)\).

\paragraph{Endpoint structure of the transfer functions.}
We begin with the source \(\mathcal F(z)\). Setting \(y=zv\),
\[
\mathcal F(z)=z^\alpha\int_0^1dv\,v^{\alpha-1}\,
\frac{\sin(zv)}{zv}\,\mathcal J_\mu(zv,z).
\]
Because \(\mathcal J_\mu\) contains only the cross products
\(J_\pm(zv)J_\mp(z)\), the factors \((zv)^{\pm i\mu}z^{\mp i\mu}\) in its
small-argument expansion reduce to \(v^{\pm i\mu}\), and all remaining
corrections are even powers of \(z\). For \(0<v<1\),
\(\mathcal J_\mu(zv,z)=-2\sin[\mu\log(1/v)]/(\pi\mu)+\mathcal{O}(z^2)\), and hence
\begin{equation}
\mathcal F(z)=z^\alpha
\sum_{n=0}^\infty f_n z^{2n},
\qquad
f_0=-\frac{2}{\pi\mu}
\int_0^1dv\,v^{\alpha-1}
\sin\!\left(\mu\log\frac1v\right)
=-\frac{2}{\pi(\alpha^2+\mu^2)}.
\label{eq:noise-source-endpoint-expansion}
\end{equation}
We write the two mixing-time integrals in
\cref{eq:collider-dimensionless-bispectrum} in terms of reduced
retarded and bath-sourced transfers \(\mathcal R(\xi)\) and
\(\mathcal K(\xi)\), stripping their overall channel prefactors. Splitting
the retarded integral as \(\int_\xi^\infty=\int_0^\infty-\int_0^\xi\)
gives
\begin{equation}
\mathcal R(\xi)=\xi^\alpha\bigg[
J_+(\xi)\Big(\mathcal I_R-\int_0^\xi dy\,y^{1-\alpha}\cos y\,J_-(y)\Big)
-J_-(\xi)\Big(\mathcal I_R^*-\int_0^\xi dy\,y^{1-\alpha}\cos y\,J_+(y)\Big)
\bigg].
\label{eq:retarded-transfer-endpoint-split}
\end{equation}
The terms with \(\mathcal I_R\) and \(\mathcal I_R^*\) give the
nonanalytic branches \(\xi^{\Delta_\pm+2n}\). The lower segment in the first
bracket is \(\xi^{2-\alpha-i\mu}\) times a power series in \(\xi^2\), and the
prefactor \(\xi^\alpha J_+(\xi)\) turns it into integer powers \(\xi^{2+2n}\);
the second bracket behaves in the same way. The bath-sourced transfer
\(\mathcal K\) has the same form with \(\mathcal I_R\) replaced by
\(\mathcal I_K\) and \(y^{1-\alpha}\cos y\) replaced by
\(z^{2-2\alpha}\mathcal F(z)\). By
\cref{eq:noise-source-endpoint-expansion}, the integrand
\(z^{2-2\alpha}J_-(z)\mathcal F(z)\) is \(z^{2-\alpha-i\mu}\) times a
series in \(z^2\), so its lower segment produces \(\xi^{3+2n}\). Altogether,
\begin{equation}
\begin{aligned}
\mathcal R(\xi)&=
\sum_{n\geq0}a_n\,\xi^{2+2n}
+\sum_{n\geq0}\left(
b_{+,n}\xi^{\Delta_++2n}+b_{-,n}\xi^{\Delta_-+2n}\right),\\
\mathcal K(\xi)&=
\sum_{n\geq0}\widetilde a_n\,\xi^{3+2n}
+\sum_{n\geq0}\left(
\widetilde b_{+,n}\xi^{\Delta_++2n}
+\widetilde b_{-,n}\xi^{\Delta_-+2n}\right),
\end{aligned}
\label{eq:soft-transfer-power-series}
\end{equation}
with leading nonanalytic coefficients \(b_{+,0}=c_+\mathcal I_R\) and
\(\widetilde b_{+,0}=c_+\mathcal I_K\), and
\(b_{-,0}=-b_{+,0}^*\), \(\widetilde b_{-,0}=-\widetilde b_{+,0}^*\).
The leading analytic coefficient of the bath-sourced transfer is
\(\widetilde a_0=-2i\sinh(\pi\mu)f_0/
\bigl(\pi[(3-\alpha)^2+\mu^2]\bigr)\), from the lower endpoint of the
\(z\)-integral. It does not contribute to the hard integral below,
since \(\mathcal H(3)=0\).

Both mixing-time orderings are needed for this endpoint expansion.
At fixed \(z\geq\xi\), their \(y\)-ranges are \(0<y<\xi\) and
\(\xi<y<z\). Writing the latter integral as \(\int_0^z-\int_0^\xi\)
makes clear that the endpoint at \(y=\xi\) disappears in the sum.
The combined source \(\mathcal F(z)\) then has the expansion
\cref{eq:noise-source-endpoint-expansion}, so the lower \(z\)-endpoint produces
only powers \(\xi^{3+2n}\). In particular, the complete bath-sourced
transfer has no double-frequency branch \(\xi^{2\alpha\pm2i\mu}\).

\paragraph{Finite parts for \(\alpha\geq2\).}
The argument above uses \(3/2<\alpha<2\), for which both soft moments
converge at their lower endpoints. For \(\alpha\geq2\), \(\mathcal I_R\)
diverges at \(y\to0\) (and for \(\alpha\geq3\) so does \(\mathcal I_K\)),
and analytic powers can precede the nonanalytic ones in the squeezed limit.
The nonanalytic coefficients are then defined by subtracting the 
small-argument series before taking the lower limit. If
\(f_-(z)=\sum_nq_n\,z^{2-\alpha-i\mu+2n}\) is the small-\(z\) series of
\(z^{2-2\alpha}J_-(z)\mathcal F(z)\), then
\begin{equation}
\mathcal I_K^{\rm FP}
=\lim_{\epsilon\to0^+}\left[
\int_\epsilon^\infty dz\,z^{2-2\alpha}J_-(z)\mathcal F(z)
+\sum_{n=0}^{N}
\frac{q_n\epsilon^{3-\alpha-i\mu+2n}}
{3-\alpha-i\mu+2n}\right],
\label{eq:noise-moment-finite-part}
\end{equation}
where \(N\) is chosen such that every nonintegrable lower-endpoint term is
subtracted; the sum is empty when no subtraction is required. The same
prescription applies to \(\mathcal I_R\), and it coincides with the
analytic continuation in \(\alpha\) of the convergent integrals. Because
\(\mu>0\), the nonanalytic exponents never coincide with the integer
endpoint exponents, so no logarithms arise, and
\cref{eq:collider-coefficient} continues to hold with the finite
parts, even though analytic terms can dominate the full squeezed limit.

\paragraph{Factorization of the hard integral.}
The hard kernel \cref{eq:collider-hard-weight} is a combination of
\(e^{\pm2ix}\) with polynomial coefficients. We split the \(x\)-integral
smoothly into the regions \(rx<\delta\) and \(rx>\delta\), with a fixed
small \(\delta>0\). In the second region the hard phases become
\(e^{\pm2i\xi/r}\) with \(\xi=rx\), and for sufficiently small \(r\) the total
phase, including the oscillation of the soft transfer function, has no
stationary point. With the Bunch--Davies \(i\epsilon\) prescription
(equivalently, Abel regularization of the oscillatory integrals) and a
smooth partition, repeated integration by parts shows that this region is
smaller than any power of \(r\). The algebraic dependence on \(r\)
therefore comes entirely from \(\xi\to0\), where each term
\(\xi^p=(rx)^p\) of \cref{eq:soft-transfer-power-series} factorizes into \(r^p\)
times the hard moment \(\mathcal H(p)\) of
\cref{eq:collider-hard-integral}. For \(3/2<\alpha<2\) and a nonzero
signal coefficient, the analytic retarded and Keldysh terms are suppressed
relative to the signal by \(\mathcal{O}(r^{2-\alpha})\) and \(\mathcal{O}(r^{3-\alpha})\),
respectively. Moreover, \(\mathcal H(3+2n)=0\) because of the factor
\(\cos(\pi\Delta/2)\), so the analytic Keldysh series drops out entirely for
this isosceles hard kernel.

\paragraph{Mellin--Barnes representation of \(\mathcal I_K\).}
Reversing the order of integration in \(\mathcal I_K\), we write
\[
\mathcal I_K=\int_0^\infty dz\,z^{2-2\alpha}J_-(z)
\int_0^\infty dy\,\Theta(z-y)\,y^{\alpha-2}\sin y\,
\mathcal J_\mu(y,z).
\]
The only obstruction to factorizing the \(y\)- and \(z\)-integrals is the
step function, which we resolve by the Mellin--Barnes representation
\begin{equation}
\Theta(z-y)=\int_{c-i\infty}^{c+i\infty}
\frac{ds}{2\pi i\,s}\left(\frac{z}{y}\right)^s,
\qquad c>0 .
\label{eq:mellin-step-function}
\end{equation}
This only rewrites the ordering \(z>y\) already present in 
\cref{eq:collider-full-keldysh-transfer}; no part of the mixing-time
domain is discarded. We need the two Mellin transforms
\begin{equation}
\begin{aligned}
\mathfrak S_\nu(u)
&\equiv\int_0^\infty dy\,y^{u-1}\sin y\,J_\nu(y)
=\frac{\sin[\pi(\nu+u)/2]\,
\Gamma(\frac12-u)\Gamma(\nu+u)}
{2^u\sqrt\pi\,\Gamma(1+\nu-u)},\\
\mathfrak J_{\nu_1\nu_2}(\chi)
&\equiv\int_0^\infty dz\,z^{\chi-1}J_{\nu_1}(z)J_{\nu_2}(z)\\
&=\frac{2^{\chi-1}\Gamma(1-\chi)\,
\Gamma[(\nu_1+\nu_2+\chi)/2]}
{\Gamma[(\nu_1-\nu_2+2-\chi)/2]\,
\Gamma[(\nu_2-\nu_1+2-\chi)/2]\,
\Gamma[(\nu_1+\nu_2+2-\chi)/2]}.
\end{aligned}
\label{eq:bessel-mellin-transforms}
\end{equation}
Inserting \cref{eq:mellin-step-function} and the \(J_\pm\) form of
\(\mathcal J_\mu\) in \cref{eq:collider-bessel-combination}, the
\(y\)- and \(z\)-integrals factorize into these transforms, and
\begin{equation}
\begin{aligned}
\mathcal I_K=\frac{i}{\sinh(\pi\mu)}
\int_{c-i\infty}^{c+i\infty}\frac{ds}{2\pi i\,s}
\Big[&\mathfrak S_{-i\mu}(\alpha-1-s)\,
\mathfrak J_{-i\mu,i\mu}(3-2\alpha+s)\\
&-\mathfrak S_{i\mu}(\alpha-1-s)\,
\mathfrak J_{-i\mu,-i\mu}(3-2\alpha+s)\Big].
\end{aligned}
\label{eq:noise-moment-mellin-barnes}
\end{equation}

\paragraph{Residue series.}
Let \(d\equiv\alpha-3/2=\gamma_\sigma/(2H)\), so that \(0<d<1/2\). The
\(y\)-integrals converge for \(d<\operatorname{Re}s<d+1/2\), the
\(z\)-integrals for \(2d<\operatorname{Re}s<2d+1\), and
\cref{eq:mellin-step-function} requires \(\operatorname{Re}s>0\); we
therefore choose \(2d<c<d+1/2\). After applying the Gamma-function reflection identities, Stirling's formula gives an \(\mathcal{O}(|s|^{-3-d})\) bound on large arcs in either half-plane, chosen away from the poles. Both closures therefore give equivalent residue sums; we close to the left below. The enclosed poles are \(s=0\) from \cref{eq:mellin-step-function}; \(s=d-n\) from \(\Gamma(\frac12-\revmark{u})\) in \(\mathfrak S\); \(s=2d-2n\) from \(\mathfrak J_{-i\mu,i\mu}\); and \(s=2d+2i\mu-2n\) from \(\mathfrak J_{-i\mu,-i\mu}\), with \(n=0,1,\ldots\). To display the residues, we define the Gamma-function
products
\begin{equation}
A(s)\equiv
\mathfrak S_{-i\mu}\!\left(\tfrac12+d-s\right)
\mathfrak J_{-i\mu,i\mu}(s-2d),
\qquad
B(s)\equiv
\mathfrak S_{i\mu}\!\left(\tfrac12+d-s\right)
\mathfrak J_{-i\mu,-i\mu}(s-2d),
\label{eq:noise-residue-integrands}
\end{equation}
and remove the Gamma factor responsible for each nonzero pole family,
\begin{equation}
\begin{aligned}
A_S(s)&\equiv\frac{A(s)}{\Gamma(s-d)},&
B_S(s)&\equiv\frac{B(s)}{\Gamma(s-d)},\\
A_J(s)&\equiv\frac{A(s)}{\Gamma(s/2-d)},&
B_J(s)&\equiv\frac{B(s)}{\Gamma(s/2-d-i\mu)}.
\end{aligned}
\label{eq:noise-residue-regular-factors}
\end{equation}
The residue theorem then gives
\begin{equation}
\begin{aligned}
\mathcal I_K=\frac{i}{\sinh(\pi\mu)}
\Bigg\{&A(0)-B(0)
+\sum_{n=0}^{\infty}\frac{(-1)^n}{n!}
\Bigg[
\frac{A_S(d-n)-B_S(d-n)}{d-n}\\
&+\frac{2A_J(2d-2n)}{2d-2n}
-\frac{2B_J(2d+2i\mu-2n)}
{2d+2i\mu-2n}
\Bigg]\Bigg\}.
\end{aligned}
\label{eq:noise-moment-residue-series}
\end{equation}
For \(0<d<1/2\) and \(\mu>0\) the four pole families do not overlap; at
isolated parameter values reached by continuation where two families
coincide, their residues must be combined before taking the limit. The
series converges only algebraically, so for numerical scans it is more
efficient to integrate \cref{eq:noise-moment-mellin-barnes} directly along
\(\operatorname{Re}s=c\). For \(d\geq1/2\), the contour choice
\(2d<c<d+1/2\) used above is no longer available. We obtain \(\mathcal I_K\)
there by analytic continuation in \(\alpha\). The
continuation agrees with the direct integral where the latter converges,
\(\alpha<3\), and with the finite part \cref{eq:noise-moment-finite-part}
beyond. Finally, we note that the relative
sign between \(\mathcal I_R\) and \(\mathcal I_K\) in
\cref{eq:collider-coefficient} is fixed by the exact retarded Bessel
branch and the Schwinger--Keldysh vertex factors, not by the Mellin--Barnes evaluation.

\bibliographystyle{JHEP}
\bibliography{references}

\end{document}